\documentclass[a4paper,11pt]{article}

\usepackage{jheppub}
\hypersetup{pdfencoding=unicode, bookmarksopen=true, bookmarksnumbered}
\usepackage{microtype}
\usepackage{lineno}
\usepackage{booktabs}
\usepackage{array}
\usepackage{subcaption}
\usepackage{tikz}
\usetikzlibrary{arrows.meta}
\tikzset{>={Stealth[length=5pt]}}
\colorlet{Dsix}{red!65!black}
\colorlet{Dfour}{blue!60!black}
\colorlet{Dtwo}{green!40!black}
\usetikzlibrary{backgrounds}
\tikzset{
    quiver gauge/.style={circle, draw, inner sep=2pt},
    quiver flavor/.style={rectangle, draw, inner sep=3pt},
}

\DeclareMathOperator{\PE}{PE}
\DeclareMathOperator{\Tr}{Tr}
\DeclareMathOperator{\diag}{diag}

\newcommand{\SO}{\mathrm{SO}}
\newcommand{\SU}{\mathrm{SU}}
\newcommand{\U}{\mathrm{U}}

\newcommand{\HS}{\mathrm{HS}}

\newcommand{\Z}{\mathbb{Z}}
\newcommand{\R}{\mathbb{R}}
\newcommand{\C}{\mathbb{C}}

\newcommand{\cN}{\mathcal{N}}

\newcommand{\chz}[1]{\chi^{z}_{[#1]}}       
\newcommand{\chmu}[1]{\chi^{\mu}_{[#1]}}    
\newcommand{\chnu}[1]{\chi^{\nu}_{[#1]}}    
\newcommand{\chu}[1]{\chi^{u}_{[#1]}}       
\newcommand{\chso}[1]{\chi^{\mathfrak{so}_7}_{[#1]}}     
\newcommand{\chsu}[2]{\chi^{\mathfrak{su}_{#1}}_{[#2]}}  

\newcommand{\mltA}[2]{\mathcal{A}[#1;#2]}       
\newcommand{\mltB}[2]{\mathcal{B}[#1;#2]}
\newcommand{\mltC}[2]{\mathcal{C}[#1;#2]}
\newcommand{\mltD}[2]{\mathcal{D}[#1;#2]}

\newenvironment{tseries}{\begin{description}\raggedright\linespread{1.35}\selectfont\binoppenalty=100\relax}{\end{description}}

\title{\boldmath M2/M5-brane indices on orbifolds}

\author[a]{Jaehyeok Choi,}
\author[b]{Minsung Kim,}
\author[c]{Jehyun Lee,}
\author[c]{Paul Luis Roehl}

\affiliation[a]{School of Physics, Korea Institute for Advanced Study,\\
85 Hoegi-ro, Dongdaemun-gu, Seoul 02455, Republic of Korea}
\affiliation[b]{Quantum Universe Center, Korea Institute for Advanced Study, Seoul 02455, Republic of Korea}
\affiliation[c]{Department of Physics, Korea Advanced Institute of Science and Technology\\291 Daehak-ro, Yuseong-gu, Daejeon 34141, Republic of Korea}

\emailAdd{jaehyeokchoi@kias.re.kr}
\emailAdd{minsung1@kias.re.kr}
\emailAdd{2wpgus@kaist.ac.kr}
\emailAdd{paulluis.roehl@kaist.ac.kr}

\abstract{
  We propose an exact, closed-form expression for the 6d $\mathcal{N} = (1,0)$ superconformal index of M5-branes probing a $\mathbb{C}^2 / \mathbb{Z}_K$ singularity. Our proposal is based on the instanton partition function of a five-dimensional circular quiver gauge theory, with the Coulomb parameters fixed by an orbifold Nahm pole boundary condition.
  We also compute the index of the three-dimensional $\mathcal N=4$ ADHM theory on $S^1 \times S^2 / \mathbb{Z}_K$ using supersymmetric localization. The coupling of the M2-branes to the seven-dimensional gauge fields localized at the orbifold singularity allows us to assign $SU(K)\times SU(K)$ flavor weights to the discrete gauge holonomy sectors, refining the index by the flavor symmetries of the six-dimensional theory.
  We show that the indices of these M2 and M5-brane theories are related by a giant graviton expansion.
}

\begin{document}
\preprint{KIAS-Q26039}
\maketitle

\section{Introduction}

Six-dimensional superconformal field theories (SCFTs) provide a rich arena for exploring non-perturbative aspects of quantum field theory and string theory. The $ \mathcal{N}=(2,0) $ SCFTs arise from the worldvolume theory of M5-branes \cite{Witten:1995zh, Seiberg:1996vs}, and the $ \mathcal{N}=(1,0) $ theories have been systematically classified via F-theory compactifications on elliptically fibered Calabi--Yau threefolds \cite{Heckman:2013pva, DelZotto:2014hpa, Heckman:2015bfa}. Despite the absence of conventional Lagrangian descriptions for these strongly coupled SCFTs, significant progress has been made in the study of their BPS observables \cite{Haghighat:2013gba, Haghighat:2013tka, Beem:2014kka, Kim:2014dza, Bullimore:2014upa, Gu:2018gmy, Kim:2020hhh}. Of particular interest in this paper is the superconformal index \cite{Kinney:2005ej, Bhattacharya:2008zy}, a supersymmetric partition function on $S^1 \times S^5$ that counts local BPS operators.

A natural approach to compute the 6d superconformal index is to perform a Kaluza--Klein (KK) reduction of the 6d theory on a circle and apply supersymmetric localization to the resulting 5d gauge theory, when such a description is available. Reduction along the temporal circle relates the 6d index to the 5d partition function on a squashed $ S^5 $, where localization yields a Coulomb branch integral involving the product of three copies of the 6d supersymmetric partition function on the $ \Omega $-deformed $ \mathbb{R}^4 \times T^2 $ \cite{Kim:2012qf, Lockhart:2012vp}. For the $ \mathcal{N}=(2,0) $ theory on $ N $ parallel M5-branes, circle reduction yields 5d maximally supersymmetric $ \mathrm{SU}(N) $ Yang--Mills (SYM) theory, with the instanton contributions accounting for KK modes along the circle \cite{Kim:2011mv}. The 6d partition function on $ \mathbb{R}^4 \times T^2 $ is then identified with the Nekrasov instanton partition function \cite{Nekrasov:2002qd, Nekrasov:2003rj} of 5d maximal SYM on $ \mathbb{R}^4 \times S^1 $. Alternatively, one can reduce the 6d theory along the Hopf fiber in the fibration $ S^1 \hookrightarrow S^5 \to \mathbb{CP}^2 $ and apply supersymmetric localization to the resulting 5d theory on $ \mathbb{CP}^2 \times S^1 $ \cite{Kim:2012tr, Kim:2013nva}. In this case, the index is given by a sum over magnetic fluxes on $ \mathbb{CP}^2 $ and a contour integral over gauge holonomies along $ S^1 $, with a product of three $ \mathbb{R}^4 \times T^2 $ partition functions localized at the three fixed points of the torus action on $ \mathbb{CP}^2 $. However, both methods present practical difficulties. In the first approach, extracting the 6d index requires resumming the weak-coupling instanton series to access the strong-coupling regime of the 5d theory. In the second, the localization formula involves a non-trivial flux summation and requires an appropriate choice of the integration contour. Until recently, localization calculations of the 6d superconformal index were largely restricted to the $ \mathcal{N}=(2,0) $ theories, either at low orders in the fugacity expansion for small $ N $, or in special limits.

The giant graviton expansion \cite{Imamura:2021ytr, Gaiotto:2021xce, Imamura:2022aua} offers an alternative approach to computing the 6d $ \mathcal{N}=(2,0) $ superconformal index \cite{Arai:2020uwd, Hayashi:2024aaf, Chen:2026fpe}. The holographic dual of the theory on $ N $ coincident M5-branes is M-theory on $ \mathrm{AdS}_7 \times S^4 $, with $ N $ units of 4-form flux through $ S^4 $. Through its coupling to this flux, an M2-brane carrying angular momentum on $ S^4 $ can stably wrap a contractible $ S^2 \subset S^4 $. This M2-brane is called a \emph{giant graviton} and has the same BPS charges as a pointlike KK graviton \cite{McGreevy:2000cw, Grisaru:2000zn, Hashimoto:2000zp, Mikhailov:2000ya}. In the large $ N $ limit, holography predicts that the $ \mathcal{N}=(2,0) $ superconformal index $ \mathcal{I}_N $ of $ N $ M5-branes coincides with the multigraviton index on $ \mathrm{AdS}_7 \times S^4 $ \cite{Bhattacharya:2008zy, Kim:2012qf}. At finite $ N $, M2-brane giant gravitons are conjectured to account for the corrections to this multigraviton index \cite{Arai:2020uwd, Imamura:2022aua}. A giant graviton is maximal when the wrapped $ S^2 $ has the same radius as $ S^4 $ and its angular momentum reaches the upper bound $ N $. With $ y $ the fugacity conjugate to this angular momentum, the proposed expansion takes the form \cite{Imamura:2022aua}
\begin{align}\label{eq:M5-M2giant}
    \frac{\mathcal{I}_N}{\mathcal{I}_\infty} = \sum_{n=0}^\infty y^{Nn} F_n \, ,
\end{align}
where $ n $ is the number of coincident maximal M2-brane giant gravitons and $ F_n $ is the index of their worldvolume theory on $ S^1 \times S^2 $. In the 6d index, $ y $ is identified with one of the fugacities of the $ \mathrm{SO}(5)_R $ $R$-symmetry. Since the low-energy worldvolume theory of $ n $ coincident M2-branes is the 3d $ \mathcal{N}=6 $ $ \mathrm{U}(n)_1 \times \mathrm{U}(n)_{-1} $ ABJM theory with enhanced $ \mathcal{N}=8 $ supersymmetry \cite{Aharony:2008ug, Bashkirov:2010kz}, $ F_n $ is obtained by analytic continuation of the ABJM index on $ S^1 \times S^2 $ to the 6d fugacities.

In this paper, we extend the giant graviton expansion to a class of 6d $ \mathcal{N}=(1,0) $ SCFTs known as $ A $-type conformal matter and compute their superconformal indices. These theories are the worldvolume theories of $ N $ parallel M5-branes probing the orbifold singularity $ \mathbb{C}^2 / \mathbb{Z}_K $. On the tensor branch, the low-energy theory is the $ \mathrm{SU}(K)^{N-1} $ linear quiver gauge theory with bifundamental hypermultiplets between adjacent nodes and $ K $ fundamental hypermultiplets at each end \cite{DelZotto:2014hpa}. Circle compactification gives the 5d circular quiver gauge theory with gauge group $ \mathrm{SU}(N)^K $ and a bifundamental hypermultiplet on each link \cite{Haghighat:2013tka}. The holographic dual of the 6d theory is M-theory on $ \mathrm{AdS}_7 \times S^4/\mathbb{Z}_K $, where the orbifold generator acts as $ (z_1, z_2, x_3) \mapsto (e^{2\pi i/K} z_1, e^{-2\pi i/K} z_2, x_3) $ on $ S^4 \subset \mathbb{C}^2 \times \mathbb{R} $. On the $ S^2 $ wrapped by a maximal M2-brane giant at $ z_2=0 $, the orbifold action reduces to a rotation by $ 2\pi/K $ about the $ x_3 $-axis, and the giant therefore wraps $ S^2 / \mathbb{Z}_K $. We thus expect that the superconformal index $ \mathcal{I}_{N,K} $ of the $ \mathcal{N}=(1,0) $ conformal matter theory admits a giant graviton expansion analogous to \eqref{eq:M5-M2giant}, where $ F_n $ is replaced by the orbifold index $ F_{n,K} $ of the $ \mathrm{U}(n)_1 \times \mathrm{U}(n)_{-1} $ ABJM theory on $ S^1 \times S^2 / \mathbb{Z}_K $. To avoid the difficulties of computing the orbifold index directly in the ABJM theory, we use its UV description, the 3d $ \mathcal{N}=4 $ $ \mathrm{U}(n) $ gauge theory with one adjoint and one fundamental hypermultiplet, called the ADHM theory \cite{deBoer:1996mp, Kapustin:2010xq, Gang:2011xp}. We derive a localization formula for the ADHM index on the orbifold $ S^1 \times S^2/\mathbb{Z}_K $. 

We then propose a closed-form expression for the 6d $\mathcal{N} = (1,0)$ superconformal index by evaluating the 5d instanton partition functions of circular quiver gauge theories at specific points on their Coulomb branches. Recent proposals relate the 6d $ \mathcal{N}=(2,0) $ index of $ N $ M5-branes to a single 5d instanton partition function of maximal SYM evaluated at fixed Coulomb parameters, with no Coulomb branch integral \cite{Okazaki:2026gwj, Bullimore:2026itn, Bullimore:2026mub}. These proposals are motivated by reducing the 6d theory along a circle distinct from both the temporal circle and the Hopf fiber of $ S^5 $. The circle action combines a rotation of one complex coordinate of $ S^5 \subset \mathbb{C}^3 $ with an R-symmetry rotation, and the quotient of $ S^5 $ by this action is a hemisphere $ \HS^4 $. The resulting 5d theory is defined on $ S^1 \times \HS^4 $ whose boundary is $ S^1 \times S^3 $. From the M-theory perspective, reduction along this circle gives a type IIA configuration of $ N $ D4-branes ending on a D6-brane along $ S^1 \times S^3 $ \cite{Okazaki:2026gwj}. This brane system motivates a principal Nahm pole boundary condition \cite{Witten:2011zz, Gaiotto:2008sa, Cordova:2016cmu} that fixes the Coulomb parameters in terms of the 6d fugacities. To generalize this prescription to $ \mathcal{N}=(1,0) $ theories, we need to identify the analogue of this boundary condition for the 5d circular quiver gauge theory. A useful insight comes from the study of punctures in class $ \mathcal{S}_K $ theories, which arise by compactifying the 6d theory on a punctured Riemann surface. In this setting, completely closing a maximal puncture by giving expectation values to mesonic operators is expected to lead to an \emph{orbifold Nahm pole} boundary condition that generalizes the principal Nahm pole \cite{Gaiotto:2015usa}. We use this boundary condition to fix the Coulomb parameters of the 5d theory in terms of the 6d fugacities and conjecture that the 5d instanton partition function evaluated at these values gives the 6d $ \mathcal{N}=(1,0) $ index.

The resulting index reproduces the known global symmetries of these 6d SCFTs. Further evidence for the proposed 6d $\mathcal{N} = (1,0)$ superconformal index follows from the giant graviton expansion. Organizing the ADHM indices into a giant graviton expansion of $ \mathcal{I}_{N,K} $ reproduces the result from the  instanton calculation. For a single wrapped M2-brane, we recover the supergravity result \cite{Fujiwara:2021xgu}, while our expansion also includes contributions from multiple M2-brane giants.

The paper is organized as follows. In section~\ref{sec:brane}, we review the brane setup for the 3d ADHM orbifold theory and the 6d $ \mathcal{N}=(1,0) $ theory and explain for $K=1$ how their indices are related through the giant graviton expansion. In section~\ref{sec:m2-brane-index}, we derive the localization formula for the ADHM index on $ S^1 \times S^2 / \mathbb{Z}_K $. In section~\ref{sec:m5-brane-index}, we propose a closed-form expression for the 6d index in terms of a 5d instanton partition function evaluated at specific values of the Coulomb parameters. Section~\ref{sec:gge} then uses the results from the previous sections to verify the compatibility of the 3d and 6d indices with the giant graviton expansion. We then summarize our results and discuss future directions in section~\ref{sec:conclusion}. In Appendix~\ref{app:adhm-rr}, we identify fractional monopoles with fractional D0-branes by comparing their twisted RR charges and determine their KK momenta along the M-theory circle. Appendix~\ref{app:gge} gives the details of the giant graviton expansion. Appendix~\ref{app:multiplets} presents explicit expansions of the 6d superconformal indices, and Appendix~\ref{app:sc-multiplets} decomposes these indices into contributions from superconformal multiplets.

\paragraph{Note Added}
While finalizing this project, we became aware of independent work on computing 6d $ \mathcal{N}=(1,0) $ superconformal indices \cite{Kim:2026tej}. We thank the authors for informing us of their work and sharing their results.

\section{Brane setup and review of \texorpdfstring{$K=1$}{K=1}} \label{sec:brane}

Let us write flat eleven-dimensional space as $\R_s \times \C^5$ and parametrize it by coordinates $(s, z_1, z_2, z_3, z_4, z_5)$. We take the $\mathbb{Z}_K$-quotient whose generator acts on $\C_4 \times \C_5$ as
\begin{align}
    (z_4, z_5) \mapsto \bigl(e^{-2\pi i/K} z_4, e^{2\pi i/K} z_5\bigr) \, ,
\end{align}
leaving $ s $, $ z_1 $, $ z_2 $, and $ z_3 $ invariant. We arrange $ N $ M5-branes and $ n $ M2-branes as shown in Table~\ref{tab:branes-flat}. The M2-branes extend along $ \mathbb{R}_s \times \mathbb{C}_4 $, so the quotient acts on their worldvolume, while the M5-branes extend along $ \mathbb{C}_1 \times \mathbb{C}_2 \times \mathbb{C}_3 $ and probe the $ \mathbb{C}^2/\mathbb{Z}_K $ orbifold singularity in their transverse directions. For $ K>1 $, the fixed locus $ z_4=z_5=0 $ supports a 7d $ \mathrm{SU}(K) $ SYM theory. The M5-branes at $ s=0 $ form a domain wall in this 7d theory, with the gauge symmetry on each side giving rise to one factor of the $ \mathrm{SU}(K) \times \mathrm{SU}(K) $ flavor symmetry of the 6d worldvolume theory \cite{DelZotto:2014hpa}.

\begin{table}
    \centering
    \begin{tabular}{cccccccccccc} \toprule
        & $\R_s$
        & \multicolumn{2}{c}{$ \mathbb{C}_1 $}
        & \multicolumn{2}{c}{$ \mathbb{C}_2 $}
        & \multicolumn{2}{c}{$ \mathbb{C}_3 $}
        & \multicolumn{2}{c}{$ \mathbb{C}_4 $}
        & \multicolumn{2}{c}{$ \mathbb{C}_5 $} \\
        \cmidrule(lr){2-2}\cmidrule(lr){3-4}\cmidrule(lr){5-6}
        \cmidrule(lr){7-8}\cmidrule(lr){9-10}\cmidrule(lr){11-12}
        & 0 & 1 & 2 & 3 & 4 & 5 & 6 & 7 & 8 & 9 & 10 \\ \midrule
        $ N $ M5 & & $ \times $ & $ \times $ & $ \times $ & $ \times $ & $ \times $ & $ \times $ \\
        $ n $ M2 & $ \times $ & & & & & & & $ \times $ & $ \times $ \\ \bottomrule
    \end{tabular}
  \caption{Brane configuration in M-theory on $\R_s \times \C_1 \times \C_2 \times \C_3 \times (\C_4 \times \C_5)/\Z_K$.}
    \label{tab:branes-flat}
\end{table}

The near-horizon geometry of the $ n $ M2-branes is $ (\mathrm{AdS}_4 \times S^7)/\mathbb{Z}_K $, where $ \mathbb{Z}_K $ acts on both factors. In this background, we regard the $ N $ M5-branes as giant gravitons wrapping the $ S^5 \subset S^7 $ at $ z_5=0 $ \cite{McGreevy:2000cw}. Conversely, the near-horizon geometry of the $ N $ M5-branes is $ \mathrm{AdS}_7 \times (S^4/\mathbb{Z}_K) $, and the $ n $ M2-branes become giant gravitons wrapping $ S^2/\mathbb{Z}_K $ at $ z_5=0 $ in $ S^4/\mathbb{Z}_K $ \cite{Fujiwara:2021xgu}. This exchange of roles suggests that the superconformal indices of the M2-brane and M5-brane worldvolume theories are related by the giant graviton expansion \cite{Arai:2020uwd, Gaiotto:2021xce, Imamura:2022aua}. In the following, we study the two indices by reducing M-theory to type IIA along two different circles. Throughout this paper, we denote the generator of rotations in $ \mathbb{C}_I $ by $ J_I $, with $ I=1, \cdots, 5 $.

\subsection{ADHM theory}\label{sec:brane-ADHM}

In this subsection, we consider the M2-brane worldvolume theory. We choose the M-theory circle to be generated by $ J_2-J_3 $, which acts on the transverse space $ \mathbb{C}_2 \times \mathbb{C}_3 $ as $ (z_2, z_3) \mapsto (e^{i\theta} z_2, e^{-i\theta} z_3) $ \cite{Gang:2011xp}. This action commutes with the $ \mathbb{Z}_K $ action on $ \mathbb{C}_4 \times \mathbb{C}_5 $. We then deform $ \mathbb{C}_2 \times \mathbb{C}_3 $ into a single-centered Taub-NUT space fibered over $ \mathbb{R}^3 $, with the M-theory circle as the fiber. Near the center, where the M2-branes sit, the geometry approaches that of flat $ \mathbb{C}^2 $. Upon reduction on this M-theory circle, the $ n $ M2-branes become $ n $ D2-branes, while the Taub-NUT geometry gives rise to a single D6-brane at the origin of $ \mathbb{R}^3 $. The resulting brane configuration is shown in Table~\ref{tab:branes-flat-adhm}.

\begin{table}
  \centering
  \begin{tabular}{c*{10}{c}} \toprule
    & $ \mathbb{R}_s $ & \multicolumn{2}{c}{$ \mathbb{C}_1 $} & \multicolumn{3}{c}{$ \mathbb{R}^3 $}
    & \multicolumn{2}{c}{$ \mathbb{C}_4 $} & \multicolumn{2}{c}{$ \mathbb{C}_5 $} \\
    \cmidrule(lr){2-2}\cmidrule(lr){3-4}\cmidrule(lr){5-7}
    \cmidrule(lr){8-9}\cmidrule(lr){10-11}
    & 0 & 1 & 2 & 3 & 4 & 5 & 6 & 7 & 8 & 9 \\ \midrule
    $n$ D2 & $\times$ & & & & & & $\times$ & $\times$ & & \\
    $1$ D6 & $\times$ & $\times$ & $\times$ & & & & $\times$ & $\times$ & $\times$ & $\times$ \\ \bottomrule
  \end{tabular}
  \caption{Type IIA brane configuration associated with the M2-branes in Table~\ref{tab:branes-flat}.}
  \label{tab:branes-flat-adhm}
\end{table}

The low-energy worldvolume theory of the $ n $ D2-branes is the 3d $ \mathcal{N}=4 $ $ \mathrm{U}(n) $ ADHM theory \cite{deBoer:1996mp}. This theory has an adjoint hypermultiplet and a single fundamental hypermultiplet arising from the D2-D2 and D2-D6 open strings, respectively. In our setup, the D2-branes extend along $ \mathbb{R}_s \times (\mathbb{C}_4/\mathbb{Z}_K) $. In radial quantization with periodically identified radial time, the ADHM theory is defined on $ S^1 \times (S^2 / \mathbb{Z}_K) $, where the orbifold action identifies the azimuthal angle of $ S^2 $ as $ \varphi \sim \varphi + 2\pi/K $.

Before the orbifold projection, the manifest global symmetry of the ADHM theory is given by $ \SU(2)_R \times \SU(2)_r \times \SU(2)_L \times \U(1)_T $, where the first two $ \SU(2) $ factors form the R-symmetry of the 3d $ \mathcal{N}=4 $ theory, $ \SU(2)_L $ is the flavor symmetry acting on the adjoint hypermultiplet, and $ \U(1)_T $ is a topological symmetry. The theory has eight supercharges $Q^{\Dot{A}B}_\alpha$, where $\Dot{A},B,\alpha$ are doublet indices of $SU(2)_r$, $SU(2)_R$, and $SO(2,1)$, respectively. In the brane setup, $ \SU(2)_L \times \SU(2)_R $ corresponds to rotations in $ \mathbb{C}_1 \times \mathbb{C}_5 $, while $ \SU(2)_r \simeq \SO(3) $ acts by rotations on the Taub-NUT base $ \mathbb{R}^3 $. The $ \U(1)_T $ charge counts KK-momentum along the M-theory circle. We write the corresponding Cartan generators as
\begin{align}
    R = \frac{J_5 + J_1}{2} \, , \quad
    L = \frac{J_5 - J_1}{2} \, , \quad
    r = \frac{J_2 + J_3}{2} \, , \quad
    T = J_2 - J_3 \, .
\end{align}
We choose the angular momentum on the spatial $ S^2 $ to be $ j=-J_4 $. The generator $ g $ of the $ \mathbb{Z}_K $ orbifold action combines a spatial rotation with an R-symmetry rotation and a flavor symmetry rotation as\footnote{Since $Q$ is neutral under $SU(2)_L$, the inclusion of $L$ is not required by supersymmetry alone. The particular combination $R+L$ is dictated by the orbifold action on the transverse directions of the wrapped M2-branes.}
\begin{align}\label{eq:ADHM-orbifold}
    g = \exp\Bigl(\frac{2\pi i}{K} (J_5-J_4)\Bigr)
    = \exp\Bigl( \frac{2\pi i}{K} (j + R + L) \Bigr) \, .
\end{align}
For $K>1$, the orbifold action preserves half of the supersymmetry, namely $Q^{\Dot{A}+}_-$ and $Q^{\Dot{A}-}_+$.

\subsection{M5-brane theory} \label{sec:brane-M5}

We now turn to the worldvolume theory of the $ N $ M5-branes. Let us choose the M-theory circle generated by $ P = J_3-J_4 $, which acts on $ \mathbb{C}_3 \times \mathbb{C}_4 $ as $ (z_3, z_4) \mapsto (e^{i\theta} z_3, e^{-i\theta} z_4) $ and commutes with the $ \mathbb{Z}_K $ action. As in the M2-brane theory, we deform $ \mathbb{C}_3 \times \mathbb{C}_4 $ into a single-centered Taub-NUT space fibered over $ \mathbb{R}^3 \simeq \mathbb{R}_{34} \times \mathbb{C}_{34} $, with the M-theory circle as the fiber. The M5-branes are stretched along the $ z_3 $-plane at $ z_4=0 $. The quotient of this plane by the circle action is a half-line in the Taub-NUT base. We take this to be the positive half-line along $ \mathbb{R}_{34} $. The M5-branes therefore reduce to D4-branes on $ \mathbb{C}_1 \times \mathbb{C}_2 \times \mathbb{R}_{\geq 0} $ at $ s=0 $, while the Taub-NUT geometry gives rise to a single D6-brane at the origin of $ \mathbb{R}^3 $ on which the D4-branes end \cite{Witten:2011zz}. Table~\ref{tab:branes-flat-5d} summarizes this configuration.

\begin{table}
    \centering
    \begin{tabular}{c*{10}{c}} \toprule
        & $ \mathbb{R}_s $ & \multicolumn{2}{c}{$ \mathbb{C}_1 $} & \multicolumn{2}{c}{$ \mathbb{C}_2 $}
        & $ \mathbb{R}_{34} $ & \multicolumn{2}{c}{$ \mathbb{C}_{34} $} & \multicolumn{2}{c}{$ \mathbb{C}_5 $} \\
        \cmidrule(lr){2-2}\cmidrule(lr){3-4}\cmidrule(lr){5-6}
        \cmidrule(lr){7-7}\cmidrule(lr){8-9}\cmidrule(lr){10-11}
        & 0 & 1 & 2 & 3 & 4 & 5 & 6 & 7 & 8 & 9 \\ \midrule
        $N$ D4 & & $\times$ & $\times$ & $\times$ & $\times$ & $ \geq 0$ & & & & \\
        $1$ D6 & $\times$ & $\times$ & $\times$ & $\times$ & $\times$ & & & & $\times$ & $\times$ \\ \bottomrule
    \end{tabular}
    \caption{Type IIA brane configuration associated with the M5-branes in Table~\ref{tab:branes-flat}. The D4-branes extend along the positive half-line in $ \mathbb{R}_{34} $ and end on the D6-brane at the origin.}
    \label{tab:branes-flat-5d}
\end{table}

For the remainder of this subsection, we set $ K=1 $. The case $ K>1 $ will be discussed in section~\ref{sec:m5-brane-index}. The low-energy worldvolume theory of the $ N $ D4-branes is 5d maximal SYM. In 5d $ \mathcal{N}=1 $ language, it is the $ \mathrm{SU}(N) $ gauge theory with an adjoint hypermultiplet. The D4-branes ending on a single D6-brane are described by the principal Nahm pole boundary condition \cite{Gaiotto:2008sa, Witten:2011zz}. A Nahm pole boundary condition is characterised by an embedding $\rho : \mathfrak{su}(2) \to \mathfrak{su}(N)$, or equivalently by a partition of $N$. The principal pole corresponds to the partition $ [N] $. Let $ r $ be the distance from the D6-brane along the half-line in $ \mathbb{R}_{34} $. The D4-brane worldvolume theory contains five real adjoint scalars describing transverse fluctuations of the D4-branes. Let $ X_1 $ and $ X_2 $ denote the two scalars associated with fluctuations in the $ z_5 $-plane and $ X_3 $ the scalar associated with fluctuations along $ \mathbb{R}_s $. The D4 gauge field obeys a Dirichlet-type boundary condition, while the three scalars $ X_a $ exhibit the following Nahm pole behaviour as $ r \to 0^+ $ \cite{Witten:2011zz, Cordova:2016cmu}
\begin{align}\label{eq:Nahm}
    X_a = \frac{\rho(\mathfrak{t}_a)}{r} + \mathcal{O}(1) \, ,
\end{align}
where $ \mathfrak{t}_a $ are the three generators of $ \mathfrak{su}(2) $.

In radial quantisation, the M5-brane worldvolume theory is defined on $ \mathbb{R} \times S^5 $. The M-theory circle action rotates the $ z_3 $ coordinate of $ S^5 \subset \mathbb{C}^3 $, and the quotient of $ S^5 $ by this action is a hemisphere $ \mathrm{HS}^4 $ with boundary $ S^3 $ at $ z_3=0 $. Upon periodic identification of radial time, the D4-brane worldvolume becomes $ S^1 \times \mathrm{HS}^4 $, with the Nahm pole boundary condition \eqref{eq:Nahm} on $ S^1 \times S^3 $. This picture motivates the proposed identification of the superconformal index of the M5-brane worldvolume theory with the hemisphere index of 5d maximal SYM subject to this boundary condition \cite{Okazaki:2026gwj, Bullimore:2026itn}.

The 6d $ \mathcal{N}=(2,0) $ superconformal index of the $ N $ M5-branes is defined as
\begin{align}
    \mathcal{I}
    = \Tr \Bigl[ (-1)^F e^{-\beta\{Q,Q^\dagger\}} t^{2E-R_1-R_2} u^{R_1-R_2} \prod_{j=1}^3 z_j^{J_j} \Bigr] \, , \quad z_1 z_2 z_3 = 1 \, ,
\end{align}
where the trace is over the Hilbert space of the 6d theory on $ S^5 $. The charges $ R_1=-J_4 $ and $ R_2=-J_5 $ are the two Cartan generators of the $ \mathrm{SO}(5)_R $ R-symmetry. The states that contribute to the index are annihilated by both $ Q $ and $ Q^\dagger $, and therefore satisfy the BPS condition
\begin{align}
    \{Q, Q^\dagger \} = E - J_1 - J_2 - J_3 - 2R_1 - 2R_2 = 0 \, ,
\end{align}
where $ E $ is the scaling dimension. Setting $ p_j = t^2 z_j $, $ x = t^3 u $, and $ y = t^3 u^{-1} $, we can rewrite the index as
\begin{align}\label{eq:20-index}
    \mathcal{I} = \Tr\left[ (-1)^F x^{R_1} y^{R_2} p_1^{J_1} p_2^{J_2} p_3^{J_3} \right] \, , \quad
    xy = p_1 p_2 p_3 \, ,
\end{align}
where the trace is restricted to the BPS states on $ S^5 $.

The 5d hemisphere index is the supersymmetric partition function on $ S^1 \times \HS^4 $ with a specified boundary condition on $ S^1 \times S^3 $. For Dirichlet boundary conditions on the vector multiplet, it can be interpreted as an index on $ S^1 \times \mathbb{R}^4 $ in the $ \Omega $-background given by \cite{Nekrasov:2002qd, Gaiotto:2015una}
\begin{align}\label{eq:instantonZ}
    Z = \Tr \Bigl[ (-1)^F q_1^{J_1+R} q_2^{J_2+R} \mathfrak{q}^I m^{F_\mathrm{adj}} \prod_{i=1}^N v_i^{\Pi_i} \Bigr] \, ,
\end{align}
where the trace is taken over BPS states of the 5d theory on $ \mathbb{R}^4 $. Here, $ q_{1,2} $ are the fugacities for the $ \Omega $-deformation, $ \mathfrak{q} $ is the instanton fugacity, $ I $ is the instanton number, $ R $ is the Cartan generator of the 5d $ \mathrm{SU}(2)_R $ R-symmetry, $ m $ is the exponentiated mass parameter of the adjoint hypermultiplet, and $ F_{\mathrm{adj}} $ is its flavor charge. The $ v_i $ are exponentiated Coulomb parameters conjugate to the Cartan charges $ \Pi_i $ of the gauge symmetry, with $ \prod_i v_i=1 $. In the Dirichlet hemisphere index, the $ v_i $ are fugacities for the boundary $ \mathrm{SU}(N) $ global symmetry.

We now relate the 5d and 6d fugacities using the brane configuration described above. The rotations generated by $ J_1 $ and $ J_2 $ in the 6d theory descend to rotations of $ \mathbb{R}^4 $ in the 5d theory, and the momentum $ P=J_3+R_1 $ along the M-theory circle becomes D0-brane charge, identified with the instanton number $ I $. Taking $ R=(R_1+R_2)/2 $ and $ F_{\mathrm{adj}}=R_2-R_1 $, we rewrite the 6d trace \eqref{eq:20-index} as
\begin{align}\label{eq:20index-map}
    x^{R_1} y^{R_2} p_1^{J_1} p_2^{J_2} p_3^{J_3} = p_3^P p_1^{J_1+R} p_2^{J_2+R} \left( \frac{y}{\sqrt{p_1p_2}} \right)^{R_2-R_1} \, ,
\end{align}
where we use $ xy=p_1 p_2 p_3 $. Comparing with \eqref{eq:instantonZ}, we obtain
\begin{align}\label{eq:20-fugacity-map}
    q_1 = p_1 \, , \quad
    q_2 = p_2 \, , \quad
    \mathfrak{q} = p_3 \, , \quad
    m = \frac{y}{\sqrt{p_1 p_2}} \, .
\end{align}

The specialisation of the Coulomb parameters $ v_i $ follows from the Nahm pole condition \eqref{eq:Nahm}. The scalar fields $ X_\pm = X_1\pm iX_2 $ in the D4-brane worldvolume theory have charges $ (J_1,J_2,R_1,R_2)=(0,0,0,\mp 1) $, while $ X_3 $ is neutral under all four rotations. Since the scalars transform in the adjoint representation, the combined action of the R-symmetry and the boundary holonomy $ V=\diag(v_1, \cdots, v_N) $ is
\begin{align}\label{eq:Nahm-X}
    X_\pm \mapsto y^{\mp 1} V X_\pm V^{-1} \, , \quad
    X_3 \mapsto V X_3 V^{-1} \, .
\end{align}
The scalars $ X_a $ are periodic around the temporal $ S^1 $ up to the transformation \eqref{eq:Nahm-X}. Since the Nahm pole boundary condition \eqref{eq:Nahm} fixes the residues of $ X_a $, consistency with this twisted boundary condition requires
\begin{align}
    y^{\mp 1} V \rho(\mathfrak{t}_\pm) V^{-1} = \rho(\mathfrak{t}_\pm) \, ,
\end{align}
where $ \mathfrak{t}_\pm = \mathfrak{t}_1 \pm i \mathfrak{t}_2 $. For the principal embedding $ \rho $, we choose a basis in which $ \rho(\mathfrak{t}_3) $ is the $ N\times N $ diagonal matrix with entries $ (N+1-2i)/2 $ for $ i=1,\cdots,N $. In this basis,
\begin{align}\label{eq:principal-rho}
    \rho(\mathfrak{t}_+) = \sum_{i=1}^{N-1} \sqrt{i(N-i)} E_{i,i+1} \, , \quad
    \rho(\mathfrak{t}_-) = \sum_{i=1}^{N-1} \sqrt{i(N-i)} E_{i+1,i} \, ,
\end{align}
where $ E_{ij} $ is the $ N\times N $ matrix whose only nonzero entry is a $ 1 $ at position $ (i,j) $. We then find
\begin{align}\label{eq:20-coulomb-cond}
    \frac{v_i}{v_{i+1}} = y \, .
\end{align}
With $ \prod_i v_i=1 $, this gives $ v_i=y^{(N+1-2i)/2} $. The proposal identifies the 6d index \eqref{eq:20-index} with the 5d partition function \eqref{eq:instantonZ} evaluated at \eqref{eq:20-coulomb-cond} and \eqref{eq:20-fugacity-map} without a Coulomb branch integral \cite{Okazaki:2026gwj, Bullimore:2026itn, Bullimore:2026mub}.

The specialization of the Coulomb parameters can also be understood as boundary Higgsing. With Dirichlet boundary conditions on the vector multiplet, the bulk $ \mathrm{SU}(N) $ gauge group acts as a global symmetry on the boundary $ S^1 \times S^3 $. The 5d adjoint hypermultiplet decomposes into two 4d $ \mathcal{N}=1 $ chiral multiplets $ Q $ and $ \tilde{Q} $. We impose the Dirichlet boundary condition $ \tilde{Q}|_\partial = 0 $, while leaving $ Q $ free to fluctuate at the boundary \cite{Kim:2018lfo}. We then implement boundary Higgsing by giving a nilpotent expectation value $ \langle X_- \rangle = \rho(\mathfrak{t}_-) $ to the scalar field $ X_- $ in $ Q $. The fugacity associated with the $ (i,j) $-component of $ X_- $ is $ \sqrt{q_1 q_2} m v_i/v_j $ since it has $ R $-charge $ 1/2 $ and $ F_{\mathrm{adj}}=1 $. The principal embedding \eqref{eq:principal-rho} implies that only the entries $ \langle X_- \rangle_{i+1,i} $ are non-zero. The corresponding components must have unit weight, which requires
\begin{align}
    \sqrt{q_1 q_2} \frac{m v_{i+1}}{v_i} = 1 \, .
\end{align}
Using the fugacity map \eqref{eq:20-fugacity-map}, we recover \eqref{eq:20-coulomb-cond}.

The partition function of 5d maximal SYM is factorised into perturbative and instanton contributions as
\begin{align}\label{eq:20-5d}
    Z = Z_{\mathrm{pert}} \cdot Z_{\mathrm{inst}} \, .
\end{align}
Here, $ Z_{\mathrm{pert}} $ is the 1-loop contribution of the vector and the adjoint hypermultiplet:
\begin{align}\label{eq:20-Zpert}
    Z_{\mathrm{pert}} = \PE\biggl[ \frac{-q_1 q_2 + \sqrt{q_1q_2} m}{(1-q_1)(1-q_2)} \biggl(\sum_{i, j=1}^N \frac{v_i}{v_j} - 1 \biggr) \biggr] \, ,
\end{align}
where $ \PE $ denotes the plethystic exponential. The instanton partition function $ Z_{\mathrm{inst}} = \mathcal{Z}_N / \mathcal{Z}_1 $ is normalised to remove the contribution of the free tensor multiplet $ \mathcal{Z}_1 $, and given by \cite{Hwang:2014uwa}
\begin{align}
    \mathcal{Z}_{N} = \sum_{Y} \mathfrak{q}^{|Y|} \prod_{i,j=1}^N \prod_{s\in Y_i} \frac{\bigl(1-\frac{m}{\sqrt{q_1q_2}}X_{ij}(s)\bigr) \bigl(1-\frac{m^{-1}}{\sqrt{q_1q_2}}X_{ij}(s)\bigr)}{\bigl(1-X_{ij}(s)\bigr)\bigl(1-\frac{X_{ij}(s)}{q_1q_2}\bigr)} \, ,
\end{align}
where the sum runs over $ N $-tuples of Young diagrams $ Y=(Y_1, \cdots, Y_N) $ with $ |Y| = \sum_i |Y_i| $. For a box $ s = (a,b)\in Y_i $, we define
\begin{align}\label{eq:NekrasovX}
    X_{ij}(s) = \frac{v_j}{v_i} q_1^{-A_{Y_i}(s)} q_2^{L_{Y_j}(s)+1} \, ,
\end{align}
where $ A_{\lambda}(s) = \lambda_a-b $ and $ L_{\lambda}(s)=\lambda_b^T-a $ are the arm and leg lengths relative to a Young diagram $ \lambda $ with transpose $ \lambda^T $.

Upon substituting \eqref{eq:20-fugacity-map} and \eqref{eq:20-coulomb-cond} into the 5d partition function \eqref{eq:20-5d}, we need to remove the contribution of the Goldstone modes to obtain a finite result. To identify the Goldstone contribution associated with boundary Higgsing, we vary $ \langle X_- \rangle $ under an infinitesimal transformation of the complexified boundary symmetry \cite{Tachikawa:2015bga}
\begin{align}
    \delta \langle X_- \rangle
    = [ \mathfrak{t}, \langle X_- \rangle ] \, ,  \quad \mathfrak{t} \in \mathfrak{sl}(N,\mathbb{C}) \, .
\end{align}
The Goldstone modes correspond to the independent variations of $ \langle X_- \rangle $. For a generator satisfying $ V \mathfrak{t} V^{-1} = w \mathfrak{t} $, the invariance of $ \langle X_- \rangle $ under \eqref{eq:Nahm-X} implies
\begin{align}
    \delta \langle X_- \rangle \mapsto y V \delta \langle X_- \rangle V^{-1} = [V \mathfrak{t} V^{-1}, \, y V \langle X_- \rangle V^{-1} ] = w \delta \langle X_- \rangle \, .
\end{align}
Since $ V E_{ij} V^{-1} = (v_i/v_j) E_{ij} $, the variation generated by $ E_{ij} $ has weight $ y^{j-i} $ by \eqref{eq:20-coulomb-cond}. For the principal embedding, the matrices commuting with $ \langle X_- \rangle $ are spanned by $ \langle X_- \rangle^k $ for $ k=0, \cdots, N-1 $, with weights $ y^{-k} $. They generate no variation, so subtracting their weights gives the Goldstone character
\begin{align}\label{eq:20-goldstone}
    \chi_G(y) = \sum_{i,j=1}^N y^{j-i} - \sum_{k=0}^{N-1} y^{-k} = \sum_{k=1}^{N-1} (N-k)(y^k + y^{1-k}) \, .
\end{align}
Using \eqref{eq:20-fugacity-map} and \eqref{eq:20-coulomb-cond}, the 5d perturbative partition function \eqref{eq:20-Zpert} becomes
\begin{align}
    Z_{\mathrm{pert}} \Big|_{\eqref{eq:20-fugacity-map}, \eqref{eq:20-coulomb-cond}} = \PE\biggl[ \frac{y-q_1q_2}{(1-q_1)(1-q_2)} \sum_{k=1}^{N-1} y^k + \frac{\chi_G(y) - q_1 q_2 \chi_G(y^{-1})}{(1-q_1)(1-q_2)} \biggr] \, .
\end{align}
The second term in the plethystic exponential is precisely the single-letter index of 4d $ \mathcal{N}=1 $ chiral multiplets on the boundary $ S^1 \times S^3 $ with the weights given by \eqref{eq:20-goldstone}. We therefore identify it with the Goldstone contribution and subtract it. Combining with the instanton contribution $ Z_{\mathrm{inst}} $, we obtain the proposed 6d $ \mathcal{N}=(2,0) $ superconformal index of the theory on $ N $ M5-branes as
\begin{align}\label{eq:20-index-formula}
    \mathcal{I}_N = \PE\biggl[ \frac{y-q_1q_2}{(1-q_1)(1-q_2)} \sum_{k=1}^{N-1} y^k \biggr]  \frac{\mathcal{Z}_N}{\mathcal{Z}_1} \bigg|_{\eqref{eq:20-fugacity-map}, \eqref{eq:20-coulomb-cond}} \, .
\end{align}
The giant graviton expansion provides an independent check of this proposal.

\subsection{Giant graviton expansion of the \texorpdfstring{$(2,0)$}{(2,0)} index}
\label{sec:gge-smooth}

We keep $K=1$ and review how the coefficients in
\eqref{eq:M5-M2giant} are obtained from the ordinary ADHM index.
We will use the same fugacities and the same order of expansion
for $K>1$ in section~\ref{sec:gge}.
In the near-horizon geometry of the $N$ M5-branes, the M2-branes
in Table~\ref{tab:branes-flat} wrap the maximal $S^2$ at $z_5=0$
in $S^4$. The rotation generated by $R_1$ acts along the sphere,
while $R_2$ rotates its normal plane. A maximal giant has $R_1=0$
and $R_2=N$~\cite{McGreevy:2000cw,Grisaru:2000zn}. Thus $n$
coincident giants have classical weight $y^{Nn}$. Their fluctuations
are described by the $\U(n)$ ADHM theory of section~\ref{sec:brane-ADHM},
which flows to the same fixed point as the level-one ABJM
theory~\cite{Kapustin:2010xq,Gang:2011xp}.
Table~\ref{tab:20-rotations} expresses the rotations of the five
complex planes in the two descriptions. The plane $\C_4$ lies along
the M2-branes, so the six-dimensional R-charge $R_1=-J_4$ becomes
the angular momentum $j$ on their $S^2$. The other four planes
are transverse to the M2-branes. Let $h$ be the weight of the complex
scalar describing motion along $z_5$. Since $J_5=1$ for this scalar,
it carries $R_2=-1$. Thus a giant has weight $y^N$, while its
normal fluctuation has weight $h=y^{-1}$.

\begin{table}
 \centering
 \small
 \renewcommand{\arraystretch}{1.22}
 \begin{tabular*}{\linewidth}{@{\extracolsep{\fill}}lccccc@{}}
 \toprule
 Plane & $\C_1$ & $\C_2$ & $\C_3$ & $\C_4$ & $\C_5$ \\
 \midrule
 M5-brane charges & $J_1$ & $J_2$ & $J_3$ & $-R_1$ & $-R_2$ \\
 M2-brane charges & $R-L$ & $r+T/2$ & $r-T/2$ & $-j$ & $R+L$ \\
 Weight of $z_I$ & $p_1$ & $p_2$ & $p_3$ & $x^{-1}$ & $y^{-1}$ \\
 \bottomrule
 \end{tabular*}
 \caption{Each column gives the same rotation $J_I$ in the M5-brane
 and M2-brane descriptions. The coordinates of positive $R_1$ and
 $R_2$ charges are $\bar z_4$ and $\bar z_5$, respectively.}
 \label{tab:20-rotations}
\end{table}

For the ordinary ADHM index on $S^1\times S^2$ we write
\begin{equation}
 I^{\rm ADHM}_{n,1}
 =\Tr_{\mathcal H_{\rm BPS}(S^2)}
 \left[(-1)^F q_{\rm 3d}^{R+r+2j}t_{\rm 3d}^{R-r}
 z_{\rm 3d}^{2L}\hat Q^T\right].
 \label{eq:20-adhm-trace}
\end{equation}
The second subscript denotes $K=1$. The trace runs over states
with $E_{\rm 3d}=R+r+j$. We have added the subscript $\rm 3d$ to
the fugacities $q,t,z$ to distinguish from the 6d fugacities.
Using Table~\ref{tab:20-rotations}, the insertion in~\eqref{eq:20-index}
becomes
\begin{equation}
 x^{R_1}y^{R_2}\prod_{i=1}^3 p_i^{J_i}
 =x^j(p_1h)^R(p_2p_3)^r
 \left(\frac{h}{p_1}\right)^L
 \left(\frac{p_2}{p_3}\right)^{T/2},
 \qquad x=p_1p_2p_3h .
 \label{eq:20-adhm-map}
\end{equation}
Comparing the powers of $j$ gives $q_{\rm 3d}^2=x$.
The M-theory circle is generated by $T=J_2-J_3$, so the unit
monopoles $V_\pm$ with
$(r,T)=(\tfrac12,\pm1)$ describe motion along $z_2$ and $z_3$,
respectively~\cite{Bashkirov:2010kz,Gang:2011xp}.
Table~\ref{tab:20-modes} gives the remaining identifications.

\begin{table}
 \centering
 \small
 \renewcommand{\arraystretch}{1.38}
 \begin{tabular*}{\linewidth}{@{\extracolsep{\fill}}lccc@{}}
 \toprule
 Mode & ADHM weight & M5-brane weight & $J_5-J_4$ \\
 \midrule
 Adjoint scalar $\Phi_1$ ($z_5$) & $\sqrt{q_{\rm 3d}t_{\rm 3d}}\,z_{\rm 3d}$ & $h=y^{-1}$ & $1$ \\
 Adjoint scalar $\Phi_2$ ($z_1$) & $\sqrt{q_{\rm 3d}t_{\rm 3d}}/z_{\rm 3d}$ & $p_1$ & $0$ \\
 Monopole $V_+$ ($z_2$) & $\sqrt{q_{\rm 3d}/t_{\rm 3d}}\,\hat Q$ & $p_2$ & $0$ \\
 Monopole $V_-$ ($z_3$) & $\sqrt{q_{\rm 3d}/t_{\rm 3d}}\,\hat Q^{-1}$ & $p_3$ & $0$ \\
 \midrule
 Vector multiplet scalar $\Phi_3$ & $q_{\rm 3d}/t_{\rm 3d}$ & $p_2p_3$ & $0$ \\
 Fundamental scalars $\phi,\tilde\phi$ & $\sqrt{q_{\rm 3d}t_{\rm 3d}}$ & $\sqrt{p_1h}$ & $\tfrac12$ \\
 BPS derivative & $q_{\rm 3d}^2$ & $x=p_1p_2p_3h$ & $1$ \\
 \bottomrule
 \end{tabular*}
 \caption{Weights in the two traces, with gauge fugacities suppressed.
 The first four rows give the transverse coordinates of an M2-brane.
 The last column gives the charge $j+R+L$ in~\eqref{eq:ADHM-orbifold}
 before including the gauge transformation in the orbifold action.}
 \label{tab:20-modes}
\end{table}

The proposal~\cite{Arai:2020uwd,Gaiotto:2021xce,Imamura:2022aua,Okazaki:2026gwj}
identifies $F_n$ in~\eqref{eq:M5-M2giant} with the analytic
continuation of $I^{\rm ADHM}_{n,1}$ to the M5-brane fugacities.
With $Y$ counting wrapped M2-branes, it reads
\begin{equation}
 \frac{\mathcal I_N}{\mathcal I_\infty}
 =\left.\sum_{n=0}^\infty Y^n
 I^{\rm ADHM}_{n,1}(p_1,p_2,p_3,h)
 \; \right|_{Y=y^N,\,h=y^{-1}} .
 \label{eq:20-gge}
\end{equation}
Here $I^{\rm ADHM}_{0,1}=1$. Let us specify the order of expansion
in~\eqref{eq:20-gge}. Eliminating $x$ by~\eqref{eq:20-index}, we have
\begin{align}
 x^{R_1}y^{R_2}\prod_{i=1}^3 p_i^{J_i}
 =y^{R_2-R_1}\prod_{i=1}^3 p_i^{J_i+R_1}.
\end{align}
We first expand the M5-brane index in the $p_i$ at fixed $y$.
On the M2-brane side we keep $Y$ and $h$ independent and extract
the coefficient of $Y^n$. We expand this coefficient in the $p_i$
with $x=p_1p_2p_3h$, keeping the dependence on $h$ at each order
as a rational function. We then set $Y=y^N$, $h=y^{-1}$ and
expand at small $y$~\cite{Gaiotto:2021xce,Imamura:2022aua}.
In this order of expansion the sum in~\eqref{eq:20-gge} runs over
giants at $z_5=0$. Expanding in the $p_i$ at fixed $x$ instead
exchanges the roles of $x$ and $y$ and gives a sum over giants
at $z_4=0$~\cite{Imamura:2022aua}.
We return to the relation with a sum over both types of giants
in section~\ref{sec:gge-orientations}.
At large $N$ and fixed charges, the index counts the Kaluza--Klein
modes on $\mathrm{AdS}_7\times S^4$~\cite{Bhattacharya:2008zy}.
In the normalisation of the preceding subsection we find
\begin{equation}
 \mathcal I_\infty=\PE\!\left[
 \frac{x+y-\sum_{i<j}p_ip_j+xy\bigl(\sum_i p_i-x-y\bigr)}
 {(1-x)(1-y)\prod_i(1-p_i)}
 -\frac{x+y-\sum_{i<j}p_ip_j+xy}{\prod_i(1-p_i)}
 \right].
 \label{eq:20-gge-kk}
\end{equation}
The second term subtracts the free center-of-mass tensor multiplet.
Its index cancels in the ratio~\eqref{eq:20-gge}.

The localization formula for the ordinary ADHM index is~\cite{Kim:2009wb,Imamura:2011su}%
\footnote{In the ADHM integral of~\cite{Okazaki:2026gwj}
the four weights $(x_1,x_2,x_3,x_4)$ are $(p_1,h,p_3,p_2)$ in
our conventions. In particular, positive flux carries $p_2$.
Equation~(4.7) there orders the weights as $(p_1,p_2,p_3,h)$.
The two orderings are related by the Weyl symmetry of the
$\SU(4)$ rotating the transverse complex planes at the M2-brane
fixed point.}
\begin{equation}
 I^{\rm ADHM}_{n,1}
 =\frac{1}{n!}\sum_{\boldsymbol m\in\Z^n}
 \oint_{|s_a|=1}\prod_{a=1}^n
 \left[\frac{ds_a}{2\pi i s_a}\,
 p_2^{(m_a)_+}p_3^{(-m_a)_+}\right]\PE[f],
 \label{eq:20-adhm}
\end{equation}
where $(m)_+=\max(m,0)$. For each magnetic flux $m_a$ through
$S^2$, the monopole vacuum contributes
$(q_{\rm 3d}/t_{\rm 3d})^{|m_a|/2}\hat Q^{m_a}
=p_2^{(m_a)_+}p_3^{(-m_a)_+}$ by Table~\ref{tab:20-modes}.
In terms of the gauge holonomies $s_a$ around $S^1$ the
single-letter index is
\begin{equation}
 \begin{aligned}
 f={}&n-\frac{(1-p_1)(1-h)(1-p_2p_3)}{1-x}
             \sum_{a,b=1}^n x^{|m_a-m_b|/2}\frac{s_a}{s_b}\\
 &+\frac{\sqrt{p_1h}\,(1-p_2p_3)}{1-x}
             \sum_{a=1}^n x^{|m_a|/2}(s_a+s_a^{-1}).
 \end{aligned}
 \label{eq:20-adhm-letter}
\end{equation}
The first line includes the vector multiplet measure and the adjoint
hypermultiplet. The second comes from the fundamental hypermultiplet.
At fixed powers of the $p_i$ only finitely many fluxes contribute.
The only modes which can occur with arbitrarily large occupation
numbers at this order are the lowest modes of $\Phi_1$ between
colors of equal flux. Summing their occupations at fixed gauge
charges gives a rational function of $h$.

For $n=1$ the adjoint hypermultiplet is neutral. The remaining
$\U(1)$ gauge theory with one flavor is mirror to a free twisted
hypermultiplet~\cite{Kapustin:2011jm}. Its two scalars are the
monopoles $V_\pm$ of Table~\ref{tab:20-modes}. Combining the two
hypermultiplets gives
\begin{equation}
 I^{\rm ADHM}_{1,1}
 =\PE\!\left[
 \frac{p_1+p_2+p_3+h
 -x(p_1^{-1}+p_2^{-1}+p_3^{-1}+h^{-1})}{1-x}
 \right].
 \label{eq:20-adhm-one}
\end{equation}
This example illustrates why we kept the rational dependence on
$h$. At $p_i=0$ only $\Phi_1$ survives, giving
\begin{equation}
 \left.Y I^{\rm ADHM}_{1,1}\right|_{p_i=0}
 =\frac{Y}{1-h}\ \longrightarrow\
 -\frac{y^{N+1}}{1-y}.
 \label{eq:20-adhm-continue}
\end{equation}
Termwise substitution in $1+h+h^2+\cdots$ would give powers of
$y$ unbounded below. The continuation fixes both the sign and the
shift by one. The first correction removes the half-BPS generator
of degree $N+1$.

Now set $p_3=0$ at fixed $p_1,p_2,h$. Then $x=0$ and only
non-negative fluxes survive in~\eqref{eq:20-adhm}.
The factor $x^{|m_a-m_b|/2}$ decouples colors of different
fluxes, and the fundamental hypermultiplet contributes only at
zero flux. We may therefore sum the rank of each block of equal
flux independently. Using the two block integrals of
\cite{Okazaki:2026gwj} gives
\begin{align}
 \left.\sum_{n=0}^\infty Y^n I^{\rm ADHM}_{n,1}\right|_{p_3=0}
 &=\PE\!\left[\frac{Y}{(1-p_1)(1-h)}
 +\sum_{m=1}^{\infty}\frac{Yp_2^m(1-p_1h)}{(1-p_1)(1-h)}
 \right]\notag\\
 &=\PE\!\left[\frac{Y(1-p_1p_2h)}
 {(1-p_1)(1-p_2)(1-h)}\right].
 \label{eq:20-adhm-sum}
\end{align}
The zero-flux term sums the Hilbert series of the Higgs branches
$\operatorname{Sym}^{\ell}\C^2$ over the block rank $\ell$.
The second line generates the symmetric products of the single-brane
index~\eqref{eq:20-adhm-one} in this limit. Continuing as
in~\eqref{eq:20-gge} gives
\begin{equation}
 Y\,\frac{1-p_1p_2h}{1-h}
 \ \longrightarrow\ -\frac{y^N(y-p_1p_2)}{1-y}
 =-(y-p_1p_2)\sum_{k=N}^{\infty}y^k .
 \label{eq:20-gge-tail}
\end{equation}
The giants cancel the terms with $k\geq N$ in the supergravity
tower~\eqref{eq:20-gge-kk}, leaving
\begin{equation}
 \left.\mathcal I_N\right|_{p_3=0}
 \!=\!\PE\!\Biggl[\frac{y-p_1p_2}{(1-p_1)(1-p_2)}
 \biggl(\underbrace{\frac{y}{1-y}}_{\rm KK}
 -\underbrace{\frac{y^N}{1-y}}_{\rm M2}\biggr)\Biggr]
 \!=\!\PE\!\Biggl[\frac{y-p_1p_2}{(1-p_1)(1-p_2)}
 \sum_{k=1}^{N-1}y^k\Biggr].
 \label{eq:20-gge-cutoff}
\end{equation}
Since~\eqref{eq:20-fugacity-map} identifies $p_3$ with the instanton
fugacity, $\mathcal Z_N/\mathcal Z_1=1$ in this limit. We thus
recover the Nahm pole result for every $N$. Setting $p_1=p_2=0$
leaves the half-BPS generators of degrees $2,\ldots,N$.

For $K>1$ the constant mode of $\Phi_1$ on a single giant is
projected out, since it has orbifold charge one
(Table~\ref{tab:20-modes}). We now turn to the ADHM index on the
orbifold sphere. In section~\ref{sec:gge} we will see how a
collective mode of $K$ coincident giants first contributes at
$Y^K h^K$ in the $p_3=0$ limit and truncates the supergravity tower.

\section{M2-branes on \texorpdfstring{$S^2 / \Z_K$}{S2/ZK}}
\label{sec:m2-brane-index}
In this section, we compute the index of $n$ M2-branes wrapping $S^2/\Z_K$ using the three-dimensional $\cN=4$ $\U(n)$ ADHM theory. In addition to the usual ADHM fields, we take into account their coupling to the seven-dimensional gauge fields supported at the orbifold singularity. We then evaluate the index using supersymmetric localization~\cite{Kim:2009wb,Imamura:2011su}.

The index counts BPS states annihilated by the supercharge
\begin{equation}
    Q\equiv Q^{\Dot{+}+}_- \;,\qquad
    (j,R,r,L,T)=\left(-\frac12,\frac12,\frac12,0,0\right) \;,
\end{equation}
and its Hermitian conjugate $Q^\dagger$. Such states saturate the BPS bound
\begin{equation}
    \{Q,Q^\dagger\}=E-(R+r+j)\geq 0 \;,
\end{equation}
where $E$ is the Hamiltonian in radial quantization.

It is convenient to describe the theory in terms of the $\cN=2$ subalgebra containing $Q$ and $Q^\dagger$, for which $R+r$ is the R-charge and $R-r$ is a flavor charge. The $\cN=4$ vector multiplet decomposes into an $\cN=2$ vector multiplet and an adjoint chiral multiplet $\Phi_3$. The $\cN=4$ adjoint hypermultiplet decomposes into two $\cN=2$ adjoint chiral multiplets $\Phi_{1,2}$, while the $\cN=4$ fundamental hypermultiplet decomposes into two $\cN=2$ chiral multiplets $\phi$ and $\Tilde{\phi}$ in the fundamental and anti-fundamental representations, respectively. We collectively denote them by $\mathbf\Phi=(\Phi_{1,2,3},\phi,\Tilde{\phi})$.

We now take the $\Z_K$ quotient of $S^2$. The orbifold action~\eqref{eq:ADHM-orbifold}, with $\omega\equiv e^{2\pi i/K}$, 
\begin{equation}
    g=\exp\bigg(\frac{2\pi i}{K}(j+R+L)\bigg) = \omega^{j+R+L} \;,
\end{equation}
preserves half of the supersymmetries, including $Q$ and $Q^\dagger$.
We define the index as
\begin{equation}\label{SCI-tr}
    I_{n,K}^{\rm ADHM} = \Tr_{\mathcal{H}_{\rm BPS}(S^2/\Z_K)} \biggl[(-1)^F q^{R+r+2j}t^{R-r}z^{2L}\hat Q^T\biggr] \;,
\end{equation}
where the trace is taken over the BPS states on $S^2/\Z_K$. Here $T$ denotes the momentum along the M-theory circle. In section~\ref{sec:adhm-7d}, we discuss the relation between $T$ and the magnetic flux of the ADHM theory and introduce the flavor fugacities associated with the two orbifold fixed points, which we have suppressed in~\eqref{SCI-tr}.

\subsection{Gauge holonomies and magnetic flux}\label{sec:adhm-holonomy}
Since $S^2/\Z_K$ has orbifold singularities at the north and south poles, we must specify the allowed behavior of the fields near these points. We require the fields to be regular on the covering sphere $S^2$ and invariant under the orbifold action up to gauge transformations. In particular, we allow for nontrivial gauge holonomies around the two poles. 

To define these holonomies, we first note that $g^K$ acts as $-1$ on the fundamental and anti-fundamental scalars $\phi$ and $\Tilde{\phi}$, and trivially on the adjoint scalars $\Phi_{1,2,3}$. This is equivalent to the central gauge transformation $-\mathbf{1}_n$. We compensate for this sign by including the gauge transformation $e^{-\pi i/K}\mathbf{1}_n$ in each action of the orbifold generator. Let $U_N$ and $U_S$ denote the gauge holonomies at the north and south poles relative to this choice, where we use the same shift $\varphi\to\varphi+2\pi/K$ of the azimuthal angle at both poles. Since $U_N^K=U_S^K=\mathbf{1}_n$, we can parametrize them, up to gauge transformations, as
\begin{equation}\label{eq:adhm-pole-holonomies}
    U_N=\mathrm{diag}(\omega^{\eta_1},\ldots,\omega^{\eta_n})
    \;,\qquad
    U_S=\mathrm{diag}(\omega^{\eta'_1},\ldots,\omega^{\eta'_n})
    \;,
\end{equation}
with $\eta_a,\eta'_a\in\{0,\ldots,K-1\}$.

The two holonomies are not independent once the magnetic flux is specified. It suffices to consider gauge fields valued in the Cartan subalgebra, since the saddle points of the localization computation in section~\ref{sec:adhm-localization} are of this form. Let $m_a\in\Z$ be the magnetic flux of the $a$-th diagonal component through the covering sphere. In the gauge patches regular at the north and south poles, a field $X$ of unit charge under this component satisfies $X_S=e^{im_a\varphi}X_N$. The transition function therefore contributes an extra phase $\omega^{m_a}$ at the south pole, and we find
\begin{equation}\label{eq:bundle}
    \eta'_a=[\eta_a+m_a]_K \;,\qquad
    \frac{m_a}{K}=d_a+\frac{\eta'_a-\eta_a}{K} \;,\qquad
    d_a=\left\lfloor\frac{\eta_a+m_a}{K}\right\rfloor \;,
\end{equation}
where $[x]_K=x-K\lfloor x/K\rfloor$. The magnetic flux through $S^2/\Z_K$ is $m_a/K$, which is fractional in general. Its fractional part is fixed by the holonomies at the two poles, while $d_a$ is an integer. An orbifold sector is thus labeled by $(m_a,\eta_a)$, or equivalently by $(d_a,\eta_a,\eta'_a)$. In particular, for each fixed magnetic flux $m_a$, there are $K$ inequivalent choices of the gauge holonomy $\eta_a$.

\subsection{Seven-dimensional gauge fields}\label{sec:adhm-7d}
As reviewed in section~\ref{sec:brane}, the $A_{K-1}$ singularity at $z_4=z_5=0$ supports a seven-dimensional $\SU(K)$ gauge theory, which the M5-branes at $s=0$ divide into two halves.
The $n$ M2-branes extend along $\mathbb{R}_s\times\mathbb{C}_4$ and intersect the singular locus along $\mathbb{R}_s$. Under radial quantization of the M2-brane worldvolume theory, the two half-lines $s>0$ and $s<0$ are mapped to the north and south poles of $S^2/\Z_K$, respectively. The M2-branes therefore couple to the two seven-dimensional gauge fields at the two poles of $S^2/\Z_K$.

We now determine the charges of the M2-branes under the two $\SU(K)$ flavor symmetries and the rotation of the M-theory circle. In particular, we will express these charges in terms of the magnetic fluxes and gauge holonomies introduced in the previous subsection. 

In what follows, we will often work in the resolved geometry. Resolving the $A_{K-1}$ singularity gives a $K$-centered geometry with $K-1$ independent compact two-cycles. Reducing the three-form $C_3$ on these cycles yields the gauge fields of the Cartan subgroup $\U(1)^{K-1}$. M2-branes wrapping the compact two-cycles associated with the roots of $\SU(K)$ give rise to W-bosons. These become massless in the singular limit, enhancing the gauge symmetry from $\U(1)^{K-1}$ to $\SU(K)$~\cite{Sen:1997kz,DelZotto:2014hpa}.

We consider a single M2-brane wrapping $S^2/\Z_K$. Its coupling to the seven-dimensional gauge fields is governed by the Wess-Zumino (WZ) term
\begin{equation}
    S_{\rm WZ}=-i T_{\rm M2}\int_{\rm M2} C_3 \;.
\end{equation}
Let $A_\alpha^N$ and $A_\beta^S$, with $\alpha,\beta=0,\ldots,K-1$, denote the diagonal components of the two $\SU(K)$ gauge fields, satisfying $\sum_\alpha A_\alpha^N=\sum_\beta A_\beta^S=0$. We absorb $T_{\rm M2}$ into their normalization and introduce the corresponding flavor fugacities
\begin{equation}
    \mu_\alpha=\exp\left(i\oint_{S^1}A_\alpha^N\right) \;, \qquad \nu_\beta=\exp\left(i\oint_{S^1}A_\beta^S\right) \;, \qquad \prod_{\alpha=0}^{K-1}\mu_\alpha=\prod_{\beta=0}^{K-1}\nu_\beta=1 \;.
\end{equation}
Near either pole, the spatial part of the M2-brane is a disk. In the resolved geometry, the azimuthal circle can shrink at any one of the $K$ centers. Let $D_\alpha$ denote the disk ending at the center labeled by $\alpha$. Since the disks have the same boundary at infinity, $D_\alpha-D_\beta$ is a compact two-cycle associated with the root $e_\alpha-e_\beta$ of $\SU(K)$. The couplings of $D_\alpha$ and $D_\beta$ therefore differ by $A_\alpha-A_\beta$. Taking the traceless part, the charges of the $K$ disks are therefore $e_\alpha-\frac{1}{K}\sum_{\beta=0}^{K-1}e_\beta$, which are the weights of the fundamental representation of $\SU(K)$. Since $\sum_\alpha A_\alpha=0$, the disk $D_\alpha$ couples to $A_\alpha$.

The M2-brane intersects the two halves of the singular locus with opposite orientations. For disks $D_\alpha$ and $D_\beta$ at the north and south poles, the WZ term therefore reduces to
\begin{equation}\label{eq:WZ}
    S_{\rm WZ} =-i\oint_{S^1}(A_\alpha^N-A_\beta^S) \;.
\end{equation}
Treating the seven-dimensional gauge fields as background fields with flat connections along $S^1$, we obtain
\begin{equation}\label{eq:WZ2}
    e^{-S_{\rm WZ}}=\frac{\mu_\alpha}{\nu_\beta} \;.
\end{equation}
The $K^2$ choices of $(\alpha,\beta)$ reproduce the weights of the $(\mathbf K,\overline{\mathbf K})$ representation of $\SU(K)\times \SU(K)$ of the wrapped M2-brane~\cite{Fujiwara:2021xgu}.

We now wish to express the coupling~\eqref{eq:WZ2} in terms of the gauge fields of the ADHM theory. For a single M2-brane, the gauge group is $\U(1)$, and the magnetic flux $m$ and the discrete holonomies $\eta$ and $\eta'$ satisfy~\eqref{eq:bundle}. To determine the relation between the holonomy labels $(\eta,\eta')$ and the disk labels $(\alpha,\beta)$, we use the type IIA description in Table~\ref{tab:branes-flat-adhm}, obtained by reducing along the M-theory circle generated by $T=J_2-J_3$.

Under this reduction, the original M2-brane becomes a D2-brane extending along $\mathbb R_s\times\mathbb C_4/\Z_K$, while the Cartan components of the seven-dimensional gauge fields reduce to twisted Ramond-Ramond (RR) gauge fields localized at the orbifold fixed locus. The magnetic flux on the D2-brane carries D0-brane charge through the WZ coupling
\begin{equation}
    -\frac{i}{2\pi}\int_{\rm D2} C_1\wedge F \;,
\end{equation}
which gives rise to the BF coupling of the ADHM theory. An ordinary D0-brane dissolved in the D2-brane increases the magnetic flux through $S^2/\Z_K$ by one, or equivalently $m$ by $K$, leaving the holonomies at the two poles unchanged.

At the orbifold fixed locus, a D0-brane can split into $K$ fractional D0-branes, one for each irreducible representation of $\Z_K$~\cite{Douglas:1996sw}. They all carry the same untwisted D0-brane charge $1/K$ but are distinguished by their charges under the twisted RR gauge fields. In terms of the disks introduced above, these fractional D0-branes are described by D2-branes wrapping the compact two-cycles $D_{\alpha-1}-D_\alpha$, with $\alpha=0,\ldots,K-1$ understood modulo $K$~\cite{Diaconescu:1997br}. Their flavor charges are thus given by $e_{\alpha-1}-e_\alpha$, which sum to zero as required for an ordinary D0-brane.

To determine the momentum along the M-theory circle, we must distinguish the untwisted D0-brane charge from the quantized worldvolume flux of the wrapped D2-brane. The former receives a contribution from the background $B$-field through the WZ coupling of the wrapped D2-brane~\cite{Billo:2000yb},
\begin{equation}\label{eq:adhm-D0-charge}
    Q_{\rm D0}=\frac{1}{2\pi}\int_{D_{\alpha-1}-D_\alpha}(B+F_{\rm D2})=\frac{1}{K} \;,
\end{equation}
where $F_{\rm D2}$ denotes the worldvolume field strength of the wrapped D2-brane and we have absorbed the appropriate powers of $2\pi\alpha'$ into $B$. At the perturbative orbifold point, there is a nontrivial background $B$-field on the $K-1$ independent collapsing two-cycles~\cite{Billo:2000yb},
\begin{equation}
    \frac{1}{2\pi}\int_{D_{\alpha-1}-D_\alpha}B=\frac{1}{K} \;,\qquad \alpha=1,\ldots,K-1 \;.
\end{equation}
Since $D_{K-1}-D_0$ is minus the sum of these cycles, we have
\begin{equation}
    \frac{1}{2\pi}\int_{D_{K-1}-D_0}B=-\frac{K-1}{K} \;.
\end{equation}
From~\eqref{eq:adhm-D0-charge}, only the D2-brane wrapping $D_{K-1}-D_0$ carries a unit of worldvolume flux. This flux is identified with the quantized KK momentum when lifting to M-theory, as discussed in appendix~\ref{app:adhm-kk}. We find
\begin{equation}\label{eq:adhm-fractional-KK}
    T=\frac{1}{2\pi}\int_{D_{\alpha-1}-D_\alpha}F_{\rm D2}
    =\begin{cases}
        0 \;, & \alpha=1,\ldots,K-1 \;,\\
        1 \;, & \alpha=0 \;.
    \end{cases}
\end{equation}

Let us now identify these fractional D0-branes in the ADHM theory. From~\eqref{eq:bundle}, changing the gauge holonomy at one of the poles increases $m$ by one, corresponding to an increase of the magnetic flux through $S^2/\Z_K$ by $1/K$. We refer to such a transition as a fractional monopole.

Consider a fractional monopole at the south pole, which leaves $\eta$ unchanged and increases $\eta'$ by one modulo $K$. Its untwisted D0-brane charge is $1/K$. To determine which fractional D0-brane it corresponds to, we compare their couplings to the twisted RR gauge fields. As shown in appendix~\ref{app:adhm-rr}, the twisted charges of this fractional monopole agree with those of the D2-brane wrapping $D_{\eta'}-D_{\eta'+1}$. The transition therefore replaces the disk $D_{\eta'}$ at the south pole by $D_{\eta'+1}$ and carries the flavor fugacity $\nu_{\eta'}/\nu_{\eta'+1}$. Similarly, a fractional monopole at the north pole decreases $\eta$ by one and carries the flavor fugacity $\mu_{\eta-1}/\mu_\eta$.

Choosing the reference disks at the two poles to be $D_0$ and composing these transitions, we find that the sector $(\eta,\eta')$ carries the flavor weight $\mu_\eta/\nu_{\eta'}$. Comparing with~\eqref{eq:WZ2}, we conclude that
\begin{equation}\label{eq:adhm-weight}
    \alpha=\eta \;,\qquad \beta=\eta' \;,
\end{equation}
i.e., the holonomy at each pole labels the center at which the disk ends.

We can also determine the KK momentum of each sector using~\eqref{eq:adhm-fractional-KK}. Let us keep $\eta$ fixed and start from $m=0$, for which $\eta'=\eta$ and $T=0$. As we increase $m$ by one at a time, the KK momentum increases by one whenever $\eta'$ jumps from $K-1$ to $0$ and remains unchanged otherwise. For negative $m$, the same argument applies with the transitions reversed. We thus obtain
\begin{equation}\label{eq:adhm-T-one}
    T=\left\lfloor\frac{\eta+m}{K}\right\rfloor
    =d=\frac{m}{K}-\frac{\eta'-\eta}{K} \;.
\end{equation}
The first term in the last expression is the untwisted D0-brane charge measured by the BF coupling, while the second term accounts for the contribution of the background $B$-field. In particular, $K$ successive fractional monopoles restore the original holonomy and carry one unit of KK momentum, as expected for an ordinary D0-brane.

For example, for $K=3$ and $\eta=0$, the $m=1,2,3$ sectors contribute $\mu_0/\nu_1$, $\mu_0/\nu_2$ and $\hat Q\,\mu_0/\nu_0$, respectively. In general, a single M2-brane in the sector $(m,\eta,\eta')$ contributes as
\begin{equation}
    \hat Q^d\frac{\mu_\eta}{\nu_{\eta'}} \;.
\end{equation}

Now we generalize to $n$ M2-branes. Let $n_\alpha^N$ and $n_\beta^S$ denote the multiplicities of the eigenvalues $\omega^\alpha$ of $U_N$ and $\omega^\beta$ of $U_S$, respectively. They are given by
\begin{equation}\label{eq:adhm-multiplicities}
    n_\alpha^N=\frac{1}{K}\sum_{\ell=0}^{K-1}\omega^{-\alpha\ell}\Tr U_N^\ell \;,\qquad
    n_\beta^S=\frac{1}{K}\sum_{\ell=0}^{K-1}\omega^{-\beta\ell}\Tr U_S^\ell \;,
\end{equation}
where $\sum_{\alpha=0}^{K-1}n_\alpha^N=\sum_{\beta=0}^{K-1}n_\beta^S=n$. These multiplicities are discrete and gauge invariant. Together with the total magnetic flux, they define an orbifold sector, which is the same for all field configurations obeying the given boundary conditions. Since the couplings of coincident D2-branes are given by traces over the Chan-Paton indices, the charges of the individual branes add up. The coupling to the seven-dimensional gauge fields and the total momentum are therefore
\begin{align}
    S_{\rm 7d} &=-i\oint_{S^1}\left(\sum_{\alpha=0}^{K-1}n_\alpha^N A_\alpha^N-\sum_{\beta=0}^{K-1}n_\beta^S A_\beta^S\right) \;, \label{7d-effective-action}\\
    T&=\frac{1}{2\pi}\int_{S^2/\Z_K}\Tr F
    +\frac{1}{K}\left(\sum_{\alpha=0}^{K-1}\alpha\,n_\alpha^N-\sum_{\beta=0}^{K-1}\beta\,n_\beta^S\right) \;. \label{eq:adhm-total-T}
\end{align}
The first term in~\eqref{eq:adhm-total-T} is the charge measured by the usual BF coupling, while the second term is localized at the two poles. For $n=1$, we recover $e^{-S_{\rm 7d}}=\mu_\eta/\nu_{\eta'}$ and~\eqref{eq:adhm-T-one}. Neither of them requires a pairing between the eigenvalues of $U_N$ and $U_S$. Combining the two, we define the effective coupling
\begin{equation}\label{eq:effective-action}
    S_{\rm eff}=S_{\rm 7d}-iT\oint_{S^1}A_T \;,\qquad
    e^{-S_{\rm eff}}=\hat Q^T\prod_{\alpha=0}^{K-1}\mu_\alpha^{n_\alpha^N}\prod_{\beta=0}^{K-1}\nu_\beta^{-n_\beta^S} \;.
\end{equation}
It depends only on the total magnetic flux and the multiplicities, and is therefore constant in each orbifold sector. In particular, it is invariant under the supersymmetry transformations.

Accordingly, the Hilbert space on $S^2/\Z_K$ decomposes into orbifold sectors, and the index~\eqref{SCI-tr} is refined to
\begin{equation}\label{eq:adhm-index-refined}
    I_{n,K}^{\rm ADHM} = \Tr_{\mathcal{H}_{\rm BPS}(S^2/\Z_K)} \biggl[(-1)^F q^{R+r+2j}t^{R-r}z^{2L}\hat Q^T\prod_{\alpha=0}^{K-1}\mu_\alpha^{n_\alpha^N}\prod_{\beta=0}^{K-1}\nu_\beta^{-n_\beta^S}\biggr] \;,
\end{equation}
where $T$ is given by~\eqref{eq:adhm-total-T}.

Our derivation relies on two assumptions. First, the coupling~\eqref{eq:effective-action} accounts for the entire contribution of the two poles to the index, with no additional charged degrees of freedom. Second, the charges determined at the perturbative type IIA orbifold point, where $\SU(K)$ is broken to $\U(1)^{K-1}$, can be followed to the point of enhanced symmetry.

\subsection{Localization} \label{sec:adhm-localization}
Including the effective coupling~\eqref{eq:effective-action}, we compute the index~\eqref{eq:adhm-index-refined} as the path integral
\begin{equation}
    I_{n,K}^{\rm ADHM}
    =\sum_{\rm sectors} e^{-S_{\rm eff}}\int \mathcal{D}\Psi\, e^{-S_{\rm ADHM}} \;,
\end{equation}
where $\Psi$ collectively denotes the fields of the ADHM theory. The sum runs over the orbifold sectors defined in section~\ref{sec:adhm-7d}, and in each sector the path integral is taken over the field configurations with the corresponding boundary conditions. Here $S_{\rm ADHM}$ does not include the coupling to $A_T$, which is already contained in $S_{\rm eff}$. Since the orbifold generator $g$ commutes with $Q$, the supersymmetry transformations preserve the orbifold boundary conditions. We can therefore use the same $Q$-exact deformation as on $S^2\times S^1$ \cite{Imamura:2011su}. For the vector multiplet, it reads
\begin{align}
   S_{\rm def}^{\rm vector}
   &= \texttt{t} \int d^3x \sqrt{g} \Tr\biggl(\left|{*F}-\nabla\sigma-\sigma\,d\tau\right|^2+D^2\biggr) + {\rm fermions}  \;.
\end{align}
For the chiral multiplets, we use the deformation given in~\cite[(19)--(21)]{Imamura:2011su}.
We set the radius of $S^2$ to unity and parametrize $S^1$ by $x^3=\tau\sim\tau+\beta$.

Since the index is independent of the deformation parameter \texttt{t}, we take the limit \texttt{t}$\to\infty$. Then the path integral reduces to a Gaussian integral over fluctuations around each saddle point. The saddle point is determined by $*F-\nabla\sigma-\sigma\,d\tau=0$, i.e., 
\begin{equation}
   \nabla_\mu\sigma=F_{\theta\tau}=F_{\varphi\tau}=0\;,\qquad F_{\theta\varphi}=\sigma\sin\theta \;.
\end{equation}
The chiral multiplet fields vanish at the saddle point. 

We can simultaneously diagonalize $\sigma$ and the Wilson line around $S^1$. The monopole gauge potentials regular at the north and south poles are respectively given by
\begin{equation}
 A_{N,a}=\frac{m_a}{2}(1-\cos\theta)d\varphi\;,\qquad A_{S,a}=-\frac{m_a}{2}(1+\cos\theta)d\varphi \;,
\end{equation}
where $m_a$ is the integer magnetic flux through the covering sphere. The remaining background fields are
\begin{equation}
 \sigma_a=\frac{m_a}{2},\qquad A_{\tau,a}=-\frac{h_a}{\beta}\;, \qquad s_a=e^{ih_a},\qquad a=1,\ldots,n \;.
\end{equation}
Each saddle point is thus labeled by the fluxes $m_a$, the holonomies $\eta_a$ at the north pole and the Wilson lines $s_a$, while $\eta'_a$ and $d_a$ are determined by~\eqref{eq:bundle}.

At a saddle point, the gauge field is diagonal and~\eqref{eq:bundle} applies to each component. The total flux and the multiplicities are then given by $\frac{1}{2\pi}\int_{S^2/\Z_K}\Tr F=\sum_a m_a/K$ and $n_i^{N}=\#\{a\,|\,\eta_a=i\}$, $n_i^{S}=\#\{a\,|\,\eta'_a=i\}$, so that $T=\sum_a d_a$ and
\begin{equation}\label{eq:classical-final}
    e^{-S_{\rm eff}}
    =\prod_{a=1}^n\hat Q^{d_a}\frac{\mu_{\eta_a}}{\nu_{\eta'_a}} \;.
\end{equation}

We now compute the one-loop determinants around the monopole background. The fluctuation operators are locally identical to those on $S^2\times S^1$. We therefore follow~\cite{Imamura:2011su} and expand the fluctuations in monopole harmonics on $S^2$, restricting the spectrum to the modes satisfying the orbifold boundary conditions.

We consider a chiral multiplet $\Phi$ of R-charge $\Delta_\Phi$ and gauge weight $\rho$, and define
\begin{equation}
    \rho(m)=\sum_{a=1}^n\rho_a m_a \;,\qquad \rho(\eta)=\sum_{a=1}^n\rho_a\eta_a \;.
\end{equation}
Taking into account the central gauge transformation $e^{-\pi i/K}\mathbf{1}_n$ included in the orbifold action in section~\ref{sec:adhm-holonomy}, the internal orbifold charge of a chiral scalar is
\begin{equation}
    f_\Phi=R+L-\frac12\sum_{a=1}^n\rho_a \;.
\end{equation}
We summarize the relevant charges in Table~\ref{tab:chiral-charges}.
\begin{table}[htbp]
    \centering
    \begin{tabular}{c|c|ccc|c|c}
        \hline
        $\Phi$ & $\rho$ & $R$ & $r$ & $L$
        & $\Delta_\Phi$ & $f_\Phi$ \\
        \hline
        $\phi$ & $e_a$ & $\frac12$ & $0$ & $0$ & $\frac12$ & $0$ \\
        $\tilde \phi$ & $-e_a$ & $\frac12$ & $0$ & $0$ & $\frac12$ & $1$ \\
        $\Phi_1$ & $e_a-e_b$ & $\frac12$ & $0$ & $\frac12$ & $\frac12$ & $1$ \\
        $\Phi_2$ & $e_a-e_b$ & $\frac12$ & $0$ & $-\frac12$ & $\frac12$ & $0$ \\
        $\Phi_3$ & $e_a-e_b$ & $0$ & $1$ & $0$ & $1$ & $0$ \\
        \hline
    \end{tabular}
    \caption{Charges of the $\cN=2$ chiral multiplets of the ADHM theory.}
    \label{tab:chiral-charges}
\end{table}

The scalar monopole harmonics have angular momentum
\begin{equation}
    J=\frac{|\rho(m)|}{2}+\ell \;,\qquad \ell=0,1,\ldots \;,\qquad -J\leq j\leq J \;.
\end{equation}
On $S^2\times S^1$, the bosonic and fermionic fluctuations cancel pairwise except for the scalar modes with $j=J$ and the conjugate fermion modes with $j=J+1/2$~\cite{Imamura:2011su}. Their respective contributions to the letter index are
\begin{equation}\label{eq:unpaired-letters}
    q^{\Delta_\Phi+|\rho(m)|+2\ell}t^{R-r}z^{2L}\prod_{a=1}^n s_a^{\rho_a} \;,\qquad -q^{2-\Delta_\Phi+|\rho(m)|+2\ell}t^{r-R}z^{-2L}\prod_{a=1}^n s_a^{-\rho_a} \;.
\end{equation}
Since the orbifold generator commutes with $Q$, the same pairwise cancellation happens on the orbifold. It thus suffices to impose the orbifold projection on the modes in~\eqref{eq:unpaired-letters}.

In the gauge patch regular at the north pole, the azimuthal dependence of a scalar monopole harmonic is $e^{i(j-\rho(m)/2)\varphi}$. The unpaired scalar mode satisfies the orbifold boundary condition if
\begin{equation}
    J-\frac{\rho(m)}{2}+f_\Phi\equiv\rho(\eta)\pmod K \;.
\end{equation}
Similarly, the conjugate fermion has gauge weight $-\rho$ and internal orbifold charge $1/2-f_\Phi$. Its orbifold boundary condition requires
\begin{equation}
    J+1+\frac{\rho(m)}{2}-f_\Phi\equiv-\rho(\eta)\pmod K \;.
\end{equation}
Then the lowest allowed values of $\ell$ for the bosonic and fermionic modes are respectively
\begin{align}
    \ell_B&=\left[\rho(\eta)-f_\Phi-\max(0,-\rho(m))\right]_K \;,\notag\\
    \ell_F&=\left[f_\Phi-1-\rho(\eta)-\max(0,\rho(m))\right]_K \;.
    \label{eq:orbifold-modes}
\end{align}
The remaining modes are obtained by increasing $\ell$ in steps of $K$. Summing over the allowed modes, we obtain the letter index
\begin{equation}\label{eq:chiral-letter}
    f_{\rm chiral}^{\Phi,\rho} =\frac{q^{|\rho(m)|}}{1-q^{2K}}\left(q^{\Delta_\Phi+2\ell_B}t^{R-r}z^{2L}\prod_{a=1}^n s_a^{\rho_a} -q^{2-\Delta_\Phi+2\ell_F}t^{r-R}z^{-2L}\prod_{a=1}^n s_a^{-\rho_a}\right) \;.
\end{equation}
We have imposed the orbifold boundary conditions in the north patch. Using~\eqref{eq:bundle}, we can equivalently express the result in terms of the holonomies at the south pole as
\begin{align}
    \ell_B&=\left[\rho(\eta')-f_\Phi-\max(0,\rho(m))\right]_K \;,\notag\\
    \ell_F&=\left[f_\Phi-1-\rho(\eta')-\max(0,-\rho(m))\right]_K \;.
\end{align}

For the vector multiplet, the cancellation between the gauge field, scalar, gaugino and ghost fluctuations on $S^2\times S^1$ leaves the following contribution for each root $e_a-e_b$~\cite{Kim:2009wb,Imamura:2011su},
\begin{equation}
    -s_as_b^{-1}q^{|m_a-m_b|} \;.
\end{equation}
For $m_a\neq m_b$, this contribution arises from an unpaired gaugino mode with
\begin{equation}
    j=\frac{|m_a-m_b|-1}{2} \;,\qquad R+L=\frac12 \;.
\end{equation}
The orbifold projection therefore requires
\begin{equation}\label{eq:vector-projection}
    \eta_a-\eta_b\equiv\frac{|m_a-m_b|-(m_a-m_b)}{2}=\max(0,m_b-m_a)\pmod K \;.
\end{equation}
For $m_a=m_b$, a constant gauge transformation survives the orbifold projection only when $\eta_a=\eta_b$. The corresponding contribution to the Haar measure is included by extending~\eqref{eq:vector-projection} to $m_a=m_b$. We obtain
\begin{equation}\label{eq:vector-letter}
    f_{\rm vector} =-\sum_{a\neq b}s_a s_b^{-1}\,q^{|m_a-m_b|} \delta_{[\eta_a-\eta_b-\max(0,m_b-m_a)]_K,\,0} \;.
\end{equation}

In addition to the letter indices, the one-loop determinants contain zero-point contributions. Following~\cite{Kim:2009wb,Imamura:2011su}, we evaluate them by
\begin{equation}\label{eq:zero-point-prescription}
    \log Z_0=\frac12\left.\frac{d}{d\epsilon}
    f_{\rm tot}(q^\epsilon,t^\epsilon,z^\epsilon,s_a^\epsilon)
    \right|_{\epsilon=0} \;,
\end{equation}
where
\begin{equation}
    f_{\rm tot}=f_{\rm vector}
    +\sum_{\Phi\in\mathbf{\Phi}}\sum_{\rho\in\mathcal R_\Phi}
    f_{\rm chiral}^{\Phi,\rho} \;.
\end{equation}
Here the magnetic fluxes and discrete gauge holonomies are held fixed.

The zero-point contributions of the $\cN=4$ vector multiplet and the adjoint hypermultiplet cancel also after the orbifold projection. The only nonvanishing contribution comes from the fundamental hypermultiplet. 
From~\eqref{eq:bundle} and~\eqref{eq:orbifold-modes}, we find that for the fundamental chiral multiplet $\phi$,
\begin{equation}
    \frac{|m_a|+\ell_B+\ell_F+1-K}{K}
    =\left|\left\lfloor\frac{\eta_a+m_a}{K}\right\rfloor\right|
    =|d_a| \;,
\end{equation}
and the same holds for $\Tilde\phi$, for which the values of $\ell_B$ and $\ell_F$ are exchanged. The zero-point contribution is thus given by
\begin{equation}\label{eq:zero-point}
    Z_0=\prod_{a=1}^n\left(\frac qt\right)^{\frac{|d_a|}{2}} \;,
\end{equation}
which reduces to the familiar result on $S^2\times S^1$ for $K=1$. Note that $Z_0$ depends on the integer $d_a$ and not on the fractional flux $m_a/K$, in accordance with the identification of $d_a$ with the KK momentum in section~\ref{sec:adhm-7d}.

Taking the plethystic exponential, we obtain the one-loop determinants
\begin{align}
    Z_{\rm chiral}
    &=\prod_{\Phi\in\mathbf{\Phi}}\prod_{\rho\in\mathcal R_\Phi}
    \frac{\left(q^{2-\Delta_\Phi+|\rho(m)|+2\ell_F}t^{r-R}z^{-2L}\prod_{a=1}^n s_a^{-\rho_a};q^{2K}\right)_\infty}
    {\left(q^{\Delta_\Phi+|\rho(m)|+2\ell_B}t^{R-r}z^{2L}\prod_{a=1}^n s_a^{\rho_a};q^{2K}\right)_\infty}
    \;,\label{eq:chiral-det}\\
    Z_{\rm vector}
    &=\prod_{\substack{a\neq b\\
    \eta_a-\eta_b\equiv\max(0,m_b-m_a)\pmod K}}
    \left(1-\frac{s_a}{s_b}q^{|m_a-m_b|}\right)
    \;.\label{eq:vector-det}
\end{align}
Combining the classical contribution~\eqref{eq:classical-final}, the zero-point contribution~\eqref{eq:zero-point} and the one-loop determinants, we finally obtain
\begin{equation}\label{eq:ADHM-orbifold-index}
    I_{n,K}^{\rm ADHM} =\frac{1}{n!}\sum_{m\in\Z^n}\sum_{\eta\in\Z_K^n} \oint\prod_{a=1}^n\left[\frac{ds_a}{2\pi i s_a}\, \hat Q^{d_a} \left(\frac qt\right)^{|d_a|/2} \frac{\mu_{\eta_a}}{\nu_{\eta'_a}} \right] Z_{\rm vector}Z_{\rm chiral} \;.
\end{equation}
Here the integration contours are unit circles, and $\eta'_a$ and $d_a$ are determined by~\eqref{eq:bundle}. We sum over all magnetic fluxes and holonomies and divide by the order of the Weyl group of $\U(n)$. Equivalently, one may sum over inequivalent configurations $(m,\eta)$ and divide by the order of the Weyl group of the unbroken gauge symmetry.

As a check, let us consider the contribution at order $q^0$ for a single M2-brane. It follows from~\eqref{eq:zero-point} that only the sectors with $d=0$, or equivalently $m=\eta'-\eta$, contribute at this order. For each pair $(\eta,\eta')$, the one-loop determinants start at order $q^0$ with unit coefficient, and the holonomy integral gives one. We thus find
\begin{equation}\label{eq:adhm-bifundamental}
    \left.I_{1,K}^{\rm ADHM}\right|_{q^0}
    =\sum_{\eta,\eta'=0}^{K-1}\frac{\mu_\eta}{\nu_{\eta'}}
    =\chi_{\mathbf K}(\mu)\chi_{\overline{\mathbf K}}(\nu) \;.
\end{equation}
These states form a single bifundamental representation of $\SU(K)\times \SU(K)$, in agreement with~\cite{Fujiwara:2021xgu}. Had we identified $T$ with $m/K$, the different weights would have carried different powers of $\hat Q$, in conflict with the fact that the M-theory circle rotation commutes with both flavor symmetries.

\section{M5-branes probing \texorpdfstring{$\C^2 / \Z_K$}{C2/ZK}}
\label{sec:m5-brane-index}

In this section, we consider the superconformal index of the 6d $ \mathcal{N}=(1,0) $ theory on the worldvolume of $ N $ M5-branes probing the $ \mathbb{C}^2/\mathbb{Z}_K $ singularity. The $ \mathcal{N}=(1,0) $ superconformal index is defined as
\begin{align}\label{eq:10index}
    \mathcal{I} = \Tr \Bigl[ (-1)^F e^{-\beta\{Q,Q^\dagger\}} t^{2E-2R} \prod_{j=1}^3 z_j^{J_j} \prod_a \mu_a^{F_a} \Bigr] \, , \qquad z_1z_2z_3 = 1 \, ,
\end{align}
where $ E $ is the scaling dimension, $ R $ is the Cartan generator of the $ \mathrm{SU}(2)_R $ R-symmetry, $ J_{1,2,3} $ are the three commuting rotation generators acting on $ S^5 $, and $ F_a $ are the flavor charges. The trace runs over states on $ S^5 $, with contributions only from states satisfying the BPS condition
\begin{align}
    \{Q, Q^\dagger\} = E - J_1 -J_2 - J_3 -4R = 0 \, .
\end{align}
Extending the prescription for the $ \mathcal{N}=(2,0) $ theory in section~\ref{sec:brane-M5}, we propose to compute this index from the 5d instanton partition function.

\subsection{6d index and orbifold Nahm pole}\label{sec:orb-nahm}

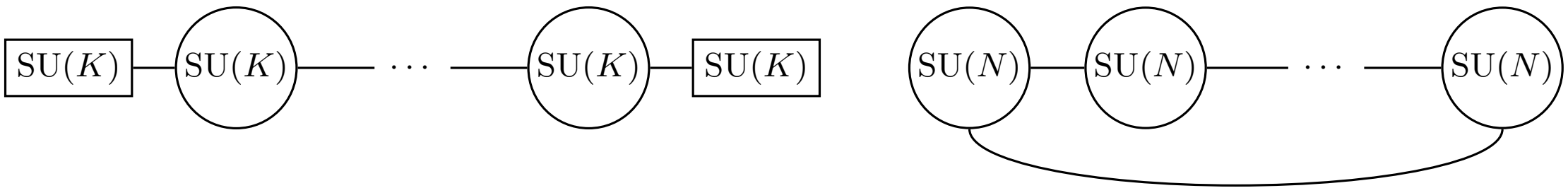
\begin{figure}
    \centering
    \begin{subfigure}[t]{.535\linewidth}
        \centering
        \begin{tikzpicture}[semithick,x=.805cm,font=\footnotesize,baseline=0pt,
            quiver gauge/.append style={inner sep=1.2pt}]
            \path[use as bounding box] (-4.9,-1.18) rectangle (4.9,.72);
            \node[quiver flavor] (plus) at (-4,0) {$ \mathrm{SU}(K) $};
            \node[quiver gauge] (first) at (-2.05,0) {$ \mathrm{SU}(K) $};
            \node (middle) at (0,0) {$ \cdots $};
            \node[quiver gauge] (last) at (2.05,0) {$ \mathrm{SU}(K) $};
            \node[quiver flavor] (minus) at (4,0) {$ \mathrm{SU}(K) $};
            \draw (plus) -- (first) -- (middle);
            \draw (middle) -- (last) -- (minus);
        \end{tikzpicture}
        \caption{6d linear quiver with $ N-1 $ gauge nodes}
    \end{subfigure}\hfill%
    \begin{subfigure}[t]{.445\linewidth}
        \centering
        \begin{tikzpicture}[semithick,x=.805cm,font=\footnotesize,baseline=0pt,
            quiver gauge/.append style={inner sep=1.2pt}]
            \path[use as bounding box] (-4,-1.18) rectangle (4,.72);
            \node[quiver gauge] (zero) at (-3.1,0) {$\mathrm{SU}(N)$};
            \node[quiver gauge] (one) at (-1.05,0) {$\mathrm{SU}(N)$};
            \node (dots) at (1.05,0) {$\cdots$};
            \node[quiver gauge] (endnode) at (3.1,0) {$\mathrm{SU}(N)$};
            \draw (zero) -- (one) -- (dots);
            \draw (dots) -- (endnode);
            \draw (zero.south)
                .. controls +(0,-.30) and (-1.71,-1.10) .. (0,-1.10)
                .. controls (1.71,-1.10) and +(0,-.30) .. (endnode.south);
        \end{tikzpicture}
        \caption{5d circular quiver with $ K $ gauge nodes}
    \end{subfigure}
    \caption{Worldvolume theory of $ N $ M5-branes probing $\mathbb C^2/\mathbb Z_K$ (a) on the tensor branch and (b) after circle compactification.}
    \label{fig:m5-quivers}
\end{figure}

Let us consider the $ N $ M5-branes probing the $ \mathbb{C}^2/\mathbb{Z}_K $ singularity shown in Table~\ref{tab:branes-flat}. Separating the M5-branes along the $ \mathbb{R}_s $ direction takes the 6d theory onto its tensor branch. The low-energy theory is a linear quiver gauge theory with $ \mathrm{SU}(K)^{N-1} $ gauge group and bifundamental hypermultiplets between adjacent gauge nodes \cite{DelZotto:2014hpa}. At each end of the quiver, $ K $ hypermultiplets transform in the fundamental representation of the $ \mathrm{SU}(K) $ gauge group. Each set of $ K $ fundamental hypermultiplets carries an independent $ \mathrm{SU}(K) $ flavor symmetry, while an additional $ \mathrm{U}(1) $ flavor symmetry arises from an isometry of the $ \mathbb{C}^2/\mathbb{Z}_K $ singularity. Upon circle compactification, the 6d SCFT admits a description in terms of a 5d $ \mathcal{N}=1 $ circular quiver gauge theory with $ \mathrm{SU}(N)^K $ gauge group and a bifundamental hypermultiplet on each link \cite{Haghighat:2013tka}. These quiver descriptions are presented in Figure~\ref{fig:m5-quivers}.

We now reduce along the M-theory circle as in section~\ref{sec:brane-M5} to obtain the type IIA picture in Table~\ref{tab:branes-flat-5d}. The $ N $ D4-branes end on the D6-brane at the $ (\mathbb{C}_{34} \times \mathbb{C}_5)/\mathbb{Z}_K $ orbifold singularity. In radial quantisation with periodically identified radial time, the resulting 5d theory on the D4-branes is defined on $ S^1 \times \HS^4 $. Setting $ p_j=t^2 z_j $, we can rewrite the 6d index \eqref{eq:10index} as a trace over BPS states:
\begin{align}\label{eq:10index-p}
    \mathcal{I}_{N,K} = \Tr \biggl[ (-1)^F p_1^{J_1+R} p_2^{J_2+R} p_3^{J_3+R} u^{F_{\mathrm{orb}}} \prod_{\alpha=0}^{K-1} \mu_\alpha^{F_{\mu,\alpha}} \nu_\alpha^{F_{\nu,\alpha}} \biggr] \, ,
\end{align}
where $ (\mu_\alpha, \nu_\alpha, u) $ are the flavor fugacities for the $ \mathrm{SU}(K) \times \mathrm{SU}(K) \times \mathrm{U}(1) $ global symmetry, with $ \prod_\alpha \mu_\alpha = \prod_\alpha \nu_\alpha = 1 $. The generator $ F_{\mathrm{orb}} $ corresponds to $ J_5-J_4 $ in the brane picture shown in Table~\ref{tab:branes-flat}, while the Cartan generator of the R-symmetry is $ R=-(J_4+J_5)/2 $. As in \eqref{eq:instantonZ}, the 5d partition function on $ \Omega $-deformed $ S^1 \times \mathbb{R}^4 $ is
\begin{align}\label{eq:10-5d-Z}
    Z = \Tr \biggl[ (-1)^F q_1^{J_1+R} q_2^{J_2+R} \prod_{\alpha=0}^{K-1} \biggl( \mathfrak{q}_\alpha^{k_\alpha} m_\alpha^{F_\alpha^{\mathrm{bifund}}} \prod_{i=1}^N v_{\alpha i}^{\Pi_{\alpha i}} \biggr) \biggr] \, ,
\end{align}
where the trace runs over the BPS states of the 5d theory on $ \mathbb{R}^4 $. Here $ \mathfrak{q}_\alpha $ and $ v_{\alpha i} $ are the instanton and $ \mathrm{SU}(N) $ gauge fugacities of the $ \alpha $-th gauge node, respectively, with $ \prod_i v_{\alpha i}=1 $ for all $ \alpha $, $ k_\alpha $ is the instanton number at the $ \alpha $-th node, and $ m_\alpha $ is the exponentiated mass parameter of the bifundamental hypermultiplet between the $ \alpha $-th and $ (\alpha+1) $-th gauge nodes. We label the 5d gauge nodes cyclically by $ \alpha \in \mathbb{Z}_K $. We take the bifundamental scalar field $ Q_\alpha $ in the $ (\bar{\mathbf{N}}_\alpha, \mathbf{N}_{\alpha+1}) $ representation to have charge $ F_\alpha^{\mathrm{bifund}}=1 $. These scalars arise from the $ \mathbb{Z}_K $ orbifold projection of the scalar field $ X_- $ introduced in section~\ref{sec:brane-M5}, which describes transverse fluctuations of the D4-branes in the $ z_5 $-plane. The projection of $ X_+ $ gives their Hermitian conjugates $ Q_\alpha^\dagger $ \cite{Heckman:2016xdl}.

As in section~\ref{sec:brane-M5}, the rotations generated by $ J_1 $ and $ J_2 $ descend to the two rotations of the D4-brane worldvolume. Identifying the 6d $ \mathrm{SU}(2)_R $ R-symmetry with the 5d R-symmetry, we obtain $ q_1=p_1 $ and $ q_2=p_2 $. We next express the momentum along the M-theory circle in terms of the 6d charges as $ P=J_3-J_4 = J_3 + R + F_{\mathrm{orb}}/2 $. Thus $ p_3^{J_3+R} u^{F_{\mathrm{orb}}} = p_3^P (\sqrt{p_3}/u)^{-F_\mathrm{orb}} $ in the 6d index \eqref{eq:10index-p}. The fugacity $ p_3 $ counts KK momentum, which corresponds to the D0-brane charge upon circle reduction. At the orbifold singularity, a D0-brane can split into $ K $ fractional D0-branes, each representing one instanton at the corresponding gauge node \cite{Douglas:1996sw}. Thus, the sector with $ (k_0,\cdots,k_{K-1}) = (1,\cdots,1) $ carries one unit of KK momentum \cite{Haghighat:2013tka}. Its fugacity is therefore $ \prod_\alpha \mathfrak{q}_\alpha=p_3 $. The bifundamental scalar $ Q_\alpha $ has $ F_{\mathrm{orb}}=-1 $ since it descends from $ X_- $. The diagonal mass fugacity $ (\prod_\alpha m_\alpha)^{1/K} $ couples to $ \sum_\alpha F_{\alpha}^{\mathrm{bifund}} = -F_{\mathrm{orb}} $, which gives \cite{Bah:2017gph}
\begin{align}\label{eq:10-prodm}
    \prod_{\alpha=0}^{K-1} m_\alpha = \left( \frac{\sqrt{p_3}}{u} \right)^K = \left( \frac{y}{\sqrt{p_1 p_2}} \right)^K \, ,
\end{align}
where $ y=t^3/u $ and $ p_1 p_2 p_3 = t^6 $. To fix the individual instanton fugacities and mass parameters, we match the flavor charges of the 5d one-instanton operators with those of the 6d flavor currents \cite{Tachikawa:2015mha, Bah:2017gph}. Assigning the KK fugacity $ p_3 $ to the 0th node, we obtain
\begin{align}
    \frac{\mathfrak{q}_\alpha}{p_3^{\delta_{\alpha0}}} \Bigl( \frac{m_\alpha}{m_{\alpha-1}} \Bigr)^{N/2} = \frac{\mu_\alpha}{\mu_{\alpha-1}} \, , \quad
    \frac{\mathfrak{q}_\alpha}{p_3^{\delta_{\alpha0}}} \Bigl( \frac{m_\alpha}{m_{\alpha-1}} \Bigr)^{-N/2} = \frac{\nu_\alpha}{\nu_{\alpha-1}} \, .
\end{align}
Using \eqref{eq:10-prodm}, we find
\begin{align}\label{eq:10-mass-map}
    \mathfrak{q}_\alpha = p_3^{\delta_{\alpha0}} \left( \frac{\mu_\alpha \nu_\alpha}{\mu_{\alpha-1} \nu_{\alpha-1}} \right)^{1/2} \, , \quad
    m_\alpha = \frac{y}{\sqrt{p_1 p_2}} \left( \frac{\mu_\alpha}{\nu_\alpha} \right)^{1/N} \, .
\end{align}
It remains to determine the Coulomb parameters $ v_{\alpha i} $ from the boundary condition.

For Dirichlet boundary conditions on the vector multiplets, the $ v_{\alpha i} $ are fugacities for the $ \mathrm{SU}(N)^K $ boundary global symmetry. Near the fixed locus $ S^1 \times S^3 $ at $ z_3=0 $, the M5-brane worldvolume in Table~\ref{tab:branes-flat} is locally $ S^1 \times S^3 \times D^2 $, where the reduction circle acts by rotating the disk $ D^2 $ in the $ z_3 $-plane. This local description suggests a relation to punctures in class $ \mathcal{S}_K $ theories, which arise by compactifying the same 6d theory on a punctured Riemann surface \cite{Gaiotto:2009we, Gaiotto:2015usa}. A puncture represents a codimension-2 defect of the 6d theory localised at a point on the Riemann surface. In a small disk centered at this point, reduction along the angular direction leaves the radial coordinate, and the defect specifies a boundary condition for the 5d theory at the endpoint. A maximal (full) puncture corresponds to a Dirichlet boundary condition for the vector multiplets in the 5d gauge theory. The $ \mathrm{SU}(N)^K $ boundary symmetry is then the flavor symmetry of the puncture. Of the two 4d chiral multiplets in each bifundamental hypermultiplet, one obeys a Dirichlet boundary condition, while the boundary value of the scalar $ Q_\alpha $ in the other is identified with the corresponding mesonic operator of the maximal puncture \cite{Gaiotto:2015usa}.

Completely closing this maximal puncture by giving expectation values to the mesons removes the boundary flavor symmetry. Since we are considering the index \eqref{eq:10index-p} without a defect at $ z_3=0 $, we propose to use the boundary condition resulting from this closure. For $ K=1 $, complete closure gives the Nahm pole boundary condition \eqref{eq:Nahm} with the principal embedding $ \rho $ in 5d maximal SYM \cite{Chacaltana:2012zy}. When $ K>1 $, the theory contains the adjoint scalar $ X_{3\alpha} $ in the $ \alpha $-th vector multiplet and the scalar $ Q_\alpha $ in the bifundamental hypermultiplet on the link from the $ \alpha $-th node to the $ (\alpha+1) $-th node. For complete closure, the boundary condition is expected to flow to an \emph{orbifold Nahm pole} boundary condition given by \cite{Gaiotto:2015usa}
\begin{align}
    X_{3\alpha} = \frac{A_\alpha}{r} + \mathcal{O}(1) \, , \quad
    Q_\alpha = \frac{B_\alpha}{r} + \mathcal{O}(1) \, ,
\end{align}
for $ r\to 0^+ $, where $ r $ is the distance to the boundary. The residue $ A_\alpha $ is a traceless Hermitian $ N\times N $ matrix in the adjoint representation of the $ \alpha $-th $ \mathrm{SU}(N) $ gauge node and $ B_\alpha $ is an $ N\times N $ complex matrix in the bifundamental representation. The residues satisfy
\begin{align}\label{eq:orbifold-Nahm}
    A_{\alpha} = \frac{1}{2}(B_\alpha^\dagger B_\alpha - B_{\alpha-1} B_{\alpha-1}^\dagger)_0 \, , \quad
    B_\alpha = B_\alpha A_\alpha - A_{\alpha+1} B_\alpha \, .
\end{align}
Here, $ (M)_0 = M-\Tr(M)/N $ is the traceless part of a matrix $ M $, and the factor $ 1/2 $ ensures that we recover $ [B_0^\dagger, B_0] = 2A_0 $ with $ A_0 = \rho(\mathfrak{t}_3) $ and $ B_0 = \rho(\mathfrak{t}_-) $ for $ K=1 $. In this case, the principal Nahm pole follows from the D4-D6 construction \cite{Witten:2011zz}. Although a direct derivation for $ K>1 $ from the D4-D6 system at the orbifold singularity is lacking, we propose to use the orbifold Nahm pole boundary condition to compute the 6d superconformal index \eqref{eq:10index-p} from the 5d instanton partition function. See also \cite{Bason:2026qbc} for a related discussion in 4d.

We assemble the $ N\times N $ matrices $ A_\alpha $ and $ B_\alpha $ into $ KN\times KN $ matrices $ A $ and $ B $ with blocks $ A_{\alpha,\alpha} = A_\alpha $ and $ B_{\alpha+1,\alpha} = B_\alpha $, all other blocks being zero. The second equation of the orbifold Nahm pole condition \eqref{eq:orbifold-Nahm} is $ [A,B]=-B $, which implies that $ B $ is nilpotent and $ B^{KN}=0 $. In a suitable basis, $ B $ takes the Jordan normal form with non-zero entries only on the first subdiagonal. As in the case of the ordinary Nahm pole, the sizes of the Jordan blocks define a partition of $ KN $. In the presence of the orbifold, each Jordan block carries an additional $ \mathbb{Z}_K $ grading determined by its starting node \cite{Heckman:2016xdl}. To close the maximal puncture completely, we give expectation values to $ K(N-1) $ meson components \cite{Gaiotto:2015usa}. Accordingly, we take $ B $ to have a single non-trivial Jordan block of size $ K(N-1)+1 $, with one non-zero subdiagonal entry for each meson expectation value. We choose the grading for which this block starts at the 0th node where we assigned the KK fugacity in \eqref{eq:10-mass-map}. In a suitable basis that diagonalizes each $ A_\alpha $, the non-zero entries of $ B $ are given by
\begin{align}\label{eq:Nahm-block}
    (B_\alpha)_{ii},\ (B_{K-1})_{i+1,i} \neq 0 \, , \quad (0 \leq \alpha \leq K-2,\ 1 \leq i \leq N-1) \, .
\end{align}
Besides the block of size $ K(N-1)+1 $, the Jordan normal form of $ B $ contains $ K-1 $ blocks of size one, corresponding to the partition
\begin{align}
    \bigl[K(N-1)+1,\, 1^{K-1}\bigr] \, .
\end{align}
For example, when $ (N,K)=(2,2) $, the only non-zero entries in $ B $ are $ (B_0)_{11} $ and $ (B_1)_{21} $. The block matrix $ B $ and its Jordan normal form $ \operatorname{Jordan}(B) $ are
\begin{align}
    B = \begin{pmatrix} 0 & B_1 \\ B_0 & 0 \end{pmatrix} , \quad
    B_0 = \begin{pmatrix} b_0 & 0 \\ 0 & 0 \end{pmatrix} , \quad
    B_1 = \begin{pmatrix} 0 & 0 \\ b_1 & 0 \end{pmatrix} , \quad
    \operatorname{Jordan}(B) = \begin{pmatrix} 0 & 0 & 0 & 0 \\ 1 & 0 & 0 & 0 \\ 0 & 1 & 0 & 0 \\ 0 & 0 & 0 & 0 \end{pmatrix} ,
\end{align}
where the partition corresponding to $ \operatorname{Jordan}(B) $ is $ [3,1] $.

We fix the Coulomb parameters appearing in the 5d instanton partition function by requiring that the orbifold Nahm pole boundary condition \eqref{eq:orbifold-Nahm} be consistent with the twisted boundary conditions of the scalar fields along the temporal $ S^1 $. The scalar $ X_{3\alpha} $ is in the adjoint representation and is neutral under the R-symmetry, while $ Q_\alpha $ is in the bifundamental representation and has $ R=1/2 $ and $ F_\alpha^{\mathrm{bifund}}=1 $. The boundary conditions therefore satisfy
\begin{align}\label{eq:orb-consistency}
    V_\alpha A_\alpha V_\alpha^{-1} = A_\alpha \, , \quad
    \sqrt{q_1 q_2} m_\alpha V_{\alpha+1} B_\alpha V_{\alpha}^{-1} = B_\alpha \, ,
\end{align}
where $ V_{\alpha} = \diag(v_{\alpha 1},\cdots, v_{\alpha N}) $. The first equation allows us to diagonalize $ V_\alpha $ and $ A_\alpha $ simultaneously. For each non-zero entry $ (B_\alpha)_{ij} $, the second equation reduces to
\begin{align}\label{eq:10-higgsing}
    \sqrt{q_1 q_2} m_\alpha \frac{v_{\alpha+1,i}}{v_{\alpha j}} = 1 \, ,
\end{align}
where the node index $ \alpha $ takes values in $ \mathbb{Z}_K $. Using \eqref{eq:10-mass-map} and \eqref{eq:Nahm-block}, we obtain
\begin{align}\label{eq:10-coulomb-fix}
    v_{0i} = y^{K(N+1-2i)/2} \, , \quad
    v_{\alpha i} = y^{K(N+1-2i)/2-\alpha} \biggl( \prod_{\beta=0}^{\alpha-1} \frac{\nu_\beta}{\mu_\beta} \biggr)^{1/N} \, .
\end{align}
The first expression holds for $ 1 \leq i \leq N $, and the second for $ 1 \leq \alpha \leq K-1 $ and $ 1 \leq i < N $. The remaining fugacity $ v_{\alpha N} $ at each node is determined by the constraint $ \prod_i v_{\alpha i} = 1 $.

\subsection{6d index from the 5d partition function}

We now apply the orbifold Nahm pole prescription to compute the superconformal index of the worldvolume theory of $ N $ M5-branes probing the orbifold singularity $ \mathbb{C}^2/\mathbb{Z}_K $. Its circle reduction is the 5d $ \mathrm{SU}(N)^K $ circular quiver gauge theory shown in Figure~\ref{fig:m5-quivers}(b). The 5d partition function \eqref{eq:10-5d-Z} on $ \Omega $-deformed $ S^1 \times \mathbb{R}^4 $ factorizes as
\begin{align}
    Z = Z_{\mathrm{pert}} \cdot Z_{\mathrm{inst}} \, ,
\end{align}
where the 1-loop contribution of vector multiplets and bifundamental hypermultiplets is
\begin{equation}\label{eq:10-pert} \hspace{-1.4em}
    Z_{\mathrm{pert}} \!
    =\! \PE \Biggl[ \sum_{\alpha=0}^{K-1} \frac{-q_1 q_2}{(1-q_1)(1-q_2)} \biggl( \sum_{i,j=1}^{N} \frac{v_{\alpha i}}{v_{\alpha j}} - 1 \biggr) + \sum_{\alpha=0}^{K-1} \sum_{i,j=1}^{N} \frac{\sqrt{q_1 q_2}}{(1-q_1)(1-q_2)} \frac{ m_{\alpha} v_{\alpha+1, i}}{v_{\alpha j}} \Biggr] .
\end{equation}
The instanton sum can be computed from the ADHM construction of the instanton moduli space \cite{Hwang:2014uwa, Benvenuti:2016dcs}. The result is given by
\begin{align}\label{eq:10-inst}
    \mathcal{Z}_{N,K} =
    \sum_{Y_0,\ldots,Y_{K-1}} \prod_{\alpha=0}^{K-1} \left[\mathfrak{q}_\alpha \left(\frac{q_1q_2}{m_{\alpha-1}m_\alpha}\right)^{N/2}\right]^{|Y_\alpha|} \prod_{i,j=1}^{N} \frac{N_{Y_{\alpha i}Y_{\alpha-1,j}} \bigl( \frac{m_{\alpha-1}}{\sqrt{q_1q_2}}\frac{v_{\alpha i}}{v_{\alpha-1,j}}\bigr)} {N_{Y_{\alpha i}Y_{\alpha j}}\bigl(\frac{v_{\alpha i}}{v_{\alpha j}}\bigr)} \, ,
\end{align}
where the summation is taken over an $ N $-tuple of Young diagrams $ Y_\alpha=(Y_{\alpha 1}, \cdots, Y_{\alpha N}) $ at each gauge node with $ |Y_\alpha| = \sum_i |Y_{\alpha i}| $ and $ N_{\lambda \mu} $ is defined by
\begin{align}
    N_{\lambda \mu}(X) = \prod_{s \in \lambda}
    \bigl(1 - X q_1^{- L_{\mu}(s)} q_2^{A_{\lambda}(s) + 1} \bigr)
    \prod_{s \in \mu}^{} 
    \bigl(1 - X q_1^{L_{\lambda}(s) + 1} q_2^{-A_{\mu}(s)} \bigr) \, .
\end{align}
The arm and leg lengths are defined below \eqref{eq:NekrasovX}. We define the instanton partition function $ Z_{\mathrm{inst}} $ by dividing $ \mathcal{Z}_{N,K} $ by the contribution of decoupled states \cite{Hwang:2014uwa, Kim:2020hhh}
\begin{align}
    Z_{\mathrm{inst}} = \frac{\mathcal{Z}_{N,K}}{\mathcal{Z}_{\mathrm{extra}}} \, .
\end{align}
Among the terms in the plethystic logarithm of $ \mathcal{Z}_{N,K} $ that are independent of the Coulomb parameters $ v_{\alpha i} $, we retain only the KK towers of $ (N-1) $ tensor multiplets and $ (N-1)(K-1) $ Cartan vector multiplets of the 6d $ \mathrm{SU}(K)^{N-1} $ gauge theory. Their contribution is
\begin{align}
    Z_{\mathrm{inst}} \ni
    \PE\biggl[ \biggl( -\frac{(q_1+q_2)(N-1)}{(1-q_1)(1-q_2)} - \frac{(1+q_1 q_2)(N-1)(K-1)}{(1-q_1)(1-q_2)} \biggr) \frac{\prod_\alpha \mathfrak{q}_\alpha}{1-\prod_\alpha \mathfrak{q}_\alpha} \biggr] \, .
\end{align}
Here we have used the identification of the KK fugacity $ p_3 $ with $ \mathfrak{q} = \prod_\alpha \mathfrak{q}_\alpha $ discussed in section~\ref{sec:orb-nahm}. The remaining terms independent of $ v_{\alpha i} $ in the plethystic logarithm of $ \mathcal{Z}_{N,K} $ are interpreted as the contribution of decoupled states. For $ K>1 $, we propose
\begin{align}\label{eq:10-extra}
    \mathcal{Z}_{\mathrm{extra}} = \PE \left[ - \frac{\Delta_+ + q_1 q_2 \bar{\Delta}_+}{(1-q_1)(1 - q_2)} - \frac{q_1+q_2}{(1-q_1)(1-q_2)} \frac{\mathfrak{q}}{1-\mathfrak{q}} \right] \, ,
\end{align}
where
\begin{align}
    \Delta_+ = \frac{1}{1-\mathfrak{q}}\Biggl[ \sum_{\alpha=0}^{K-1}\sum_{\beta=1}^{K-1} \biggl(\prod_{\gamma=0}^{\beta-1}\mathfrak{q}_{\alpha+\gamma}\biggr) \biggl(\frac{m_{\alpha+\beta-1}}{m_{\alpha-1}}\biggr)^{N/2} + (K-1)\mathfrak{q} \Biggr] \, ,
\end{align}
and $ \bar\Delta_+ = \Delta_+(m_\alpha \to m_\alpha^{-1}) $ at fixed $ \mathfrak{q}_\alpha $. We explicitly verified this for $(N,K) = (2,2), (3,2)$ and $(2,3)$ up to $\mathcal{O}(\mathfrak{q}^4)$ and for $(N,K) = (3,3)$ and $(2,4)$ up to $\mathcal{O}(\mathfrak{q}^3)$. Under the fugacity map \eqref{eq:10-mass-map}, we find
\begin{equation}\label{eq:10-extra-flavor}
    \Delta_+ = \sum_{\alpha<\beta} \frac{\mu_\beta}{\mu_\alpha} + \frac{p_3}{1-p_3}\, \chi_{\text{adj}}(\mu) \, , \quad
    \bar{\Delta}_+ = \sum_{\alpha<\beta} \frac{\nu_\beta}{\nu_\alpha} + \frac{p_3}{1-p_3}\, \chi_{\text{adj}}(\nu) \, ,
\end{equation}
in terms of the six-dimensional fugacities, where $\chi_{\text{adj}}(x) = \sum_{\alpha, \beta} x_\beta/x_\alpha -1$ is the adjoint character of $ \mathrm{SU}(K) $.

With the fugacity map \eqref{eq:10-mass-map} and the Coulomb parameters fixed by \eqref{eq:10-coulomb-fix}, the perturbative partition function \eqref{eq:10-pert} becomes
\begin{equation}\label{eq:10-index-pert}
    Z_{\text{pert}}\Big|_{\substack{\eqref{eq:10-mass-map}\\ \eqref{eq:10-coulomb-fix}}} = \PE\biggl[ \frac{(1-q_1 q_2) \sum_{i=1}^{N-1} y^{K i} + y^N \sum_{\alpha=0}^{K-1} \mu_\alpha/\nu_\alpha}{(1-q_1)(1-q_2)} + \sum_{w \in \mathcal{G}}\frac{w-q_1 q_2/w}{(1-q_1)(1-q_2)} \biggr] ,
\end{equation}
where the second term in the plethystic exponential is the sum of single-letter indices of 4d $ \mathcal{N}=1 $ boundary chiral multiplets. Their weights $ w \in \mathcal{G} $ are given by
\begin{equation}\label{eq:10-goldstone}
    \sum_{w \in \mathcal{G}}^{} w =
    \sum_{\alpha=0}^{K-1} \left(
        \sum_{i,j=1}^{N} \frac{v_{\alpha i}}{v_{\alpha j}} - 1
    \right)
    - \sum_{i=1}^{N-1} y^{-K i} \, .
\end{equation}
As in section~\ref{sec:brane-M5}, we identify this term with the Goldstone contribution arising from boundary Higgsing. To derive \eqref{eq:10-goldstone}, we consider the variations of the mesonic expectation values $ \langle Q_\alpha \rangle $ under the complexified boundary flavor symmetry of the maximal puncture. The Goldstone modes correspond to the independent variations of $ \delta \langle Q_\alpha \rangle $, or equivalently, the variations of the residues $ B_\alpha $ given by
\begin{align}
    \delta B_\alpha = \mathfrak{t}_{\alpha+1} B_\alpha - B_\alpha \mathfrak{t}_\alpha \, , \quad
    \mathfrak{t}_\alpha \in \mathfrak{sl}(N,\mathbb{C}) \, .
\end{align}
For a generator $ \mathfrak{t} = \diag(\mathfrak{t}_0, \cdots, \mathfrak{t}_{K-1}) $ satisfying $ V \mathfrak{t} V^{-1} = w \mathfrak{t} $, with $ V=\diag(V_0, \cdots, V_{K-1}) $, the invariance of the residues under \eqref{eq:orb-consistency} implies
\begin{align}
    \sqrt{q_1 q_2} m_\alpha V_{\alpha+1} \delta B_\alpha V_\alpha^{-1}
    = w(\mathfrak{t}_{\alpha+1} B_\alpha - B_\alpha \mathfrak{t}_\alpha)
    = w \delta B_\alpha \, .
\end{align}
Thus, a non-zero variation has the same weight as its generator. At the $ \alpha $-th node, the matrix $ E_{ij} $ has weight $ v_{\alpha i}/v_{\alpha j} $, and removing the trace at each node gives the first term in \eqref{eq:10-goldstone}. We must subtract the weights of generators with $ \delta B_\alpha=0 $, or equivalently $ [\mathfrak{t}, B]=0 $. The space of such generators which are block-diagonal and traceless at each node is spanned by $ B^{Ki} $ for $ i=1, \cdots, N-1 $. Each generator $ B^{Ki} $ has weight $ y^{-Ki} $, which accounts for its contribution to the last term in \eqref{eq:10-goldstone}.

We now consider the zero KK-momentum sector of the 6d index. In the $ p_3 \to 0 $ limit, $ \mathfrak{q}_0 $ vanishes in \eqref{eq:10-mass-map}. Thus only sectors with $ k_0=0 $ contribute. Applying the instanton formula and dividing by the extra factor, we obtain
\begin{align}\label{eq:zinst-p0}
    Z_{\mathrm{inst}}(p_3=0) = \PE\left[ \frac{1}{(1-p_1)(1-p_2)} \sum_{\alpha < \beta} \biggl( y^N \frac{\mu_\beta}{\nu_\alpha} + \frac{p_1p_2}{y^N} \frac{\nu_\beta}{\mu_\alpha} \biggr) \right] \, ,
\end{align}
where the Coulomb parameters are fixed by \eqref{eq:10-coulomb-fix}. Combining this with the perturbative factor in \eqref{eq:10-index-pert} after subtracting the Goldstone contribution, we obtain
\begin{align}\label{eq:candidate-index}
    \PE\left[ \frac{(1-p_1p_2) \sum_{i=1}^{N-1} y^{Ki} + y^N \sum_{\alpha \leq \beta} \mu_\beta / \nu_\alpha + \frac{p_1p_2}{y^N} \sum_{\alpha<\beta} \nu_\beta / \mu_\alpha}{(1-p_1)(1-p_2)} \right] \, .
\end{align}
We expect this expression to reproduce the $ p_3\to 0 $ limit of the 6d superconformal index. However, it is not invariant under the Weyl transformations of the two $ \mathrm{SU}(K) $ flavor symmetries. For $ \alpha < \beta $, the second term in the numerator lacks the weights $ y^N \mu_\alpha / \nu_\beta $ needed to complete the bifundamental character. Instead, the last term contains $ p_1 p_2 y^{-N} \nu_\beta / \mu_\alpha $. The subtlety is that the expansion of the 5d instanton partition function depends on the choice of chamber, whereas the 6d superconformal index should be invariant under the Weyl group of its flavor symmetry. We therefore use Weyl invariance to select the chamber appropriate to the 6d index.

We propose to restore Weyl invariance by flopping the instanton hypermultiplets that contribute to the last term in \eqref{eq:candidate-index}. From the explicit expansion of the 5d instanton partition function, we identify a hypermultiplet with charge fugacity
\begin{align}
  \label{eq:flop}
    \frac{v_{\alpha N}}{v_{\alpha+1,N}} \frac{m_\alpha^{N/2-1}}{m_\beta^{N/2}} \prod_{\gamma=\alpha+1}^\beta \mathfrak{q}_\gamma \bigg|_{\substack{\eqref{eq:10-mass-map}\\\eqref{eq:10-coulomb-fix}}} = \frac{\sqrt{p_1p_2}}{y^N} \frac{\nu_\beta}{\mu_\alpha} \, ,
\end{align}
for $ \alpha < \beta $. The flop inverts this fugacity. This multiplies the instanton partition function by \cite{Kim:2020hhh}
\begin{align}
    \PE\left[ \frac{\sqrt{p_1p_2} }{(1-p_1)(1-p_2)} \sum_{\alpha<\beta} \left( \frac{y^N}{\sqrt{p_1 p_2}} \frac{\mu_\alpha}{\nu_\beta} -\frac{\sqrt{p_1p_2}}{y^N} \frac{\nu_\beta}{\mu_\alpha} \right)\right] \, .
\end{align}
This replaces $ p_1 p_2 y^{-N} \nu_\beta / \mu_\alpha $ in \eqref{eq:candidate-index} by $ y^N \mu_\alpha / \nu_\beta $ for each $ \alpha < \beta $. We then obtain the Weyl-invariant zero-momentum index
\begin{align}\label{eq:10-index-zero}
    \mathcal{I}_{N,K}(p_3=0) = \PE\left[ \frac{(1-p_1p_2) \sum_{i=1}^{N-1} y^{Ki} + y^N \sum_{\alpha, \beta=0}^{K-1} \mu_\alpha/ \nu_\beta}{(1-p_1)(1-p_2)} \right] \, .
\end{align}
Assuming that no additional flop transitions are required at non-zero KK momentum, we propose the following relation for the full superconformal index:
\begin{align}\label{eq:6d-1-0-index}
    \frac{\mathcal{I}_{N,K}(p_3)}{\mathcal{I}_{N,K}(p_3=0)} = \frac{Z_{\mathrm{inst}}(p_3)}{Z_{\mathrm{inst}}(p_3=0)} \, ,
\end{align}
where $ Z_{\mathrm{inst}} $ is evaluated using \eqref{eq:10-mass-map} and \eqref{eq:10-coulomb-fix}.

\subsection{Results}

In this subsection, we summarise the results for the 6d $\mathcal{N} = (1,0)$ superconformal index \eqref{eq:6d-1-0-index} at low $N$ and $K$.

\paragraph{\boldmath $N=1$}
At $N = 1$, the instanton sum (in 6d fugacities) resums to \cite{Benvenuti:2016dcs}
\begin{equation}
  \begin{aligned}
    \mathcal{Z}_{1,K} = \PE
    &\left[\frac{p_3}{1 - p_3} +
    \frac{\sum_{\alpha < \beta} \left(\frac{p_1 p_2}{y} \frac{\nu_{\beta}}{\mu_{\alpha}} + y \frac{\mu_{\beta}}{\nu_{\alpha}} - \frac{\mu_{\beta}}{\mu_{\alpha}} - p_1 p_2 \frac{\nu_{\beta}}{\nu_{\alpha}}\right)}{(1 - p_1)(1 - p_2)(1 - p_3)}
    \right. \\
     & \left. +
       \frac{p_3 \sum_{\alpha \leq \beta} \left(
           y \frac{\mu_{\alpha}}{\nu_{\beta}} + \frac{p_1 p_2}{y} \frac{\nu_{\alpha}}{\mu_{\beta}}
           - p_1 p_2 \frac{\nu_{\alpha}}{\nu_{\beta}} - \frac{\mu_{\alpha}}{\mu_{\beta}}
       \right)}{(1 - p_1)(1 - p_2)(1 - p_3)}
     \right] ,
  \end{aligned}
\end{equation}
where $0 \leq \alpha, \beta \leq K-1$.
The unphysical states are
\begin{equation}
  \begin{aligned}
    \mathcal{Z}_{\rm extra} = \PE
    &\Bigg[
  -\frac{\sum_{\alpha < \beta}^{} \frac{\mu_{\beta}}{\mu_{\alpha}} + p_3 \left(\sum_{\alpha \leq \beta}^{} \frac{\mu_{\alpha}}{\mu_{\beta}} - 1 \right) + p_1 p_2\sum_{\alpha < \beta}^{} \frac{\nu_{\beta}}{\nu_{\alpha}} + p_1 p_2 p_3 \left(\sum_{\alpha \leq \beta}^{} \frac{\nu_{\alpha}}{\nu_{\beta}} - 1 \right)  }{(1-p_1)(1-p_2)(1-p_3)}
   \\
  &
  -\frac{(p_1 + p_2)p_3}{(1 - p_1)(1 - p_2)(1 - p_3)}
  \Bigg].
  \end{aligned}
\end{equation}
Dividing by this, we find
\begin{equation}
  Z_{\mathrm{inst}} = \PE \left[
    \frac{\sum_{\alpha < \beta} \left( y \frac{\mu_{\beta}}{\nu_{\alpha}} + \frac{p_1 p_2}{y} \frac{\nu_{\beta}}{\mu_{\alpha}} \right)
    + p_3 \sum_{\alpha \leq \beta} \left( y \frac{\mu_{\alpha}}{\nu_{\beta}} + \frac{p_1 p_2}{y} \frac{\nu_{\alpha}}{\mu_{\beta}} \right)}{(1 - p_1)(1 - p_2)(1 - p_3)}
  \right] .
\end{equation}
From \eqref{eq:10-index-zero} and \eqref{eq:zinst-p0} we obtain
\begin{align}
  \mathcal{I}_{1,K}(p_3 = 0) &= \PE \left[
    \frac{\sum_{\alpha, \beta=0}^{K-1} y \frac{\mu_{\alpha}}{\nu_{\beta}}}{(1-p_1)(1-p_2)}
  \right]
  \quad \text{and} \\
    Z_{\rm inst}(p_3 = 0) &= \PE \left[
    \frac{\sum_{\alpha < \beta}^{} \left(
        y \frac{\mu_{\beta}}{\nu_{\alpha}} + \frac{p_1 p_2}{y} \frac{\nu_{\beta}}{\mu_{\alpha}}
    \right)}{(1-p_1)(1-p_2)}
  \right].
\end{align}
Together, \eqref{eq:6d-1-0-index} implies
\begin{equation}
  \mathcal{I}_{1,K} = \PE \left[
    \frac{\sum_{\alpha, \beta = 0}^{K-1} \left(y \frac{\mu_{\alpha}}{\nu_{\beta}} + \frac{p_1 p_2 p_3}{y} \frac{\nu_{\beta}}{\mu_{\alpha}}\right)}{(1-p_1)(1-p_2)(1-p_3)}
  \right],
\end{equation}
which is the index of $K^2$ free hypermultiplets in the bifundamental representation of the $\SU(K) \times \SU(K)$ flavor symmetry.

\paragraph{\boldmath $K=1$}
For $K = 1$, $\mathcal{I}_{N,K}$ should reduce back to the $(2,0)$ index $\mathcal{I}_N$ of $N$ coincident M5-branes.
It is easy to see that, for $K = 1$, $Z_{\rm inst}(p_3 = 0) = 1$ while
\begin{equation}
  \mathcal{I}_{N,1}(p_3 = 0) = \PE \left[
    \frac{(1 - p_1 p_2) \sum_{i=1}^{N-1} y^{i} + y^N}{(1-p_1)(1-p_2)}
  \right]
\end{equation}
and the full instanton sum reduces to that for $K = 1$.
The 6d $\mathcal{N} = (1,0)$ index subtracts a free $(1,0)$ tensor multiplet, while the $(2,0)$ index subtracts a free $(2,0)$ tensor multiplet. We therefore have to divide $\mathcal{I}_{N,1}$ by a free $(1,0)$ hypermultiplet
\begin{equation}
  \mathcal{I}_{\rm hyper} = \PE \left[
    \frac{y + \frac{p_1 p_2 p_3}{y}}{(1-p_1)(1-p_2)(1-p_3)}
  \right]
\end{equation}
to obtain the $(2,0)$ index $\mathcal{I}_{N} = \mathcal{I}_{N,1} / \mathcal{I}_{\rm hyper}$.
In order to reproduce \eqref{eq:20-index-formula}, we also write $Z_{\rm inst} = \mathcal{Z}_N / \mathcal{Z}_{\rm extra}$,%
\footnote{
  For $K = 1$, no flop occurs.
}
where
\begin{equation}
  \mathcal{Z}_{\rm extra} = \PE \left[
  - \frac{p_1 + p_2}{(1-p_1)(1 - p_2)} \frac{p_3}{1 - p_3}
  \right].
\end{equation}
The total plethystic prefactor to $\mathcal{Z}_N$ is therefore
\begin{equation}
  \frac{\mathcal{I}_{N,1}(p_3 = 0)}{\mathcal{I}_{\rm hyper} \mathcal{Z}_{\rm extra}} =
  \PE \left[
  \frac{y - p_1 p_2}{(1 - p_1)(1 - p_2)} \sum_{i=1}^{N-1} y^i
  \right]
  \frac{1}{\mathcal{Z}_1}
\end{equation}
with
\begin{equation}
  \mathcal{Z}_1 = \mathcal{Z}_{1,1} = \PE \left[
    \frac{p_3 y (1 - p_1 / y)(1 - p_2 / y)}{(1 - p_1)(1-p_2)(1-p_3)}
  \right],
\end{equation}
correctly resulting in
\begin{equation}
  \mathcal{I}_{N} = 
  \PE \left[
  \frac{y - p_1 p_2}{(1 - p_1)(1 - p_2)} \sum_{i=1}^{N-1} y^i
  \right]
  \frac{\mathcal{Z}_N}{\mathcal{Z}_1} \bigg|_{\text{Nahm pole}}.
\end{equation}

\paragraph{\boldmath Symmetries at $N, K > 1$}
We have expanded the $(1,0)$ index for $N, K > 1$ in $t$, verified the expected flavor symmetry groups and obtained the explicit multiplets.
Where both were computed, these results match with the predictions from \cite{Fujiwara:2021xgu} ($q^{2/3}_{\rm there} = t_{\rm here}$).
Additionally, assuming $S_3$ permutation symmetry of the $p_i$ and $\Z_2$ symmetry under the simultaneous exchange $y \leftrightarrow p_1 p_2 p_3 / y$ and $\mu_{\alpha} \leftrightarrow \nu_{\alpha}$, we computed the coefficients to higher order in $t$, as shown in Table~\ref{tab:char-expansion}.
We have included the first coefficients beyond \cite{Fujiwara:2021xgu} in appendix~\ref{app:multiplets} and a decomposition into superconformal multiplets in appendix~\ref{app:sc-multiplets}.

\begin{table}[ht]
\centering\small
\begin{tabular}{@{}lllll@{}}
\toprule
$(N,K)$ & flavor & order in \cite{Fujiwara:2021xgu} & direct computation & using $S_3 \times \Z_2$ \\
\midrule
$(2,2)$ & $\mathfrak{so}(7)$ & $t^{11}$ & $t^{14}$ & $t^{35}$ \\
$(2,3)$ & $\mathfrak{su}(6)$ & $t^{11}$ & $t^{12}$ & $t^{25}$ \\
$(3,2)$ & $\mathfrak{su}(2)^{3}$ & $t^{17}$ & $t^{18}$ & $t^{35}$ \\
$(3,3)$ & $\mathfrak{su}(3)^{2}\oplus\mathfrak{u}(1)$ & $t^{17}$ & $t^{12}$ & $t^{23}$ \\
\bottomrule
\end{tabular}
\caption{Expansion orders of the 6d $(1,0)$ index and the empirically found flavor symmetry group. The results match those of \cite{Fujiwara:2021xgu} in their regime of validity and extend beyond that. In the bulk, this corresponds to contributions from M2-brane giant gravitons with wrapping number $\geq 2$.}
\label{tab:char-expansion}
\end{table}


\section{Giant graviton expansion}
\label{sec:gge}
We now propose a giant graviton expansion
\cite{Arai:2020uwd,Imamura:2021ytr,Gaiotto:2021xce,Imamura:2022aua}
of the six-dimensional $\mathcal N=(1,0)$ index of $N$ M5-branes
probing $\C^2/\Z_K$. The giant gravitons are M2-branes wrapping
$S^2/\Z_K$ in $S^4/\Z_K$~\cite{Fujiwara:2021xgu}. Their worldvolume
indices were computed in section~\ref{sec:m2-brane-index}.

For $K>1$, a single wrapped M2-brane resembles a fractional
brane~\cite{Douglas:1996sw} in that it cannot move away from the
two orbifold fixed points on its own. Its wrapping charge generates
$\Z_K$~\cite{Fujiwara:2021xgu}. For $n$ giants of the same
orientation, the total charge therefore vanishes precisely when
$K$ divides $n$. In particular, $K$ coincident giants can deform
into a single sphere away from the fixed points and shrink like an
ordinary giant graviton~\cite{McGreevy:2000cw,Grisaru:2000zn,Mikhailov:2000ya}.
In section~\ref{sec:gge-zero} we will see how the collective
excitations of these stacks impose the analogue of finite-$N$
``trace relations'' by truncating an infinite tower of supergravity
modes in the large-$N$ index. 
We then compare the expansion with the contributions of the two types of wrapped M2-branes considered in~\cite{Fujiwara:2021xgu}.

\subsection{The index of wrapped M2-branes}
\label{sec:gge-map}

Consider a maximal M2-brane giant wrapping the two-sphere at $z_5=0$
in $S^4/\Z_K$. We use the complex coordinates of positive $R_1$ and
$R_2$ charges,
\begin{equation}
 (\zeta_1,\zeta_2)=(\bar z_4,\bar z_5)
 \ \sim\ (\omega\zeta_1,\omega^{-1}\zeta_2),
 \qquad \omega=e^{2\pi i/K}.
 \label{eq:gge-orbifold}
\end{equation}
Their weights are $x$ and $y$, respectively, with $xy=p_1p_2p_3$
as in~\eqref{eq:20-index}.
The covering $S^4$ carries $KN$ units of four-form flux. The area
of the wrapped sphere in the quotient is $1/K$ of its area on the
cover. In units of the inverse AdS radius the energy is therefore
\begin{equation}
 E_{\rm M2}=2R_S\,T_{\rm M2}\,\frac{4\pi R_S^2}{K}=2N,
 \qquad R_S^3=\pi KN\ell_p^3,\qquad
 T_{\rm M2}=\frac{1}{(2\pi)^2\ell_p^3}.
 \label{eq:gge-energy}
\end{equation}
Here $R_S$ is the radius of the covering sphere and the AdS radius
is $2R_S$. The $R_1$ rotation is tangent to the wrapped sphere,
so the ground state has $R_1=0$.
The BPS relation $E=2(R_1+R_2)$ then gives $R_2=N$.

For $K>1$, the two poles of the giant couple to the two seven-dimensional
gauge fields as in section~\ref{sec:m2-brane-index}. The resulting
ground state weights are
\begin{equation}
 y^N\frac{\mu_\alpha}{\nu_\beta},
 \qquad \alpha,\beta=0,\ldots,K-1.
 \label{eq:gge-meson}
\end{equation} 
On the tensor branch, multiplying
one bifundamental scalar of weight $y$ from each of the $N$ links
of the linear quiver and contracting the gauge indices leaves one
flavor index at each end. This identifies these operators with the
ground states of a single wrapped M2-brane~\cite{Fujiwara:2021xgu}.
From now on we call these operators \emph{long mesons}.

As in section~\ref{sec:gge-smooth}, let $Y$ count the wrapped
M2-branes and $h$ be the weight of the scalar $\Phi_1$
describing motion along $z_5=\bar\zeta_2$. We propose
\begin{equation}
 \frac{\mathcal I_{N,K}}{\mathcal I_{\infty,K}}
 =\left.\mathcal I^{\rm ADHM}_K(Y)\right|_{Y=y^N,\,h=y^{-1}},
 \qquad
 \mathcal I^{\rm ADHM}_K(Y)=\sum_{n=0}^{\infty}Y^n I^{\rm ADHM}_{n,K}.
 \label{eq:gge}
\end{equation}
Here $\mathcal I_{\infty,K}$ is the large-$N$ index at fixed
charges and $I^{\rm ADHM}_{0,K}=1$. For $K=1$ this reduces
to~\eqref{eq:20-gge}~\cite{Okazaki:2026gwj}.
We use the prescription of section~\ref{sec:gge-smooth}, expanding
in the $p_i$ at fixed $y$. In particular, we keep $Y$ independent
of $h$ when extracting the contribution of $n$ giants at $\zeta_2=0$.
The expansion of~\cite{Fujiwara:2021xgu} counts giants at both
$\zeta_1=0$ and $\zeta_2=0$. We discuss the relation between the
two expansions in section~\ref{sec:gge-orientations}.

The fugacity map~\eqref{eq:20-adhm-map} and the weights in
Table~\ref{tab:20-modes} are unchanged by the orbifold.
Let us rewrite~\eqref{eq:ADHM-orbifold-index} in these variables.
For each color $a=1,\ldots,n$, we write the magnetic flux on the
cover as in~\eqref{eq:bundle},
\begin{equation}
 m_a=K d_a+\eta'_a-\eta_a,\qquad
 0\leq\eta_a,\eta'_a<K,\qquad d_a\in\Z .
 \label{eq:gge-flux}
\end{equation}
The harmonics depend on $m_a$, whereas the momentum carried by this
color is $d_a$. Combining the classical factor~\eqref{eq:classical-final}
with the zero-point contribution~\eqref{eq:zero-point} gives
\begin{equation}
 \left(\frac{q_{\rm 3d}}{t_{\rm 3d}}\right)^{|d_a|/2}
 \hat Q^{d_a}\frac{\mu_{\eta_a}}{\nu_{\eta'_a}}
 =p_2^{(d_a)_+}p_3^{(-d_a)_+}\frac{\mu_{\eta_a}}{\nu_{\eta'_a}},
 \qquad (d)_+=\max(d,0).
 \label{eq:gge-refinement}
\end{equation}

We can now express the index in terms of the single-letter index
$f$ on the covering sphere in~\eqref{eq:20-adhm-letter},
\begin{equation}
 I^{\rm ADHM}_{n,K}
 =\frac{1}{n!}\!
 \sum_{\boldsymbol\eta,\boldsymbol\eta',\boldsymbol d}
 \oint_{|s_a|=1}
 \prod_{a=1}^n\left[
 \frac{ds_a}{2\pi i s_a}\,
 p_2^{(d_a)_+}p_3^{(-d_a)_+}
 \frac{\mu_{\eta_a}}{\nu_{\eta'_a}}\right]\,
 \PE\!\left[\mathcal P_K f\right],
 \label{eq:gge-integral}
\end{equation}
where $x=p_1p_2p_3h$ and the ranges of the sums are given
in~\eqref{eq:gge-flux}. The projection $\mathcal P_K$ acts on
individual letters before we take the plethystic exponential.

For a letter of gauge weight $s_a/s_b$
put $\delta=m_a-m_b$. We include a flavor vertex $0$ with
$s_0=1$ and $m_0=\eta_0=\eta'_0=0$ for the fundamental fields.
We expand $(1-x)^{-1}$ in powers $x^\ell$. On a term with remaining
weight $w$ the orbifold average is
\begin{equation}
 \mathcal P_K\!\left[w\,x^{|\delta|/2+\ell}\frac{s_a}{s_b}\right]
 =w\,x^{|\delta|/2+\ell}\frac{s_a}{s_b}\,
 \frac1K\sum_{k=0}^{K-1}
 \omega^{k\left(\rho+\ell+(-\delta)_+-\eta_a+\eta_b\right)} .
 \label{eq:gge-project}
\end{equation}
Here $\rho$ is the intrinsic orbifold charge of $w$. In the first
line of~\eqref{eq:20-adhm-letter} it is the power of $h$ in the numerator,
either zero or one. In the second line it is zero for $s_a$ and one
for $s_a^{-1}$, with the central gauge transformation
$e^{-\pi i/K}\mathbf 1_n$ included in the lift. Equivalently, the
two labels must advance from $b$ to $a$ by
$\rho+\ell+(-\delta)_+$ and $\rho+\ell+(\delta)_+$ modulo $K$,
respectively. The second condition follows from the first
by~\eqref{eq:gge-flux}. The constant $n$ is invariant.
For example, a lowest harmonic of weight $h$ at
equal flux connects $(\eta,\eta')$ to $(\eta+1,\eta'+1)$.
A letter of weight $p_1$ at equal flux preserves both labels.

\paragraph{Flavor representations}
All dependence on $\mu,\nu$ in~\eqref{eq:gge-integral} is in the vacuum weight. Thus each monomial at order $Y^n$ is a product of $n$ weights $\mu_\alpha/\nu_\beta$. For $K>1$ this gives a selection rule; the coefficient of $Y^n$ contains only those $\SU(K)\times\SU(K)$ representations that occur in
\begin{equation}
 (\mathbf K,\overline{\mathbf K})^{\otimes n}.
 \label{eq:gge-rule}
\end{equation}
Indeed, before imposing the unit determinants, a Weyl-invariant
polynomial of degree $n$ in each of $\mu$ and $\nu^{-1}$ is a
linear combination of products of Schur polynomials with $n$
boxes in each diagram. The multiplicities in the index can have
either sign. The center charges
are $(n,-n)$ modulo $K$. The bound on the size of the diagrams
is stronger. For example, at $n=1$ the center charges alone would
allow a bifundamental tensored with an adjoint of either group,
whereas~\eqref{eq:gge-rule} allows only the bifundamental.
The conjugate bifundamental first becomes possible at $n=K-1$,
and the first
positive wrapping number admitting a singlet is $K$. These are
predictions for the wrapping expansion of the \emph{ratio}
in~\eqref{eq:gge}. The large-$N$ factor itself carries flavor charges.

\subsection{A single wrapped M2-brane}
\label{sec:gge-flavor}

For one M2-brane we can evaluate~\eqref{eq:gge-integral} in closed
form. Consider first a fixed choice of $\eta,\eta'$ and $d$.
The two fundamental scalar towers in~\eqref{eq:20-adhm-letter} start at
\begin{equation}
 \sqrt{p_1h}\,x^{K|d|/2}
 \left(s\,x^{(\eta+\eta')/2},\
       s^{-1}x^{K-1-(\eta+\eta')/2}\right).
 \label{eq:gge-one-modes}
\end{equation}
For example, for $d>0$ the flux $m$ is positive. The first allowed
harmonic of gauge charge $+1$ has $\ell=\eta$, so that
$m/2+\ell=(Kd+\eta+\eta')/2$. For $d<0$ the same argument uses
the south pole label. At $d=0$ the first harmonic has
$\ell=\min(\eta,\eta')$. All subsequent harmonics are spaced by
$x^K$.

The gauge integral extracts the constant term in $s$. We can thus
rescale $s$ to $s'=s\,x^{(\eta+\eta'-K+1)/2}$ in the Laurent series
without changing the integral. The two weights
in~\eqref{eq:gge-one-modes} become
$\sqrt{x^K/(p_2p_3)}\,x^{K|d|/2}(s',s'^{-1})$. All dependence on
the pole labels has disappeared from the oscillators. Summing the
vacuum weight over $\eta,\eta'$ gives the bifundamental character
\begin{equation}
 \chi=\sum_{\alpha,\beta=0}^{K-1}\frac{\mu_\alpha}{\nu_\beta},
 \qquad
 \bar\chi=\sum_{\alpha,\beta=0}^{K-1}\frac{\nu_\beta}{\mu_\alpha}.
 \label{eq:gge-chi}
\end{equation}
We have also defined the conjugate character for later use.

After the rescaling, the charged hypermultiplet and the vector
multiplet have precisely the letters of three-dimensional
$\mathcal N=4$ SQED with one flavor. The spacing of the towers
identifies the derivative weight as $x^K$, and the factor
$(x^K)^{|d|/2}$ identifies the SQED monopole number as $d$. The mirror description is a free twisted hypermultiplet
whose two scalars correspond to the monopoles with $d=\pm1$.
In our variables the SQED index identity reads
\begin{align}
 &\sum_{d\in\Z}p_2^{(d)_+}p_3^{(-d)_+}
 \oint\frac{ds'}{2\pi i s'}\,
 \PE\!\left[
 \frac{p_2p_3-x^K/(p_2p_3)}{1-x^K}
 +\frac{(1-p_2p_3)\sqrt{x^K/(p_2p_3)}\,x^{K|d|/2}}
             {1-x^K}(s'+s'^{-1})\right]
 \nonumber\\
 &=
 \PE\!\left[\frac{p_2+p_3-x^K(p_2^{-1}+p_3^{-1})}{1-x^K}\right].
 \label{eq:gge-sqed}
\end{align}
This is~\cite[eq.~(3.32)]{Kapustin:2011jm} at vanishing background
fluxes.\footnote{In the notation of that reference, the summation
variable is $s=d/2$, the index fugacity is $x^{K/2}$,
$\alpha=x^{K/4}/\sqrt{p_2p_3}$ and $w=\sqrt{p_2/p_3}$.}
The right-hand side includes \emph{all} flux sectors. For example,
as $x\to0$ at fixed $p_2,p_3$ the charged oscillators drop out.
The monopole sum is then $(1-p_2p_3)/[(1-p_2)(1-p_3)]$.
The vector chiral contributes $1/(1-p_2p_3)$, leaving the two
geometric series of the mirror scalars.

The neutral adjoint hypermultiplet contributes the letter
$(p_1+hx^{K-1}-x^K/p_1-p_1p_2p_3)/(1-x^K)$. Combining it
with~\eqref{eq:gge-sqed}, we find
\begin{equation}
 I^{\rm ADHM}_{1,K}=\chi\,\PE\!\left[
 \frac{\sum_{i=1}^3 p_i-p_1p_2p_3
       +hx^{K-1}\big(1-\sum_{i<j}p_ip_j\big)}{1-x^K}
 \right].
 \label{eq:gge-one}
\end{equation}
The character $\chi$ multiplies the entire plethystic exponential,
since the pole labels are chosen once for the brane. In particular,
the ground states reproduce~\eqref{eq:adhm-bifundamental}.
Comparing with~\eqref{eq:20-adhm-one}, we see that the derivative
tower has weight $x^K$ and the first contribution from $\Phi_1$ parameterizing the $z_5$-direction has weight
$hx^{K-1}$. At $K=1$ we recover the ordinary ADHM index.
For $K>1$, setting $h=y^{-1}$ and multiplying by $y^N$ gives
precisely the $(0,1)$ contribution of \cite{Fujiwara:2021xgu}, with their $q^2/u=y$ and $(b_\alpha,a_\beta)=(\mu_\alpha,\nu_\beta)$.

Equation~\eqref{eq:gge-one} is symmetric under permutations of
$p_1,p_2,p_3$. This symmetry exchanges an adjoint scalar with
monopole operators in~\eqref{eq:gge-integral}. Its origin is
clear in M-theory. The orbifold acts trivially on
$\C_1\times\C_2\times\C_3$, so we expect the $\SO(6)$ rotations
of these directions to be restored at the M2-brane fixed point.
The choice of M-theory circle in the ADHM description singles out
$\C_2\times\C_3$. The supercharge defining the index has
$J_1=J_2=J_3=1/2$ and is a singlet of the $\SU(3)$ rotating the
three complex planes. Its Weyl group $S_3$ should therefore act
on the index at every rank.%
\footnote{For example, at rank two and $K=2,3$ we checked all
permutations in~\eqref{eq:gge-integral} through degree two in
each $p_i$ and degree three in $h$, with both flavor groups
refined.}

The term $hx^{K-1}$ has a simple geometric origin. On a time slice a holomorphic
deformation of the giant on the cover takes the form
\begin{equation}
 \zeta_2+\epsilon\zeta_1^\ell=0,\qquad
 \frac{\operatorname{wt}(\zeta_1^\ell)}{\operatorname{wt}(\zeta_2)}
 =\frac{x^\ell}{y}.
 \label{eq:gge-deformation}
\end{equation}
The two monomials acquire the same phase under~\eqref{eq:gge-orbifold}
when $\ell+1=0\bmod K$. The tower $hx^{K-1}/(1-x^K)$
in~\eqref{eq:gge-one} counts precisely these invariant deformations.

\subsection{Multiple wrapping and the finite-\texorpdfstring{$N$}{N}
truncation at \texorpdfstring{$p_3=0$}{p3 = 0}}
\label{sec:gge-zero}

We now set $p_3=0$ at fixed $p_1,p_2,h$ and flavor fugacities.
In this limit we can sum over all wrapping numbers. We find
\begin{equation}
 \left.\mathcal I^{\rm ADHM}_K(Y)\right|_{p_3=0}
 =\PE\!\left[
 \frac{1}{(1-p_1)(1-p_2)}
 \left(Y\chi+(1-p_1p_2)\frac{Y^Kh^K}{1-h^K}\right)
 \right].
 \label{eq:gge-zero}
\end{equation}
The derivation is given in appendix~\ref{app:gge-zero}.
The first term in the exponent describes independent identical particles.
The second term is a flavor singlet and first contributes at
wrapping number $K$. Let us explain these two features.

For $K>1$, the deformations into the $z_5$-direction of a single giant
drop out and~\eqref{eq:gge-one} reduces to
\begin{equation}
 \left.I^{\rm ADHM}_{1,K}\right|_{p_3=0}
 =\frac{\chi}{(1-p_1)(1-p_2)} .
 \label{eq:gge-one-zero}
\end{equation}
Let us also set $h=0$. Since $p_3=0$, only $d\geq 0$ contributes.
A color with pole labels $(\alpha,\beta)$ thus carries weight
$Yp_2^d\mu_\alpha/\nu_\beta$. The remaining scalar $\Phi_2$, of
weight $p_1$, can connect two colors only if their covering fluxes
agree, due to the factor $x^{|m_a-m_b|/2}$ with $x=0$. The orbifold
projection requires their pole labels to agree as well. Since
$m=Kd+\beta-\alpha$, the two colors then have the same $d$.

For $r$ colors with the same $(\alpha,\beta,d)$, the corresponding
block of $\Phi_2$ is an $r\times r$ matrix. Its gauge-invariant
polynomials are symmetric polynomials in its eigenvalues. Thus we
can assign a power $\ell\geq 0$ to each eigenvalue and count these
assignments up to permutations. This is precisely the counting of
$r$ identical bosons with one-particle weights
$p_1^\ell p_2^d\mu_\alpha/\nu_\beta$. Summing over $r$ independently
for each $(\alpha,\beta,d)$ gives the symmetric product of the
single-brane index,
\begin{equation}
 \left.\mathcal I^{\rm ADHM}_K(Y)\right|_{p_3=h=0}
 =\PE\!\left[Y\sum_{\alpha,\beta=0}^{K-1}\frac{\mu_\alpha}{\nu_\beta}
             \sum_{\ell,d\geq 0}p_1^\ell p_2^d\right]
 =\PE\!\left[\frac{Y\chi}{(1-p_1)(1-p_2)}\right].
 \label{eq:gge-particles}
\end{equation}

Let us now turn on $h$ at $p_3=0$. The scalar $\Phi_1$ describing the $z_5$-direction also
preserves the covering flux, but shifts both pole labels by one
modulo $K$. In a trace of $\Phi_1$ and $\Phi_2$ the labels must
return to their initial values. Since $\Phi_2$ leaves them unchanged,
the number of $\Phi_1$ insertions must be a multiple of $K$.

For example, at $m=0$ we have $d=0$ and $\alpha=\beta$. The shortest
trace containing $\Phi_1$ then follows the sequence
\begin{align}
(0,0)\longrightarrow(1,1)\longrightarrow\cdots
 \longrightarrow(K-1,K-1)\longrightarrow(0,0).
\end{align}
Each of the $K$ distinct pairs requires one color, and each of the
$K$ steps contributes a factor of $h$. The total weight is therefore
\begin{align}
 \left(\prod_{\alpha=0}^{K-1}Y\frac{\mu_\alpha}{\nu_\alpha}\right)
 h^K=Y^K h^K,
\end{align}
where we used $\prod_\alpha\mu_\alpha=\prod_\alpha\nu_\alpha=1$.
This accounts for the leading flavor singlet in the second term
of~\eqref{eq:gge-zero}.
For $K>1$ the index agrees with the symmetric products
of~\eqref{eq:gge-one-zero} through $n=K-1$.
For $K=1$ both terms in the exponent are linear in $Y$ and together give the symmetric product
of the full one-brane answer at $p_3=0$
\cite[eqs.~(2.15)--(2.16)]{Okazaki:2026gwj}.

The symmetric product is special to these limits. Even on the smooth sphere the full index
differs from a symmetric product. For example, at $K=1$ the
coefficient of $p_1p_2p_3h$ is one in $I^{\rm ADHM}_{2,1}$ and
zero in the symmetric square of $I^{\rm ADHM}_{1,1}$.\footnote{At
this order the unordered flux pairs $(0,0)$ and $(-1,1)$ contribute
$-1$ and $2$, respectively, in~\eqref{eq:gge-integral}. The pairs
$(0,\pm1)$ give zero. The symmetric square is the coefficient of
$Y^2$ in $\PE[Y I^{\rm ADHM}_{1,1}]$.}

\paragraph{Shrinking a wrapped giant}
The threshold at $n=K$ also has a geometric interpretation.
The underlying space of $S^4/\Z_K$ is the suspension of the lens
space $S^3/\Z_K$. Consequently
\begin{equation}
 H_2(S^4/\Z_K,\Z)\simeq H_1(S^3/\Z_K,\Z)\simeq\Z_K .
 \label{eq:gge-torsion}
\end{equation}
A single circuit of the equator of the sphere $\zeta_2=0$ lifts to
a path whose ends differ by an orbifold generator. The sphere
thus represents a generator of~\eqref{eq:gge-torsion}. A stack
of $n$ such giants carries a conserved wrapping class modulo $K$
\cite{Fujiwara:2021xgu}.

One can see the obstruction directly on the cover. The coincident
configuration has equation $\zeta_2^n=0$. Adding a constant to
this equation is compatible with the quotient precisely when
$K$ divides $n$. For $n=K$ the family
\begin{equation}
 \zeta_2^K=\epsilon
 \label{eq:gge-shrink}
\end{equation}
describes $K$ spheres permuted by the orbifold for $\epsilon\ne0$.
Their common radius on the cover is
$\sqrt{R_S^2-|\epsilon|^{2/K}}$. In the quotient they describe
one sphere away from the fixed points which can shrink to zero
size. The relative weight of the constant deformation is $y^{-K}$.
For $n=pK+r$ with $0<r<K$, the deformation
$\zeta_2^r\prod_{i=1}^p(\zeta_2^K-\epsilon_i)=0$ leaves a stack
of $r$ giants with nonzero torsion class.
Its inability to leave the fixed points is reminiscent of
fractional branes. Here the obstruction follows from the wrapping
class alone and requires no assignment of fractional M2-brane
charge. The multiplicities and cancellations in~\eqref{eq:gge-zero}
follow from the index.

\paragraph{The finite-$N$ spectrum}
We now continue~\eqref{eq:gge-zero} to the M5-brane variables.
For $K=1$ we have already done this in section~\ref{sec:gge-smooth}.
Let us take $K>1$ and first obtain the large-$N$ factor independently.
Denote by $f_{\rm KK}(x,y)$ the first term inside the plethystic
exponential in~\eqref{eq:20-gge-kk}, suppressing the $p_i$.
The bulk index is~\cite[eqs.~(16)--(22)]{Fujiwara:2021xgu}
\begin{equation}
 \begin{aligned}
 \mathcal I_{\infty,K}=\PE\!\Bigg[&
 \frac1K\sum_{k=0}^{K-1}f_{\rm KK}(\omega^k x,\omega^{-k}y)\\
 &+\frac{p_1p_2p_3\big(\chi_{\rm adj}(\mu)+\chi_{\rm adj}(\nu)\big)}
             {\prod_i(1-p_i)}
 -\frac{p_1p_2p_3-\sum_{i<j}p_ip_j}{\prod_i(1-p_i)}\Bigg].
 \end{aligned}
 \label{eq:gge-bulk}
\end{equation}
The first term projects the supergravity modes on the cover.
The second comes from the two seven-dimensional vector multiplets.
The last subtracts the free $(1,0)$ tensor multiplet, as in
section~\ref{sec:m5-brane-index}.

At $p_3=0$ the smooth supergravity letter on the cover, including
the free center-of-mass contribution, is
\begin{equation}
 \frac{y-p_1p_2}{(1-p_1)(1-p_2)(1-y)}
 =\frac{-p_1p_2+(1-p_1p_2)\sum_{\ell\geq1}y^\ell}
             {(1-p_1)(1-p_2)} .
 \label{eq:gge-smooth}
\end{equation}
The projection retains powers of $y$ divisible by $K$. The two
vector multiplets give zero, and the subtraction of the free tensor
cancels the constant term $-p_1p_2/[(1-p_1)(1-p_2)]$. Thus
\begin{equation}
 \left.\mathcal I_{\infty,K}\right|_{p_3=0}
 =\PE\!\left[
 \frac{(1-p_1p_2)\sum_{\ell\geq1}y^{K\ell}}
      {(1-p_1)(1-p_2)}\right].
 \label{eq:gge-large}
\end{equation}
At each fixed order in $Y$ the plethystic exponential
in~\eqref{eq:gge-zero} involves only finitely many products of
rational functions of $h$. We can therefore apply the prescription
of~\eqref{eq:20-adhm-continue} inside the exponential. In particular,
\begin{equation}
 \left.\frac{Y^Kh^K}{1-h^K}\right|_{Y=y^N,\,h=y^{-1}}
 =-\frac{y^{KN}}{1-y^K}
 =-\sum_{\ell=N}^\infty y^{K\ell}.
 \label{eq:gge-tail}
\end{equation}
The term of order $Y^K$ in the exponent removes precisely the
part of the supergravity tower with $\ell\geq N$. The term linear
in $Y$ adds the long mesons. Together they give
\begin{equation}
 \left.\mathcal I_{N,K}\right|_{p_3=0}
 =\PE\!\left[
 \frac{(1-p_1p_2)\sum_{\ell=1}^{N-1}y^{K\ell}
             +y^N\chi}{(1-p_1)(1-p_2)}\right].
 \label{eq:gge-finite}
\end{equation}
This agrees with~\eqref{eq:10-index-zero} obtained from the
orbifold Nahm pole. In particular, for $N=1$ the tower is absent
and we are left with a bifundamental hypermultiplet.

Setting $p_1=p_2=0$ as well, we can see exactly which flavor
singlet is removed first. Equations~\eqref{eq:gge-large}
and~\eqref{eq:gge-finite} give
\begin{equation}
 \left.\frac{\mathcal I_{N,K}}{\mathcal I_{\infty,K}}
 \right|_{p_1=p_2=p_3=0}
 =\frac{\prod_{\ell=N}^\infty (1-y^{K\ell})}
 {\prod_{\alpha,\beta=0}^{K-1}(1-y^N\mu_\alpha/\nu_\beta)}.
 \label{eq:gge-determinants}
\end{equation}
For $K>1$ the first subtraction thus occurs at the weight of $K$
long mesons,
\begin{equation}
 [y^{KN}]\left.\frac{\mathcal I_{N,K}}{\mathcal I_{\infty,K}}
             \right|_{p_1=p_2=p_3=0}
 =\chi_{\operatorname{Sym}^K(\mathbf K,\overline{\mathbf K})}-1 .
 \label{eq:gge-singlet}
\end{equation}
Here, $[y^{KN}]$ means to extract the coefficient of $y^{KN}$.
There is a unique singlet in this symmetric power. 
On the tensor branch, for the bifundamental scalars
of each link $Q_i$, it is $\det(Q_1\cdots Q_N)=\prod_{i=1}^N\det Q_i$. It is natural to associate the subtraction with this
operator. The cancellation occurs in the ratio to the
large-$N$ index. The determinant itself can be nonzero in the
chiral ring.

For $K=2$, the symmetric square is
$(\mathbf3,\mathbf3)\oplus(\mathbf1,\mathbf1)$, so only
$(\mathbf3,\mathbf3)$ remains in~\eqref{eq:gge-singlet}.
For $N=2$ this fixes the $y^4=t^{12}u^{-4}$ term in the ratio.
It lies at the first order left undetermined by the single-wrapping
calculation in~\cite{Fujiwara:2021xgu},
where their expansion parameter is $t^{3/2}$. We will check
this coefficient directly in section~\ref{sec:gge-orientations}.

\subsection{The first \texorpdfstring{$z_5$}{z5}-deformation at fixed wrapping number}
\label{sec:gge-first}

How early can a $z_5$-deformation appear once $p_3$ is nonzero?
Consider $1\leq n<K$ coincident giants. A constant deformation of
$\zeta_2^n=0$ is forbidden, but we can add a monomial in $\zeta_1$
with the same orbifold phase. The one of lowest degree gives
\begin{equation}
 \zeta_2^n+\epsilon\zeta_1^{K-n}=0,\qquad
 \frac{x^{K-n}}{y^n}=(p_1p_2p_3)^{K-n}h^K .
 \label{eq:gge-first-shape}
\end{equation}
The deformed surface still passes through the two fixed points.
Each additional giant lowers the required degree in $\zeta_1$
by one. At $n=1$ this reproduces
the first $\Phi_1\sim z_5$ mode of section~\ref{sec:gge-flavor}. At $n=K$
the same formula gives the constant deformation
in~\eqref{eq:gge-shrink}.

To isolate the contribution of the $\Phi_1$, we first
evaluate the terms independent of $h$. For arbitrary $p_3$,
appendix~\ref{app:gge-linear} gives
\begin{equation}
 \left.\mathcal I^{\rm ADHM}_K(Y)\right|_{h=0}
 =\PE\!\left[Y\chi\,
 \frac{1-p_1p_2p_3}{(1-p_1)(1-p_2)(1-p_3)}\right].
 \label{eq:gge-h-zero}
\end{equation}
This extends the symmetric product~\eqref{eq:gge-particles} to
nonzero $p_3$ and is manifestly symmetric in the three $p_i$.
Subtracting this contribution at fixed $n$, we find for $1\leq n<K$,
\begin{equation}
 \begin{aligned} \hspace{-0.8em}
 I^{\rm ADHM}_{n,K}-\left.I^{\rm ADHM}_{n,K}\right|_{h=0} \!
 = (p_1p_2p_3)^{K-n}h^K
 \frac{1-p_1p_2}{(1-p_1)(1-p_2)}\,
 e_n(\mu)e_n(\nu^{-1}) +O(p_3^{K-n+1}) \;.
 \end{aligned}
 \label{eq:gge-first}
\end{equation}
Here $e_n$ is the elementary symmetric polynomial of degree $n$.
Thus the first deformation transforms in
$(\wedge^n\mathbf K,\wedge^n\overline{\mathbf K})$. For $1<n<K$
this term occurs earlier than the first $\Phi_1$ excitation in the
symmetric product of $n$ single-brane indices, which starts at
order $p_3^{K-1}$.

To see the origin of the exterior powers, recall the trace of $K$
adjoint scalars at $p_3=0$. A harmonic on the sphere allows an
arrow in the trace to advance by more than one label at a pole.
To go once around the $K$ labels with only $n$ colors, the
harmonics must supply at least $K-n$ additional steps. Each such
step costs one power of $p_3$ in a closed chain. At the first
allowed order the chain visits $n$ distinct labels at each pole
in cyclic order. Every choice of the two subsets contributes with
the same coefficient, giving the two elementary symmetric
polynomials. Appendix~\ref{app:gge-linear} gives the counting,
including the contribution of the fundamental fields.

For $n=K-1$ the chain omits just one label at each pole. If these
labels are $\alpha$ and $\beta$, the flavor weight is
\begin{equation}
 \frac{\prod_{\gamma\ne\alpha}\mu_\gamma}
      {\prod_{\delta\ne\beta}\nu_\delta}
 =\frac{\nu_\beta}{\mu_\alpha}.
 \label{eq:gge-missing}
\end{equation}
Summing over $\alpha,\beta$ gives the conjugate bifundamental
$\bar\chi$. For $K=2$ this is already a mode of a single brane,
with $\bar\chi=\chi$. The first example of a collective excitation
at this order is therefore $K=3$.

For two branes at $K=3$ the coefficient of $p_3$ is
\begin{equation}
 [p_3]I^{\rm ADHM}_{2,3}
 =\frac{1-p_1p_2}{(1-p_1)^2(1-p_2)^2}\,\chi^2
 +\frac{p_1p_2(1-p_1p_2)}{(1-p_1)(1-p_2)}\,h^3\bar\chi .
 \label{eq:gge-example}
\end{equation}
The first term follows by exciting one of the two branes in the
symmetric square of~\eqref{eq:gge-one}. The second has precisely
the weight of the deformation $\zeta_2^2+\epsilon\zeta_1=0$ and
transforms in $(\overline{\mathbf 3},\mathbf 3)$. Both $\chi$ and
$\bar\chi$ reduce to nine at unit flavor fugacities. Keeping the
flavor fugacities is therefore essential for testing the
representation of this excitation.

\subsection{Comparison with the 6d index}
\label{sec:gge-nonzero}

We now compare the two sides of \eqref{eq:gge} at fixed $ N $ and $ K $. At zero KK momentum, \eqref{eq:gge-finite} agrees with \eqref{eq:10-index-zero} for arbitrary $ N $ and $ K>1 $. Including non-zero KK momenta, we use \eqref{eq:6d-1-0-index} to write \eqref{eq:gge} as
\begin{align}\label{eq:gge-comparison}
    \frac{\mathcal{I}_{N,K}(p_3=0)}{\mathcal{I}_{\infty,K}}
    \frac{Z_{\mathrm{inst}}(p_3)}{Z_{\mathrm{inst}}(p_3=0)}
    = \sum_{n=0}^\infty y^{Nn} \left. I^{\mathrm{ADHM}}_{n,K} \right|_{h=y^{-1}} \, .
\end{align}
As in section~\ref{sec:m5-brane-index}, we assume that no further flop transitions are required.

We evaluated the left hand side by dividing the 6d indices in Table~\ref{tab:char-expansion} by the large-$ N $ index \eqref{eq:gge-bulk}. The free tensor multiplet is subtracted in both indices. On the right hand side, we expanded \eqref{eq:gge-integral} up to second order in each $ p_i $, keeping the coefficients as rational functions of $ h $.%
\footnote{At fixed order in the $ p_i $, only the modes of weight $ h s_a/s_b $ can have arbitrarily large occupation numbers. Along a directed cycle of $ \ell $ such modes, we can subtract their minimum occupation number without changing the gauge charges. Summing over the minimum gives $ 1/(1-h^\ell) $ and leaves at least one mode unoccupied. Once all cycles are eliminated, gauge invariance restricts the sum to finitely many terms.}
We then set $ h=y^{-1} $ and expanded in $ y $ as in section~\ref{sec:gge-smooth}. To compare the coefficients, we use
\begin{align*}
    p_1^{a_1}p_2^{a_2}p_3^{a_3}y^b
    = t^{2(a_1+a_2+a_3)+3b} u^{-b} z_1^{a_1-a_3} z_2^{a_2-a_3} \, .
\end{align*}
We found that the sum over $ 0\leq n\leq 6 $ reproduces all the coefficients with $ 0\leq a_i\leq 2 $ up to the orders shown in Table~\ref{tab:gge}, keeping both sets of flavor fugacities. The order in $ t $ need not increase with $ n $. For instance, for $ (N,K)=(2,3) $, five M2-branes contribute $ -(p_1p_2p_3)^2 y\bar\chi=-t^{15}u^{-1}\bar\chi $, whereas the first contribution from four M2-branes in this range is of order $ t^{18} $.

\begin{table}[htb]
    \centering\small
    \begin{tabular}{@{}ccccccccc@{}}
    \toprule
    & \multicolumn{2}{c}{6d index} & \multicolumn{6}{c}{First contribution from $ n $ M2-branes} \\
    \cmidrule(lr){2-3}\cmidrule(l){4-9}
    $(N,K)$ & Direct & Using $S_3\times\Z_2$ & $n=1$ & $n=2$ & $n=3$ & $n=4$ & $n=5$ & $n=6$ \\
    \midrule
    $(2,2)$ & $t^{14}$ & $t^{35}$ & $t^6$ & $t^{12}$ & $t^{12}$ & $t^{18}$ & $t^{24}$ & $t^{30}$ \\
    $(2,3)$ & $t^{12}$ & $t^{25}$ & $t^6$ & $t^6$ & $t^{12}$ & $t^{18}$ & $t^{15}$ & $t^{21}$ \\
    $(3,2)$ & $t^{18}$ & $t^{35}$ & $t^9$ & $t^{18}$ & $t^{21}$ & $t^{30}$ & -- & -- \\
    $(3,3)$ & $t^{12}$ & $t^{23}$ & $t^9$ & $t^{12}$ & $t^{21}$ & -- & -- & -- \\
    \bottomrule
    \end{tabular}
    \caption{Orders of agreement with the 6d index in Table~\ref{tab:char-expansion} for $ 0\leq a_i\leq 2 $. The last six columns give the first non-zero contribution at each wrapping number within this range. A dash indicates that there is no contribution to the order compared.}
    \label{tab:gge}
\end{table}

Let us illustrate the comparison for two M2-branes. Consider the coefficient of $ p_1p_2p_3 y^{2N-K} $. For $ K=3 $, it follows from \eqref{eq:gge-example} that
\begin{align}
    [p_1p_2p_3]\, y^{2N} \left. I^{\mathrm{ADHM}}_{2,3} \right|_{h=y^{-1}}
    = 3y^{2N}\chi^2 + y^{2N-3}\bar\chi \, .
    \label{eq:gge-two-fixed}
\end{align}
The second term is the contribution of the deformation $ \zeta_2^2+\epsilon\zeta_1=0 $. For $ K=2 $, evaluating \eqref{eq:gge-integral} for two M2-branes gives
\begin{align}
    [p_1p_2p_3]\, I^{\mathrm{ADHM}}_{2,2}
    = 3\chi^2 + h^2 \chmu{2}\chnu{2} - \frac{2h^2}{1-h^2} \, ,
    \label{eq:gge-two-k2}
\end{align}
where $ \chmu{2} $ and $ \chnu{2} $ are the adjoint characters of the two $ \mathrm{SU}(2) $ flavor symmetries. The pole at $ h^2=1 $ arises from the sectors with $ m_1=m_2 $ and $ \eta_1\ne\eta_2 $, in which both $ h s_1/s_2 $ and $ h s_2/s_1 $ survive the orbifold projection. Upon setting $ h=y^{-1} $, the last term becomes $ 2/(1-y^2) $. Including the classical factor $ y^{2N} $, only the second term contributes at order $ y^{2N-2} $.

For $ N=2,3 $ and both values of $ K $, we checked that only $ n=2 $ contributes to the coefficient of $ p_1p_2p_3 y^{2N-K} $ in the sum up to $ n=6 $. Expanding the left hand side of \eqref{eq:gge-comparison}, we indeed obtain
\begin{align*}
    [p_1p_2p_3 y^{2N-K}]\, \frac{\mathcal{I}_{N,K}}{\mathcal{I}_{\infty,K}}
    = \begin{cases}
        (\mathbf{3},\mathbf{3}) & \text{for } K=2 \, ,\\
        (\overline{\mathbf{3}},\mathbf{3}) & \text{for } K=3 \, .
    \end{cases}
\end{align*}

We can also isolate the contribution of the deformation at $ K=3 $ by dividing the generating function of the ADHM indices by its value at $ p_3=0 $. Keeping $ Y $ and $ h $ independent, we obtain
\begin{align}
    [Y^2p_3]\frac{\mathcal{I}^{\mathrm{ADHM}}_3(Y;p_3)}{\mathcal{I}^{\mathrm{ADHM}}_3(Y;0)}
    &= [p_3] I^{\mathrm{ADHM}}_{2,3}
    - \left. I^{\mathrm{ADHM}}_{1,3}\right|_{p_3=0} [p_3] I^{\mathrm{ADHM}}_{1,3} \nonumber\\
    &= \frac{p_1p_2(1-p_1p_2)}{(1-p_1)(1-p_2)} h^3\bar\chi \, .
    \label{eq:gge-two-ratio}
\end{align}
The second term in the first line cancels the term proportional to $ \chi^2 $ in \eqref{eq:gge-example}. More generally, for $ 1\leq n<K $, the first $ h $-dependent term is of order $ p_3^{K-n} $. Thus only $ n=K-1 $ in this range gives an $ h $-dependent contribution at first order in $ p_3 $. Combining \eqref{eq:gge-h-zero} and \eqref{eq:gge-first}, we find for $ K\geq 2 $
\begin{align}\label{eq:gge-linear}
    [p_3]\frac{\mathcal{I}^{\mathrm{ADHM}}_K(Y;p_3)}{\mathcal{I}^{\mathrm{ADHM}}_K(Y;0)}
    = \frac{1-p_1p_2}{(1-p_1)(1-p_2)}
      \left( Y\chi+p_1p_2 Y^{K-1}h^K\bar\chi \right) + \mathcal{O}(Y^K) \, .
\end{align}
For $ K=2 $, both terms arise from a single M2-brane. For $ K>2 $, the second term is due to $ K-1 $ coincident M2-branes and transforms in the conjugate bifundamental representation.

\subsection{Relation to the double-sum giant graviton expansion}
\label{sec:gge-orientations}

Fujiwara, Imamura and Mori \cite{Fujiwara:2021xgu} proposed the following giant graviton expansion for the same ratio of the 6d indices as in \eqref{eq:gge},
\begin{align}\label{eq:gge-double-sum}
    \frac{\mathcal{I}_{N,K}}{\mathcal{I}_{\infty,K}}
    = \sum_{n_1,n_2\geq 0}\mathcal{I}^{(n_1,n_2)} \, , \qquad
    \mathcal{I}^{(0,0)}=1 \, ,
\end{align}
where $ n_1 $ and $ n_2 $ are the numbers of M2-branes wrapping $ \zeta_1=0 $ and $ \zeta_2=0 $, respectively. The classical contribution is $ x^{Nn_1}y^{Nn_2} $ and the wrapping charge is $ n_1-n_2 $ modulo $ K $ in the conventions of \cite{Fujiwara:2021xgu}. They expanded the index in $ t $ at fixed $ u,z_i,\mu_\alpha,\nu_\alpha $, where
\begin{align}\label{eq:gge-t-order}
    p_i=t^2z_i \, , \qquad z_1z_2z_3=1 \, , \qquad x=t^3u \, , \qquad y=t^3/u \, ,
\end{align}
and their expansion parameter $ q $ is $ t^{3/2} $. In this expansion, both $ \mathcal{I}^{(0,1)} $ and $ \mathcal{I}^{(1,0)} $ contribute at order $ t^{3N} $. As we saw in section~\ref{sec:gge-flavor}, $ \mathcal{I}^{(0,1)} $ is obtained by multiplying \eqref{eq:gge-one} by $ y^N $ and setting $ h=y^{-1} $. Exchanging $ x $ and $ y $ and replacing $ \chi $ by $ \bar\chi $ gives $ \mathcal{I}^{(1,0)} $.

\paragraph{The two orientations}
Simply setting $ n_1=0 $ in \eqref{eq:gge-double-sum} would miss $ \mathcal{I}^{(1,0)} $ already at order $ t^{3N} $. To see how the states of this M2-brane appear in \eqref{eq:gge}, let us consider the second term in \eqref{eq:gge-linear}. Including the classical contribution of the $ K-1 $ M2-branes, the lowest order term in $ p_1 $ and $ p_2 $ has weight
\begin{align}\label{eq:gge-opposite}
    \left. p_1p_2p_3 Y^{K-1}h^K \right|_{Y=y^N,\,h=y^{-1}}
    = x y^{(K-1)(N-1)}
    = x^N \left( \frac{y^{K-1}}{x} \right)^{N-1} \, .
\end{align}
The last expression is precisely the weight of the M2-brane wrapping $ \zeta_1=0 $ with $ N-1 $ excitations of its lowest transverse mode. Both contributions transform in the conjugate bifundamental representation.

Indeed, the $ K-1 $ M2-branes and the single M2-brane carry the same wrapping charge and are related by the deformation \eqref{eq:gge-first-shape},
\begin{align}\label{eq:gge-two-charts}
    \zeta_2^{K-1}+\epsilon\zeta_1=0 \, , \qquad \text{or equivalently} \qquad
    \zeta_1+\epsilon^{-1}\zeta_2^{K-1}=0 \, .
\end{align}
Expanding around $ \epsilon=0 $ and $ \epsilon^{-1}=0 $, we obtain the modes of weights $ x/y^{K-1} $ and $ y^{K-1}/x $, respectively.

For $ 1\leq n<K $, the calculation in appendix~\ref{app:gge-linear} gives
\begin{align}\label{eq:gge-repeated}
    [(p_1p_2p_3)^{r(K-n)} h^{rK}]\, I^{\mathrm{ADHM}}_{n,K}
    = e_n(\mu)e_n(\nu^{-1}) \, , \qquad r\geq 1 \, .
\end{align}
At $ r=0 $, the same representation occurs once in the symmetric product \eqref{eq:gge-particles} by the Cauchy identity. Setting $ n=K-1 $, we thus find the following terms common to the two expansions,
\begin{align}\label{eq:gge-overlap}
    y^{N(K-1)} \left(\frac{x}{y^{K-1}}\right)^r \bar\chi
    = x^N \left(\frac{y^{K-1}}{x}\right)^{N-r} \bar\chi \, , \qquad 0\leq r\leq N \, .
\end{align}
For example, for $ (N,K)=(2,3) $, the three terms are $ y^4\bar\chi $, $ xy^2\bar\chi $ and $ x^2\bar\chi $. The term $ xy^2\bar\chi=t^9u^{-1}\bar\chi $ is precisely the contribution of the deformation in \eqref{eq:gge-two-fixed}. The next term $ x^2\bar\chi $ is the ground state contribution of the M2-brane wrapping $ \zeta_1=0 $.

\paragraph{Order of the fugacity expansion}
Equation \eqref{eq:gge-overlap} compares a finite set of weights. In the expansion in $ p_i $, the left hand side continues to $ r>N $. For $ K>2 $, each excitation increases the power of each $ p_i $ by one at fixed $ y $, but decreases the power of $ t $ at fixed $ u $, since $ x/y^{K-1}=t^{3(2-K)}u^K $. Thus we cannot expand the single sum \eqref{eq:gge} in $ t $ term by term.

Conversely, let us expand $ \mathcal{I}^{(1,0)} $ in $ p_i $ at fixed $ y $. Substituting $ x=p_1p_2p_3/y $ into the single-letter index obtained by exchanging $ x $ and $ y $ in \eqref{eq:gge-one}, the terms with negative powers of $ p_i $ are
\begin{align*}
    \sum_{\ell=1}^{\infty} y^{K\ell}
    \left( \frac{1}{p_1p_2p_3} - \sum_{i=1}^3 \frac{1}{p_i} \right) \, .
\end{align*}
Following the prescription of \cite[eqs.~(54), (55)]{Imamura:2022aua} for $ K=1 $, we rewrite the contribution to the plethystic exponential at each $ \ell $ as
\begin{align}\label{eq:gge-negative}
    \frac{\prod_{i=1}^3 (1-a/p_i)}{1-a/(p_1p_2p_3)}
    = a^2 \frac{\prod_{i=1}^3 (1-p_i/a)}{1-p_1p_2p_3/a} \, , \qquad a=y^{K\ell} \, .
\end{align}
Taking the product up to $ \ell=L $ gives an overall factor of $ y^{KL(L+1)} $. At total degree $ D $ in the $ p_i $, the remaining factors in \eqref{eq:gge-negative} can lower the power of $ y $ by at most $ KLD $, and the classical contribution $ x^N $ gives a further factor of $ y^{-N} $. All other letters have non-negative powers of $ y $. Thus the coefficient of any fixed monomial in $ p_i $ and $ y $ vanishes as $ L\to\infty $. With this prescription, $ \mathcal{I}^{(1,0)} $ drops out as a separate contribution in the expansion in $ p_i $. To derive \eqref{eq:gge} from \eqref{eq:gge-double-sum}, one would have to extend this argument to all sectors with $ n_1>0 $.

\paragraph{First correction to the two single wrappings}
In \cite{Fujiwara:2021xgu}, the index was computed including the vacuum and the two single wrappings, with corrections expected at order $ t^{6N} $. We now use the full character expansions of Table~\ref{tab:char-expansion} through order $ t^{6N} $, without restricting the powers of the $ p_i $ as in Table~\ref{tab:gge}. For $ K=2 $, the two transverse modes have weights $ u^{\pm 2} $ of order $ t^0 $. We first add the two single wrapping contributions at each order in $ t $. For instance, at order $ t^{3N} $ we obtain
\begin{align}\label{eq:gge-k2-poles}
    \chi \left( \frac{y^N}{1-x/y}+\frac{x^N}{1-y/x} \right)
    = \chi \sum_{r=0}^N x^r y^{N-r} \, .
\end{align}
For $ N=2 $, the term $ xy\chi $ gives the neutral component of the $ \mathrm{SU}(2) $ triplet.

Subtracting the vacuum and the two single wrapping contributions from the ratio of the 6d index to \eqref{eq:gge-bulk}, we find for all four examples in Table~\ref{tab:char-expansion}
\begin{align}\label{eq:gge-remainder}
    \frac{\mathcal{I}_{N,K}}{\mathcal{I}_{\infty,K}}
    -1-\mathcal{I}^{(0,1)}-\mathcal{I}^{(1,0)}
    = t^{6N} C_{N,K}+\mathcal{O}(t^{6N+1}) \, .
\end{align}
The coefficients $ C_{N,K} $ are singlets of $ \mathrm{SU}(3)_z $. Denoting the characters of $ \mathrm{SU}(K)\times\mathrm{SU}(K) $ by the corresponding representations and setting $ \chu{j}=u^j+u^{j-2}+\cdots+u^{-j} $, we obtain
\begin{align}\label{eq:gge-remainder-chars}
    \begin{split}
        C_{2,2} &= (\mathbf{3},\mathbf{3})\bigl(\chu{4}+1\bigr) \, ,\\
        C_{3,2} &= (\mathbf{3},\mathbf{3})\bigl(\chu{6}+\chu{2}\bigr) \, ,\\
        C_{N,3} &= u^{-2N}(\mathbf{6},\overline{\mathbf{6}})+(\mathbf{8},\mathbf{8})
        +u^{2N}(\overline{\mathbf{6}},\mathbf{6}) \, , \qquad N=2,3 \, .
    \end{split}
\end{align}
For $ (N,K)=(3,3) $, the coefficient of $ t^{18} $ uses the symmetry assumptions of Table~\ref{tab:char-expansion}. The other three coefficients are within the range of the direct calculation.

For $ K=2 $, the terms proportional to $ u^{-2N} $ and $ u^{2-2N} $ in $ C_{N,2} $ both transform in $ (\mathbf{3},\mathbf{3}) $. Their weights are $ y^{2N} $ and $ p_1p_2p_3 y^{2N-2} $, in agreement with \eqref{eq:gge-singlet} and \eqref{eq:gge-two-k2}, respectively.

For $ K=3 $, the ground states of two M2-branes wrapping $ \zeta_2=0 $ give
\begin{align*}
    y^{2N}\bigl[(\mathbf{6},\overline{\mathbf{6}})+(\overline{\mathbf{3}},\mathbf{3})\bigr] \, .
\end{align*}
The second term also occurs in $ \mathcal{I}^{(1,0)} $, as can be seen by setting $ r=0 $ in \eqref{eq:gge-overlap}. It is therefore subtracted in \eqref{eq:gge-remainder}, leaving only $ (\mathbf{6},\overline{\mathbf{6}}) $ at order $ t^{6N}u^{-2N} $.

Finally, consider the term $ (\mathbf{8},\mathbf{8}) $ in $ C_{2,3} $. Its weight is $ t^{12}u^0=x^2y^2=(p_1p_2p_3)^2 $. In the calculation of Table~\ref{tab:gge}, this term comes from three M2-branes,
\begin{align*}
    [p_1^2p_2^2p_3^2 y^0]\left( y^6 \left. I^{\mathrm{ADHM}}_{3,3} \right|_{h=y^{-1}} \right)
    = (\mathbf{8},\mathbf{8}) \, .
\end{align*}
Thus the two terms $ u^{-4}(\mathbf{6},\overline{\mathbf{6}}) $ and $ (\mathbf{8},\mathbf{8}) $ in $ C_{2,3} $ arise from two and three M2-branes in \eqref{eq:gge}, respectively.

\section{Discussion and outlook} \label{sec:conclusion}

In this paper, we proposed a closed-form expression for the superconformal index of the 6d $ \mathcal{N}=(1,0) $ theory on $ N $ M5-branes probing a $ \mathbb{C}^2/\mathbb{Z}_K $ singularity. Extending the prescription for the $ \mathcal{N}=(2,0) $ theory \cite{Okazaki:2026gwj, Bullimore:2026itn, Bullimore:2026mub}, we reduced the 6d theory to the 5d $ \mathrm{SU}(N)^K $ circular quiver gauge theory on $ S^1 \times \HS^4 $. Motivated by the complete closure of a maximal puncture in class $ \mathcal{S}_K $ theories, we used an orbifold Nahm pole boundary condition on $ S^1 \times S^3 $. Requiring that the pole be preserved under the twist along $ S^1 $ fixes the Coulomb parameters in terms of the 6d fugacities. The 6d index is then determined by a single 5d instanton partition function evaluated at these values. For $ (N,K)=(2,2) $ and $ (2,3) $, we recovered the enhanced flavour symmetries $ \mathrm{SO}(7) $ and $ \mathrm{SU}(6) $, respectively. We also extended the fugacity expansion beyond the single-wrapping approximation of \cite{Fujiwara:2021xgu} and decomposed the first few terms of the index into the contributions from superconformal multiplets.

The giant graviton expansion independently tests this proposal. Using supersymmetric localization in the 3d $ \mathcal{N}=4 $ $ \mathrm{U}(n) $ ADHM theory, we computed the index of $ n $ M2-branes wrapping $ S^2/\mathbb{Z}_K \subset S^4/\mathbb{Z}_K $. For $ K>1 $, the M2-branes couple to the two 7d $ \mathrm{SU}(K) $ gauge fields at the north and south poles of $ S^2/\mathbb{Z}_K $. For a single M2-brane, the sector with magnetic flux $ m/K $ and gauge holonomies $ \eta $ and $ \eta' $ at the two poles carries the weight $ \hat{Q}^d \mu_\eta/\nu_{\eta'} $, where $ d=(m+\eta-\eta')/K $ is the KK momentum along the M-theory circle. Including the classical contribution $ y^N $ of the giant graviton, the $ K^2 $ ground states at $ d=0 $ have precisely the weights $ y^N\mu_\eta/\nu_{\eta'} $ of the long mesons on the tensor branch. In the 5d calculation, the weights with $ \eta<\eta' $ arise only after flopping the instanton hypermultiplets.

Since the flavor fugacities enter the ADHM index only through the gauge holonomies at the two poles, the representations appearing at wrapping number $ n $ in the expansion of $ \mathcal{I}_{N,K}/\mathcal{I}_{\infty,K} $ are restricted to those in $ (\mathbf{K},\overline{\mathbf{K}})^{\otimes n} $. The first non-zero wrapping number admitting a flavor singlet is thus $ n=K $. Geometrically, a single M2-brane carries a unit of $ \mathbb{Z}_K $ wrapping charge \cite{Fujiwara:2021xgu}, while $ K $ coincident M2-branes can move away from the two fixed points and shrink to zero size. In the $ p_3\to 0 $ limit, we summed the ADHM indices over all wrapping numbers exactly. For $ n<K $ and $p_3=0$, the index is the $ n $-th symmetric product of the single M2-brane index. At $ n=K $, the collective motion of the M2-branes gives an additional singlet contribution. Upon analytic continuation to the 6d fugacities, this term truncates the infinite tower of supergravity modes. Up to the common factor $ (1-p_1p_2)/((1-p_1)(1-p_2)) $, the two terms in the plethystic logarithm combine as
\begin{align}
    \sum_{\ell=1}^{\infty} y^{K\ell}
    + \left. \frac{Y^K h^K}{1-h^K} \right|_{Y=y^N,\,h=y^{-1}}
    = \sum_{\ell=1}^{N-1} y^{K\ell} \, .
\end{align}
Here $ Y $ counts the wrapped M2-branes and $ h $ is the fugacity for the scalar $\Phi_1$ describing the $z_5$-direction. Together with the symmetric product of single M2 contribution, the remaining modes reproduce the proposed 6d index at $ p_3=0 $. For $ 1\leq n<K $, the first fluctuation in the transverse direction contributes at order $ p_3^{K-n} $ in the $ (\wedge^n\mathbf{K},\wedge^n\overline{\mathbf{K}}) $ representation. For $ K=3 $, two M2-branes thus contribute a conjugate bifundamental at order $ p_3 $. We found agreement with the instanton calculation to the orders shown in Table~\ref{tab:gge}.

There are several directions for future work. First, it would be desirable to derive the orbifold Nahm pole boundary condition directly from the D4-D6 system at the $ \mathbb{C}^2/\mathbb{Z}_K $ singularity. Such a derivation could clarify why the 6d superconformal index can be computed from the 5d instanton partition function evaluated at a specific point on the Coulomb branch. It could also explain how the brane configuration selects the chamber used in the 5d calculation.

Second, it would be interesting to compute the index on $ S^1 \times S^2/\mathbb{Z}_K $ directly in the ABJM theory. In flat space, the ADHM theory with one fundamental hypermultiplet flows to the $ \mathcal{N}=8 $ fixed point described by the level-one ABJM theory \cite{Kapustin:2010xq, Gang:2011xp}. Comparing the two indices would test this duality on the orbifold. In particular, one would need to understand how the fractional monopoles and their charges under the two $ \mathrm{SU}(K) $ flavor symmetries are realized in the ABJM theory.

Third, we could investigate whether both the M2- and M5-brane indices can be obtained by reducing along the same circle, in the spirit of \cite{Okazaki:2026gwj}. In section~\ref{sec:brane}, we reduced M-theory to type IIA along two different circles. One could instead use the circle generated by $ J_1-J_5 $, which acts transversely to the M2-branes and rotates the $ z_1 $-plane on the M5-branes. With this choice, the topological charge of the 3d theory is $ T'=J_1-J_5=-2L $, and the orbifold generator can be written as $ J_5-J_4=j+R-T'/2 $. Since the topological symmetry acts trivially on the elementary fields, it is unclear how to implement the orbifold projection on monopole operators in the localization calculation. We expect 3d mirror symmetry to relate this description to that of section~\ref{sec:m2-brane-index}. We could test this by computing the orbifold index in the mirror ADHM theory and checking whether it reproduces the sum over gauge holonomies at the two poles, including their flavor weights.

Finally, we can exchange the roles of the M2- and M5-branes by considering the near-horizon geometry of the $ n $ M2-branes in Table~\ref{tab:branes-flat}. For $ K>1 $, the $ \mathbb{Z}_K $ action on $ \mathrm{AdS}_4 \times S^7 $ has a fixed locus $ \mathrm{AdS}_2 \times S^5 $. The $ N $ M5-branes now become giant gravitons wrapping the $ S^5 $ at the center of $ \mathrm{AdS}_2 $. As in the flat space brane configuration, the M5-branes divide the worldvolume of the 7d $ \mathrm{SU}(K) $ gauge theory into two regions, which extend to the north and south poles of $ S^2/\mathbb{Z}_K $ at the boundary of $ \mathrm{AdS}_4 $, respectively. This suggests a giant graviton expansion of the ADHM orbifold index in terms of wrapped M5-branes. In such an expansion, the contribution of $ N $ M5-branes would be given by the 6d $ \mathcal{N}=(1,0) $ index $ \mathcal{I}_{N,K} $ with the two sets of flavor fugacities identified with those at the two poles.

\acknowledgments
We would like to thank Nakwoo Kim, Sungjoon Kim and Jaewon Song for useful discussions. We thank Hee-Cheol Kim for sharing their result on 6d superconformal indices. The research of JC is supported by a KIAS Individual Grant PG106601. The research of MK is supported by a KIAS Individual Grant QP097502. The research of JL and PLR is supported by the National Research Foundation of Korea (NRF) Grants RS-2024-00405629, RS-2026-25482546.

\paragraph{AI statement}
The authors used ChatGPT Astra and Claude Opus/Fable to assist with calculations and proofreading.

\appendix

\section{Fractional monopoles in type IIA}\label{app:adhm-rr}
In this appendix, we verify the identification of fractional monopoles with fractional D0-branes used in section~\ref{sec:adhm-7d}. We also explain the relation between their untwisted D0-brane charges and KK momenta.
We consider a single D2-brane and use the same orientation for the disks $D_i$ at the two poles, including the relative minus sign as in~\eqref{eq:WZ}.

\paragraph{Twisted RR charges}
The $K$ fractional D0-branes carry the same untwisted D0-brane charge $1/K$ and are distinguished by their couplings to the $K-1$ twisted RR gauge fields.
Let $t_\ell=\omega^\ell$, $\ell=1,\ldots,K-1$. We normalize the charge of a fractional D0-brane wrapping $D_{i-1}-D_i$ in the $\ell$-th twisted sector to $t_\ell^{-i}$. 

The twisted RR charges of fractional D-branes on $\mathbb C^2/\Z_K$ can be obtained from their boundary states~\cite[eqs.~(3.14)-(3.16)]{Takayanagi:Tachyons}. In particular, the twisted RR charge of a D2-brane extending along one of the two complex planes differs from that of a D0-brane by a factor proportional to $(2\sin(\pi\ell/K))^{-1}$. With the orbifold action and the compensating gauge transformation chosen in section~\ref{sec:adhm-holonomy}, the Chan-Paton factor in the orbifold projector for a disk with holonomy $\omega^i$ is $t_\ell^{-i-1/2}$. Choosing the relative phase of the D2- and D0-brane charges consistently with the orientation of the disks, we obtain
\begin{equation}
 q_\ell(i)=\frac{t_\ell^{-i-1/2}}{t_\ell^{1/2}-t_\ell^{-1/2}}
          =\frac{t_\ell^{-i}}{t_\ell-1} \;.
\end{equation}
The denominator is the difference of the two spinor characters in the complex plane along the D2-brane transverse to the D0-brane. 
Notice that $\sum_{i=0}^{K-1}q_\ell(i)=0$, consistent with the absence of a diagonal $\U(1)$ gauge field in the twisted sector.

Consider a fractional monopole at the north pole which increases $m$ by one and changes the holonomy from $\eta=i$ to $\eta=[i-1]_K$. The resulting change in the twisted RR charge is
\begin{equation}\label{eq:adhm-twisted-N}
    q_\ell([i-1]_K)-q_\ell(i)
    =\frac{t_\ell^{-i+1}-t_\ell^{-i}}{t_\ell-1}
    =t_\ell^{-i} \;.
\end{equation}
Similarly, a fractional monopole at the south pole increases $m$ by one and changes the holonomy from $\eta'=[i-1]_K$ to $\eta'=i$. Taking into account the opposite orientation of the disk at the south pole, we find
\begin{equation}\label{eq:adhm-twisted-S}
    -q_\ell(i)+q_\ell([i-1]_K)=t_\ell^{-i} \;.
\end{equation}
In both cases, the magnetic flux through $S^2/\Z_K$ increases by $1/K$ and the changes in all the twisted RR charges agree with those of the fractional D0-brane wrapping $D_{i-1}-D_i$. This establishes the identification used in section~\ref{sec:adhm-7d}.

\paragraph{Momentum along the M-theory circle}\label{app:adhm-kk}
We now explain the identification of the quantized worldvolume flux of a wrapped D2-brane with the momentum along the M-theory circle. Let $\psi$ be the coordinate along the M-theory circle with period $2\pi$. With the normalization of $B$ in~\eqref{eq:adhm-D0-charge} and the brane charges absorbed into the RR potentials, the eleven-dimensional three-form is given by~\cite{Aharony:2009fc}
\begin{equation}\label{eq:adhm-C3-reduction}
    C_3=C_3^{\rm IIA}-\frac{1}{2\pi}B\wedge d\psi \;.
\end{equation}
Turning on the background gauge field $A_T$ for the rotation of the M-theory circle amounts to replacing $d\psi$ by $d\psi+A_T$ in the metric and the three-form, while keeping the seven-dimensional gauge fields fixed. This induces the shifts
\begin{equation}\label{eq:adhm-RR-shift}
    \delta C_1=A_T \;,\qquad
    \delta C_3^{\rm IIA}=-\frac{1}{2\pi}A_T\wedge B \;.
\end{equation}
The two terms involving $B$ in the WZ coupling of the wrapped D2-brane therefore cancel~\cite{Marolf:2000cb},
\begin{align}\label{eq:adhm-WZ-shift}
    \begin{split}
    \delta S_{\rm WZ}^{\rm D2}
    &=-i\int_{\rm D2}\left[\delta C_3^{\rm IIA}
    +\frac{1}{2\pi}\delta C_1\wedge(B+F_{\rm D2})\right] \notag\\
    &=-\frac{i}{2\pi}\int_{\rm D2}A_T\wedge F_{\rm D2} \;.
    \end{split}
\end{align}
Thus the KK momentum of a D2-brane wrapping $D_{\alpha-1}-D_\alpha$ is given by its quantized worldvolume flux. Using~\eqref{eq:adhm-D0-charge} and the background $B$-field in section~\ref{sec:adhm-7d}, we obtain
\begin{equation}
    T=\frac{1}{2\pi}\int_{D_{\alpha-1}-D_\alpha}F_{\rm D2}
    =\frac{1}{K}-\frac{1}{2\pi}\int_{D_{\alpha-1}-D_\alpha}B
    =\delta_{\alpha 0} \;,
\end{equation}
in agreement with~\eqref{eq:adhm-fractional-KK}.

We can also derive the KK momentum of a single M2-brane directly from the shifts~\eqref{eq:adhm-RR-shift}. Let $\theta_T=\oint_{S^1}A_T$ and $\theta_\alpha^P=\oint_{S^1}A_\alpha^P$ for $P=N,S$, and denote the twisted RR holonomy coupling to the disk $D_\alpha$ by $c_\alpha^P$. For $\theta_T=0$, the coupling of the compact two-cycle $D_\alpha-D_\gamma$ gives $c_\alpha^P-c_\gamma^P=\theta_\alpha^P-\theta_\gamma^P$. Since $\sum_\alpha q_\ell(\alpha)=0$ and $\sum_\alpha\theta_\alpha^P=0$, we have $c_\alpha^P=\theta_\alpha^P$.

Turning on $\theta_T$ at fixed $\theta_\alpha^P$, the shift of $C_3^{\rm IIA}$ induces
\begin{equation}
    \delta c_\alpha^P-\delta c_0^P
    =-\frac{\theta_T}{2\pi}\int_{D_\alpha-D_0}B
    =\frac{\alpha}{K}\theta_T \;,
\end{equation}
where we used $D_\alpha-D_0=-\sum_{\gamma=1}^{\alpha}(D_{\gamma-1}-D_\gamma)$. Taking the traceless part, we obtain
\begin{equation}\label{eq:adhm-twisted-holonomy}
    c_\alpha^P=\theta_\alpha^P
    +\frac{1}{K}\left(\alpha-\frac{K-1}{2}\right)\theta_T \;.
\end{equation}
Combining the untwisted and twisted RR couplings of a D2-brane with magnetic flux $m$ and discrete holonomies $\eta$ and $\eta'$ at the two poles, we find
\begin{equation}\label{eq:iia-shift}
    \exp\left[i\left(\frac{m}{K}\theta_T+c_\eta^N-c_{\eta'}^S\right)\right]
    =\hat Q^{\frac{m+\eta-\eta'}{K}}\frac{\mu_\eta}{\nu_{\eta'}}
    =\hat Q^d\frac{\mu_\eta}{\nu_{\eta'}} \;,
\end{equation}
where we used~\eqref{eq:bundle} in the last equality. This reproduces the KK momentum~\eqref{eq:adhm-T-one} and the effective coupling~\eqref{eq:effective-action} for a single M2-brane.

\section{Details of the giant graviton expansion}
\label{app:gge}

\subsection{The sum over ADHM ranks at \texorpdfstring{$p_3=0$}{p3 = 0}}
\label{app:gge-zero}

We derive~\eqref{eq:gge-zero} starting from~\eqref{eq:gge-integral}.
At $p_3=0$ the vacuum weight restricts every $d_a$ to be non-negative.
Since $x=p_1p_2p_3h$ vanishes, only the lowest harmonics between
colors of equal covering flux survive. We can therefore work at
fixed $m$ and multiply the answers for different $m$ at the end.

Group the colors of flux $m$ into nodes according to their north
pole label $\alpha$. The integer charge, south pole label and weight
of a color at node $\alpha$ are
\begin{equation}
 d_\alpha=\left\lfloor\frac{\alpha+m}{K}\right\rfloor,\quad
 \eta'_\alpha=\alpha+m-Kd_\alpha,\quad
 f_\alpha=Yp_2^{d_\alpha}\frac{\mu_\alpha}{\nu_{\eta'_\alpha}} .
 \label{eq:gge-nodes}
\end{equation}
We retain only nodes with $d_\alpha\geq0$. The Weyl factor together
with the sum over assignments of colors leaves a factor $1/r_\alpha!$
for each node of rank $r_\alpha$. The scalar of weight $h$ connects
$\alpha$ to $\alpha+1$ modulo $K$. For $m<0$ the retained nodes
form an open chain or the empty set. For $m\geq0$ they form a circle.
In the latter case $\alpha\mapsto\eta'_\alpha$ is a permutation, so
$\sum_\alpha d_\alpha=m$ and $\prod_\alpha f_\alpha=Y^K p_2^m$.
The fundamental fields contribute only at $m=0$.

\paragraph{The integral at a node.}
Let $z$ denote the gauge holonomies at a node of rank $r$. The
vector multiplet and the adjoint scalar of weight $p_1$ give
\begin{equation}
 \int d\mu_r(z)=\frac{1}{r!(1-p_1)^r}
 \oint_{|z_A|=1}\prod_{A=1}^r\frac{dz_A}{2\pi i z_A}
 \prod_{A\ne B}\frac{1-z_A/z_B}{1-p_1 z_A/z_B}.
 \label{eq:gge-measure}
\end{equation}
The link from a node with holonomies $w$ to one with holonomies
$z$ has letters $h$ and $-p_1h$, giving the Hall--Littlewood
Cauchy kernel. We use the expansion
of this kernel and the finite-variable scalar product \cite[ch.~III]{Macdonald1995}
\begin{gather}
 K_h(z,w)=\prod_{A,B}\frac{1-p_1h z_A/w_B}{1-h z_A/w_B}
 =\sum_\lambda h^{|\lambda|} B_\lambda
 P_\lambda(z;p_1)P_\lambda(w^{-1};p_1),
 \label{eq:gge-kernel}\\
 \int d\mu_r(z)\,P_\lambda(z;p_1)P_\sigma(z^{-1};p_1)
 =\frac{\delta_{\lambda\sigma}}
 {B_\lambda(p_1;p_1)_{r-\ell(\lambda)}} .
 \label{eq:gge-norm}
\end{gather}
Here $(p_1;p_1)_r=\prod_{j=1}^r(1-p_1^j)$ and
$B_\lambda=\prod_{j\geq1}(p_1;p_1)_{m_j(\lambda)}$, where
$m_j(\lambda)$ counts parts of size $j$. Both partitions
in~\eqref{eq:gge-norm} have length at most $r$.

Orthogonality equates the partitions on consecutive links. For a
partition of length $L$ the sum over the rank at node $\alpha$ gives
\begin{equation}
 \sum_{r\geq L}\frac{f_\alpha^r}{(p_1;p_1)_{r-L}}
 = f_\alpha^L\,\PE\!\left[\frac{f_\alpha}{1-p_1}\right].
 \label{eq:gge-ranks}
\end{equation}
Every triple $(\alpha,\eta',d)$ with $d\geq0$ occurs once as we vary $m$
and $\alpha$. Thus the common exponentials multiply to
$\PE[Y\chi/((1-p_1)(1-p_2))]$. An open end forces the partition
to be empty, so this accounts for the entire contribution of the
open chains.

\paragraph{The circles at positive flux}
On a circle with $m>0$ the factor $B_\lambda$ from each kernel
cancels against a norm. The residual sum is
\begin{equation}
 \sum_\lambda (Y^K p_2^m)^{\ell(\lambda)}h^{K|\lambda|}
 =\prod_{j\geq1}\frac{1}{1-Y^K p_2^m h^{Kj}}
 =\PE\!\left[\frac{Y^K p_2^m h^K}{1-h^K}\right] .
 \label{eq:gge-positive}
\end{equation}
The product follows by summing the multiplicities $m_j(\lambda)$
independently. In particular, a single row of length one requires
at least one color at each of the $K$ nodes.

\paragraph{The circle at zero flux}
By~\eqref{eq:gge-project}, the fundamental scalar couples to node
zero and the antifundamental to node $K-1$. The kernel of the link
from $K-1$ to zero is replaced by
\begin{equation}
 K_h(z,w)\prod_A\frac{1}{1-\sqrt{p_1h}\,z_A}
          \prod_B\frac{1}{1-\sqrt{p_1h}/w_B}.
 \label{eq:gge-fundamental}
\end{equation}
Write $C_{\lambda\sigma}(h)$ for the coefficient of
$P_\lambda(z;p_1)P_\sigma(w^{-1};p_1)$ in this expression.
Orthogonality around the circle sets $\sigma=\lambda$, and
homogeneity gives
$C_{\lambda\lambda}(h)=h^{|\lambda|}C_{\lambda\lambda}(1)$.
The remaining $K-1$ links and $K$ norms leave the sum
\begin{equation}
 \sum_\lambda (Y^K)^{\ell(\lambda)} h^{K|\lambda|}
       \frac{C_{\lambda\lambda}(1)}{B_\lambda}
 =\frac{\PE[Y^K/((1-p_1)(1-h^K))]}{\PE[Y^K/(1-p_1)]}.
 \label{eq:gge-dressed}
\end{equation}
To verify this identity, set $w=z$ in~\eqref{eq:gge-fundamental},
replace $h$ by $h^K$ and sum the rank with fugacity $Y^K$.
By~\eqref{eq:gge-ranks} the result is the left hand side
of~\eqref{eq:gge-dressed} times $\PE[Y^K/(1-p_1)]$. The same
integral computes the Higgs branch Hilbert series of the ordinary
one-flavor ADHM theory. Its rank-$r$ Higgs branch is
$\operatorname{Sym}^r\C^2$, giving the numerator
of~\eqref{eq:gge-dressed}~\cite[eqs.~(2.12)--(2.13)]{Okazaki:2026gwj}.

Combining~\eqref{eq:gge-dressed} with~\eqref{eq:gge-positive} for
all $m>0$, the coefficient multiplying $Y^K h^K/(1-h^K)$ inside
the plethystic exponential is
\begin{equation}
 \frac{1}{1-p_1}+\sum_{m\geq1}p_2^m
 =\frac{1-p_1p_2}{(1-p_1)(1-p_2)}.
 \label{eq:gge-zero-sum}
\end{equation}
Restoring the common factor from~\eqref{eq:gge-ranks} proves
\eqref{eq:gge-zero}.

\subsection{The leading dependence on \texorpdfstring{$h$}{h} for
\texorpdfstring{$1\leq n<K$}{1 <= n < K}}
\label{app:gge-linear}

We first evaluate the part of the index independent of $h$ at
arbitrary $p_1,p_2,p_3$. We then derive the first $h$-dependent
term in~\eqref{eq:gge-first} by counting the projected harmonics.

\paragraph{The index at \texorpdfstring{$h=0$}{h = 0}}
Only arrows within a block of identical $(\eta,\eta',d)$ survive
at $h=0$. In addition to the measure~\eqref{eq:gge-measure},
the letters $p_2p_3$ and $-p_1p_2p_3$ give the kernel
$K_{p_2p_3}(z,z)$ of~\eqref{eq:gge-kernel}.
With $f=Y p_2^{(d)_+}p_3^{(-d)_+}\mu_\eta/\nu_{\eta'}$, the
sum over the rank of the block is
\begin{align}
 \sum_{r\geq0} f^r\int d\mu_r(z)\, K_{p_2p_3}(z,z)
 &=\sum_\lambda\sum_{r\geq\ell(\lambda)}
 \frac{f^r(p_2p_3)^{|\lambda|}}{(p_1;p_1)_{r-\ell(\lambda)}}
 \nonumber\\
 &=\PE\!\left[\frac{f}{1-p_1}+\frac{f p_2p_3}{1-p_2p_3}\right].
 \label{eq:gge-neutral}
\end{align}
Here we used~\eqref{eq:gge-norm} and summed independently over
$r-\ell(\lambda)$ and the multiplicities of the positive parts
of $\lambda$. Using
$\sum_{d\in\Z}p_2^{(d)_+}p_3^{(-d)_+}
=(1-p_2p_3)/[(1-p_2)(1-p_3)]$ and summing the two pole labels
gives~\eqref{eq:gge-h-zero}.

\paragraph{A lower bound on the power of \texorpdfstring{$p_3$}{p3}}
Represent a letter of gauge weight $s_a/s_b$ by an arrow $b\to a$,
including the flavor vertex of~\eqref{eq:gge-project}. In each
monomial selected by the holonomy integrals the numbers of incoming
and outgoing arrows agree at every color. They then agree at
the flavor vertex as well. Each monomial can therefore be
decomposed into simple directed cycles.

For each arrow remove the common harmonic weight
$x^{|\delta|/2+\ell}$, with $\delta=m_a-m_b$.
The remaining signed letters in~\eqref{eq:20-adhm-letter} are
\begin{center}
 \begin{tabular}{@{}lcc@{}}
 \toprule
 Arrow & $\rho=0$ & $\rho=1$\\
 \midrule
 Between colors & $p_1,\ p_2p_3,\ -p_1p_2p_3$
                  & $h,\ -p_1h,\ -p_2p_3h$\\
 flavor to color & $\sqrt{p_1h}\,(1-p_2p_3)$ & \\
 color to flavor & & $\sqrt{p_1h}\,(1-p_2p_3)$\\
 \bottomrule
 \end{tabular}
\end{center}
There is also a vector contribution $-1$ for $a\ne b$ with
$\rho=\ell=0$. Indeed the numerator terms $-1$ and
$p_1p_2p_3h=x$ cancel for every harmonic above the lowest one,
including their orbifold phases.

The projection~\eqref{eq:gge-project} assigns non-negative step
lengths at the two poles,
\begin{equation}
 s_{\rm N}=\rho+\ell+(-\delta)_+,\qquad
 s_{\rm S}=\rho+\ell+(\delta)_+ .
 \label{eq:gge-steps}
\end{equation}
Since $\sum\delta=0$ around a cycle, its total lengths coincide.
Closure at each pole implies
\begin{equation}
 L=\sum s_{\rm N}=\sum s_{\rm S}
 =\sum\rho+\sum\left(\ell+\frac{|\delta|}{2}\right)
 \in K\Z_{\geq0}.
 \label{eq:gge-length}
\end{equation}
This is exactly the power of $h$ on the cycle. In particular, the
two fundamental arrows together contribute one unit to both
$\sum\rho$ and the power of $h$ before the harmonics are included.

A simple cycle has at most one outgoing arrow per color, and the
arrow leaving the flavor vertex has $\rho=0$. Thus
$\sum\rho\leq n$. Since $x=p_1p_2p_3h$, any cycle of positive
length satisfies
\begin{equation}
 \deg_{p_3}\ \geq\ L-\sum\rho\ \geq\ K-n .
 \label{eq:gge-bound}
\end{equation}
For $n<K$ this gives a strictly positive lower bound. At order
$p_3^{K-n}$ precisely one cycle can have positive length in a term
depending on $h$. It winds once at both poles and uses every color,
with $\rho=1$ on each arrow leaving a color. All powers of $p_3$
come from the harmonics, so $d_a\geq0$ and letters with an
explicit $p_2p_3$ are excluded. The common weight is
$h^n x^{K-n}=(p_1p_2p_3)^{K-n}h^K$.

\paragraph{Fixing the two subsets}
The step between consecutive colors is strictly positive at
both poles, including a step through the flavor vertex.
The cycle therefore visits $n$ distinct labels in cyclic order at
each pole. An additional zero-length arrow could only join colors
with identical labels. Only the diagonal $p_1$ modes remain,
giving $(1-p_1)^{-n}$. Ordering the north labels cancels the
factor $1/n!$.

Fix the two subsets $\alpha_1<\cdots<\alpha_n$ and $\beta_1<\cdots<\beta_n$ of
$\{0,\ldots,K-1\}$. For given steps the harmonic is fixed uniquely by
\begin{equation}
 \delta=s_{\rm S}-s_{\rm N},\qquad
 \ell=\min(s_{\rm N},s_{\rm S})-\rho .
 \label{eq:gge-gaps}
\end{equation}
The gaps between successive labels can thus differ at the two poles.

\paragraph{Cycles avoiding the flavor vertex}
Extend the lists by $\alpha_{a+n}=\alpha_a+K$ and $\beta_{a+n}=\beta_a+K$.
Set $\eta_a=\alpha_a$. The north steps are $\alpha_{a+1}-\alpha_a$, so the
south steps are the successive differences of $\alpha_a+m_a$.
The latter integers must be consecutive entries in the extended
south list. Hence for some integer $s$ we have
\begin{equation}
 \alpha_a+m_a=\eta'_a+Kd_a=\beta_{a+s},\qquad
 d_a=\left\lfloor\frac{a+s-1}{n}\right\rfloor,\qquad 1\leq a\leq n .
 \label{eq:gge-shift}
\end{equation}
Requiring all $d_a\geq0$ is equivalent to $s\geq0$.
Conversely every such shift determines an allowed cycle
by~\eqref{eq:gge-gaps}. At $s=0$ all $d_a$ vanish. Each increment
of $s$ raises one $d_a$ by one, so $\sum_a d_a=s$.
On each link the letters $h$ and $-p_1h$ leave a factor $1-p_1$
after extracting $h$. These factors cancel the diagonal modes,
leaving $\sum_{s\geq0}p_2^s=1/(1-p_2)$.

\paragraph{Cycles through the flavor vertex}
The cycle starts at zero and ends at $K$ at each pole. The first
step may vanish and all subsequent steps are positive. The lists
of positions are therefore
\begin{equation}
 (0,\alpha_1,\ldots,\alpha_n,K),\qquad (0,\beta_1,\ldots,\beta_n,K).
\end{equation}
This fixes the pairing, with $m_a=\beta_a-\alpha_a$ and $d_a=0$.
The two fundamental arrows give $p_1h$ and the $n-1$ adjoint links
give $h^{n-1}(1-p_1)^{n-1}$. Including the diagonal modes leaves
$p_1/(1-p_1)$ after extracting $h^n$.

Both types of cycle have the same flavor weight for fixed
subsets. Summing over them gives
\begin{equation}
 [p_3^{K-n}h^K]I^{\rm ADHM}_{n,K}
 =(p_1p_2)^{K-n}\left(\frac{1}{1-p_2}+\frac{p_1}{1-p_1}\right)
 \sum_{\substack{\alpha_1<\cdots<\alpha_n\\\beta_1<\cdots<\beta_n}}
 \prod_{a=1}^n\frac{\mu_{\alpha_a}}{\nu_{\beta_a}} .
 \label{eq:gge-subsets}
\end{equation}
This proves~\eqref{eq:gge-first} and, together with
\eqref{eq:gge-h-zero}, gives~\eqref{eq:gge-linear}.

\paragraph{Higher powers of the mode in normal direction $z_5$}
To obtain~\eqref{eq:gge-repeated}, fix the power of $h$ to be
$rK$ with $r\geq1$. Suppose a decomposition into simple cycles has
$b$ cycles of positive length. Their lengths sum to $rK$ and each
is at least $K$, so $b\leq r$. The harmonics on a cycle of length
$L$ supply $L-\sum\rho$ powers of \emph{each} $p_i$.
All other powers of $p_i$, including those in the vacuum weight,
are non-negative. Applying~\eqref{eq:gge-bound} to every cycle gives
\begin{equation}
 \deg_{p_i}\geq rK-bn\geq r(K-n),\qquad i=1,2,3 .
 \label{eq:gge-all-bounds}
\end{equation}
For equality in all three bounds we need $r$ cycles of length $K$,
each using all $n$ colors with $\rho=1$ on every arrow leaving
a color. Also, $d_a=0$ for all $a$. A pair of fundamental arrows
would cost an extra power of $p_1$, and the same reasoning excludes
the letters $-p_1h$ and $-p_2p_3h$. Thus each cycle consists entirely
of the adjoint scalar of weight $h$ and its harmonics.

Fix the two subsets of labels as above. Since $d_a=0$, the shift
in~\eqref{eq:gge-shift} is zero. The cyclic order fixes the links and
\eqref{eq:gge-gaps} fixes their harmonics. All $r$ cycles must
therefore be copies of the same cycle. The labels are distinct,
so there are no additional zero-length vector arrows.
Each bosonic letter on the cycle is occupied $r$ times, with
coefficient one in the plethystic exponential. The flavor weight
is still $\prod_{a=1}^n\mu_{\alpha_a}/\nu_{\beta_a}$, since it
comes from the vacuum of the $n$ colors. Summing over the two
subsets proves~\eqref{eq:gge-repeated}.

\section{Character expansion}
\label{app:multiplets}

In this section, we give the first orders of $\mathcal{I}_{N,K}$ beyond those in \cite{Fujiwara:2021xgu}.
We use the fugacities $t$ and $z_i$ as in eq.~\eqref{eq:10index} (satisfying $z_1 z_2 z_3 = 1$ as before), but take the flavor fugacities $\mu_{\alpha}$, $\nu_{\alpha}$ and $u$ as in eq.~\eqref{eq:10index-p}.
We will denote the $\SU(3)$ characters with fugacities $z_i$ by $\chi_{[m_1, m_2]}^z$.
Similarly, for $\SU(n)$ we denote the characters by their Dynkin labels as $\chi_{[l_1, \ldots, l_{n-1}]}^{\mathfrak{su}_n}$.
The full character expansions, as indicated in Table~\ref{tab:char-expansion}, can be found in the accompanying files.

\subsection{\texorpdfstring{$(N,K) = (2,2)$}{(N,K)=(2,2)}}

For $(N, K) = (2,2)$, the flavor symmetry group enhances to $\operatorname{SO}(7)$, which contains $\SU(2)_{\mu} \times \SU(2)_{\nu} \times U(1)_u$ as a subgroup.
We denote characters of $\mathfrak{so}(7)$ by $\chi_{[l_1, l_2; l_3]}^{\mathfrak{so}(7)}$, where $l_3$ is the Dynkin label of the short root.
In terms of characters of the naive flavor group, the branching is
\begin{equation}
  \chso{1,0;0} = \chmu{1} \chnu{1} + u^{-2} + 1 + u^{2}.
\end{equation}
The next corrections beyond a single M2-brane giant graviton are
\begin{tseries}
  \item[$t^{12}$:] $-\chso{1,0;0}+\chso{2,0;0}+\chso{0,2;0}+\chz{1,1}\bigl(1-\chso{1,0;0}\bigr)+\chz{3,0}\bigl(1+\chso{0,1;0}\bigr)$,
  \item[$t^{14}$:] $\chz{1,0}\bigl(-\chso{1,0;0}+2\chso{0,1;0}+\chso{2,0;0}+\chso{0,2;0}+\chso{1,0;2}\bigr)+\chz{2,1}\bigl(1-\chso{1,0;0}\bigr)
                   +\chz{4,0}\bigl(1+\chso{0,1;0}\bigr)$.
\end{tseries}

\subsection{\texorpdfstring{$(N,K) = (2,3)$}{(N,K)=(2,3)}}

The flavor symmetry $\SU(6)$ decomposes into $\SU(3)_{\mu} \times \SU(3)_{\nu} \times \U(1)_u$ as
\begin{equation}
  \chsu{6}{1,0,0,0,0} = u^{-1} \chmu{1,0} + u \chnu{1,0}.
\end{equation}
The next corrections are
\begin{tseries}
  \item[$t^{12}$:] $\chsu{6}{0,1,0,1,0}+\chsu{6}{2,0,0,0,2}+\chz{3,0}\bigl(1+\chsu{6}{1,0,0,0,1}\bigr)$,
  \item[$t^{13}$:] $-\chz{0,1}\chsu{6}{0,0,1,0,0}+\chz{2,0}\chsu{6}{0,0,1,0,0}$.
\end{tseries}

\subsection{\texorpdfstring{$(N,K) = (3,2)$}{(N,K)=(3,2)}}

The flavor symmetry group is $\SU(2)_{\mu} \times \SU(2)_{\nu} \times \SU(2)_u$, where $\U(1)_u$ is embedded into $\SU(2)_u$ as
\begin{equation}
  \chu{1} = u^{-1} + u.
\end{equation}
The next corrections are
\begin{tseries}
  \item[$t^{18}$:] $-1-2\chu{4}+3\chu{6}+3\chnu{2}-2\chnu{2}\chu{2}+2\chnu{2}\chu{4}+\chnu{4}\chu{2}+\chnu{6}+3\chmu{2}
                   -2\chmu{2}\chu{2}+2\chmu{2}\chu{4}+2\chmu{2}\chnu{2}\chu{2}+\chmu{2}\chnu{2}\chu{6}+\chmu{2}\chnu{4}+\chmu{4}\chu{2}+\chmu{4}\chnu{2}
                   +\chmu{6}+\chz{1,1}\bigl(3+3\chu{2}-2\chu{4}+5\chnu{2}+\chnu{4}+5\chmu{2}+2\chmu{2}\chnu{2}+\chmu{4}\bigr)
                   +\chz{3,0}\bigl(6+5\chu{2}+3\chu{4}+5\chnu{2}+4\chnu{2}\chu{2}+2\chnu{4}+5\chmu{2}+4\chmu{2}\chu{2}+4\chmu{2}\chnu{2}+2\chmu{4}\bigr)
                   +\chz{4,1}\bigl(1-\chu{2}\bigr)+\chz{6,0}\bigl(1+\chu{2}+\chnu{2}+\chmu{2}\bigr)$,
  \item[$t^{19}$:] $\chz{0,1}\bigl(3\chmu{1}\chnu{1}\chu{3}-\chmu{1}\chnu{3}\chu{1}+\chmu{1}\chnu{3}\chu{3}-\chmu{3}\chnu{1}\chu{1}+\chmu{3}\chnu{1}\chu{3}\bigr)
                   +\chz{2,0}\bigl(3\chmu{1}\chnu{1}\chu{1}+10\chmu{1}\chnu{1}\chu{3}+3\chmu{1}\chnu{1}\chu{5}+3\chmu{1}\chnu{3}\chu{3}+3\chmu{3}\chnu{1}\chu{3}\bigr)
                   -\chz{3,1}\chmu{1}\chnu{1}\chu{1}+\chz{5,0}\chmu{1}\chnu{1}\chu{3}$.
\end{tseries}

\subsection{\texorpdfstring{$(N,K) = (3,3)$}{(N,K)=(3,3)}}

The flavor symmetry group is $\SU(3)_{\mu} \times \SU(3)_{\nu} \times \U(1)_u$.
The next corrections are
\begin{tseries}
  \item[$t^{18}$:] $u^{-6}\bigl(2+\chmu{1,0}\chnu{0,1}+\chmu{0,1}\chnu{1,0}+\chmu{2,0}\chnu{0,2}\bigr)+4+3\chnu{1,1}+\chnu{3,0}+\chnu{0,3}+2\chnu{2,2}
                   +\chnu{3,3}+2\chmu{1,0}\chnu{0,1}+\chmu{1,0}\chnu{2,0}+\chmu{1,0}\chnu{1,2}+2\chmu{0,1}\chnu{1,0}+\chmu{0,1}\chnu{0,2}
                   +\chmu{0,1}\chnu{2,1}+\chmu{2,0}\chnu{1,0}+3\chmu{1,1}+4\chmu{1,1}\chnu{1,1}+\chmu{1,1}\chnu{2,2}+\chmu{0,2}\chnu{0,1}+\chmu{3,0}
                   +\chmu{2,1}\chnu{0,1}+\chmu{1,2}\chnu{1,0}+\chmu{0,3}+2\chmu{2,2}+\chmu{2,2}\chnu{1,1}+\chmu{3,3}
                   +\chz{1,1}\bigl(6+6\chnu{1,1}+\chnu{3,0}+\chnu{0,3}+\chnu{2,2}-\chmu{1,0}\chnu{0,1}-\chmu{0,1}\chnu{1,0}+6\chmu{1,1}
                   +2\chmu{1,1}\chnu{1,1}+\chmu{3,0}+\chmu{0,3}+\chmu{2,2}\bigr)+\chz{3,0}\bigl(10+11\chnu{1,1}+2\chnu{3,0}+2\chnu{0,3}
                   +2\chnu{2,2}+\chmu{1,0}\chnu{0,1}+\chmu{0,1}\chnu{1,0}+11\chmu{1,1}+4\chmu{1,1}\chnu{1,1}+2\chmu{3,0}+2\chmu{0,3}+2\chmu{2,2}\bigr)
                   +\chz{6,0}\bigl(2+\chnu{1,1}+\chmu{1,1}\bigr)+u^{6}\bigl(2+\chmu{1,0}\chnu{0,1}+\chmu{0,1}\chnu{1,0}+\chmu{0,2}\chnu{2,0}\bigr)$.
                 \item[$t^{19}$:] $\chz{0,1}u^{-3}\bigl(1+4\chmu{1,0}\chnu{0,1}+\chmu{1,0}\chnu{2,0}+\chmu{1,0}\chnu{1,2}-\chmu{0,1}\chnu{1,0}+\chmu{0,2}\chnu{0,1}+\chmu{2,1}\chnu{0,1}\bigr)+\chz{2,0}u^{-3}\bigl(6+3\chnu{1,1}+10\chmu{1,0}\chnu{0,1}+3\chmu{1,0}\chnu{2,0}+3\chmu{1,0}\chnu{1,2}+\chmu{0,1}\chnu{1,0}+3\chmu{1,1}+3\chmu{0,2}\chnu{0,1}+3\chmu{2,1}\chnu{0,1}\bigr)-\chz{3,1}u^{-3}+\chz{5,0}u^{-3}\bigl(1+\chmu{1,0}\chnu{0,1}\bigr)+\chz{0,1}u^{3}\bigl(1-\chmu{1,0}\chnu{0,1}+4\chmu{0,1}\chnu{1,0}+\chmu{0,1}\chnu{0,2}+\chmu{0,1}\chnu{2,1}+\chmu{2,0}\chnu{1,0}+\chmu{1,2}\chnu{1,0}\bigr)+\chz{2,0}u^{3}\bigl(6+3\chnu{1,1}+\chmu{1,0}\chnu{0,1}+10\chmu{0,1}\chnu{1,0}+3\chmu{0,1}\chnu{0,2}+3\chmu{0,1}\chnu{2,1}+3\chmu{2,0}\chnu{1,0}+3\chmu{1,1}+3\chmu{1,2}\chnu{1,0}\bigr)-\chz{3,1}u^{3}+\chz{5,0}u^{3}\bigl(1+\chmu{0,1}\chnu{1,0}\bigr)$.
\end{tseries}

\section{Superconformal multiplets}
\label{app:sc-multiplets}

We now decompose the 6d $(1,0)$ superconformal index into superconformal multiplets.
We label 6d $\mathcal{N} = (1,0)$ superconformal multiplets by $\mathcal{X}[c_1, c_2, c_3; \kappa]$ as in \cite{Buican:2016hpb}.
Short multiplets come in four types, $\mathcal{X} = \mathcal{A}, \mathcal{B}, \mathcal{C}, \mathcal{D}$.
Here, $c_{1,2,3}$ label the Lorentz representation and $\kappa$ the $\mathfrak{su}(2)_R$ $R$-symmetry.
In our conventions, their superconformal indices are
\begin{align}
  \mathcal{I}\bigl(\mltA{c_{1},c_{2},c_{3}}{\kappa}\bigr)&= \frac{(-1)^{c_{1}+c_{3}+1}t^{12+3 \kappa+c_{1}+2c_{2}+3c_{3}}\chz{c_{2},c_{1}}}{(1-t^2 z_1)(1-t^2 z_2)(1-t^2 z_3)}\,,\\
\mathcal{I}\bigl(\mltB{c_{1},c_{2},0}{\kappa}\bigr)&=\frac{(-1)^{c_{1}}t^{8+3 \kappa+c_{1}+2c_{2}}\chz{c_{2}+1,c_{1}}}{(1-t^2 z_1)(1-t^2 z_2)(1-t^2 z_3)}\,,\\
\mathcal{I}\bigl(\mltC{c_{1},0,0}{0}\bigr)&=\frac{(-1)^{c_{1}+1}t^{4+c_{1}}\bigl(\chz{0,c_{1}+1}-t^{2}\chz{0,c_{1}}\bigr)}{(1-t^2 z_1)(1-t^2 z_2)(1-t^2 z_3)}\,,\\
\mathcal{I}\bigl(\mltC{c_{1},0,0}{\kappa}\bigr)&=\frac{(-1)^{c_{1}+1}t^{4+3 \kappa+c_{1}}\chz{0,c_{1}+1}}{(1-t^2 z_1)(1-t^2 z_2)(1-t^2 z_3)}\qquad(\kappa\ge1)\,,\\
\mathcal{I}\bigl(\mltD{0,0,0}{\kappa}\bigr)&=\frac{t^{3 \kappa}}{(1-t^2 z_1)(1-t^2 z_2)(1-t^2 z_3)}\,.
\end{align}
Some short multiplets can combine into long multiplets, whose contribution to the superconformal index is zero, therefore creating an ambiguity in the expansion in terms of multiplets:
\begin{equation}
  \begin{aligned}
  &\mltA{c_1,c_2,c_3}{\kappa} \oplus
  \mltA{c_1,c_2,c_3-1}{\kappa+1}, \\
  &\mltA{c_1,c_2,0}{\kappa} \oplus
  \mltB{c_1,c_2-1,0}{\kappa+2}, \\
  &\mltA{c_1,0, 0}{\kappa} \oplus
  \mltC{c_1-1,0,0}{\kappa+3}, \\
  &\mltA{0,0,0}{\kappa} \oplus
  \mltD{0,0,0}{\kappa+4}.
  \end{aligned}
\end{equation}
The only short multiplets which cannot be recombined and are therefore unambiguous in the superconformal index are
\begin{equation}
  \begin{aligned}
    &\mltB{c_1,c_2,0}{\{0,1\}}, \\
    &\mltC{c_1,0,0}{\{0,1,2\}}, \\
    &\mltD{0,0,0}{\{0,1,2,3\}}.
  \end{aligned}
\end{equation}
Since the superconformal group commutes with the flavor symmetry, every superconformal multiplet comes with a representation of the flavor symmetry.

$\mathcal{I}_{N,K}$ is decomposed into superconformal multiplets as in tables~\ref{tab:multiplets-22}, \ref{tab:multiplets-23}, \ref{tab:multiplets-32} and \ref{tab:multiplets-33} for $(N,K) = (2,2), (2,3), (3,2)$ and $(3,3)$, respectively.
A full version, up to the orders of $t$ as indicated in Table~\ref{tab:char-expansion}, can be found in the accompanying files.

\begin{table}[ht]
  \centering
  \begin{tabular}{@{}lll@{}}
    \toprule
    Order & Multiplet & $\operatorname{SO}(7)$ \\
    \midrule
    $t^{6}$ & $\mltD{0,0,0}{2} $ & $\chso{0,1;0}$ \\
    $t^{8}$ & $\mltB{0,0,0}{0} $ & $1$ \\
    $t^{10}$ & $\mltC{0,0,0}{2} $ & $\chso{1,0;0}$ \\
    $t^{12}$ & $\mltD{0,0,0}{4} $ & $\chso{2,0;0} + \chso{0,2;0}$ \\
    $t^{14}$ & $\mltB{0,0,0}{2} $ & $2 \chso{0,1;0} + \chso{1,0;2}$ \\
    \bottomrule
  \end{tabular}
  \caption{Superconformal multiplets and flavor representations in $\mathcal{I}_{N,K}$ for $(N,K) = (2,2)$.}
  \label{tab:multiplets-22}
\end{table}

\begin{table}[ht]
  \centering
  \begin{tabular}{@{}lll@{}}
    \toprule
    Order & Multiplet & $\SU(6)$ \\
    \midrule
    $t^{6}$ & $\mltD{0,0,0}{2}$ & $\chsu{6}{1,0,0,0,1}$ \\
    $t^{8}$ & $\mltB{0,0,0}{0}$ & $1$ \\
    $t^{9}$ & $\mltD{0,0,0}{3}$ & $\chsu{6}{0,0,1,0,0}$ \\
    $t^{10}$ & $\mltC{0,0,0}{2}$ & $1$ \\
    $t^{12}$ & $\mltD{0,0,0}{4}$ & $1 + \chsu{6}{0,1,0,1,0} + \chsu{6}{2,0,0,0,2}$ \\
    $t^{13}$ & $\mltC{0,0,0}{3}$ & $\chsu{6}{0,0,1,0,0}$ \\
    $t^{14}$ & $\mltB{0,0,0}{2}$ & $2 \chsu{6}{1,0,0,0,1} + \chsu{6}{2,0,0,1,0} +\chsu{6}{0,1,0,0,2}$ \\
    \bottomrule
  \end{tabular}
  \caption{Superconformal multiplets and flavor representations in $\mathcal{I}_{N,K}$ for $(N,K) = (2,3)$.}
  \label{tab:multiplets-23}
\end{table}

\begin{table}[ht]
  \centering
  \begin{tabular}{@{}lll@{}}
    \toprule
    Order & Multiplet & $\SU(2)_{\mu} \times \SU(2)_{\nu} \times \SU(2)_u$ \\
    \midrule
    $t^{6}$ & $\mltD{0,0,0}{2}$ & $\chmu{2} + \chnu{2} + \chu{2}$ \\
    $t^{8}$ & $\mltB{0,0,0}{0}$ & $1$ \\
    $t^{9}$ & $\mltD{0,0,0}{3}$ & $\chmu{1} \chnu{1} \chu{3}$ \\
    $t^{10}$ & $\mltC{0,0,0}{2}$ & $\chu{2}$ \\
    $t^{12}$ & $\mltD{0,0,0}{4}$ & $2 + \chmu{4} + \chmu{2} \chnu{2} + \chmu{2} \chu{2} + \chnu{4} + \chnu{2} \chu{2} + 2 \chu{4}$ \\
    $t^{13}$ & $\mltC{0,0,0}{3}$ & $\chmu{1} \chnu{1} \chu{1}$ \\
    $t^{14}$ & $\mltB{0,0,0}{2}$ & $2 \chmu{2} + 2 \chnu{2} + 3 \chu{2} + \chmu{2} \chnu{2} + \chmu{2} \chu{2} + \chnu{2}\chu{2}$ \\
    \bottomrule
  \end{tabular}
  \caption{Superconformal multiplets and flavor representations in $\mathcal{I}_{N,K}$ for $(N,K) = (3,2)$.}
  \label{tab:multiplets-32}
\end{table}

\begin{table}[ht]
  \centering
  \begin{tabular}{@{}lll@{}}
    \toprule
    Order & Multiplet & $\SU(3)_{\mu} \times \SU(3)_{\nu} \times \U(1)_u$ \\
    \midrule
    $t^{6}$ & $\mltD{0,0,0}{2}$ & $1 + \chmu{1,1} + \chnu{1,1}$ \\
    $t^{8}$ & $\mltB{0,0,0}{0}$ & $1$ \\
    $t^{9}$ & $\mltD{0,0,0}{3}$ & $u^{-3} (1 + \chmu{1,0} \chnu{0,1}) + u^{3} (1 + \chmu{0,1} \chnu{1,0})$ \\
    $t^{10}$ & $\mltC{0,0,0}{2}$ & $1$ \\
    $t^{12}$ & $\mltD{0,0,0}{4}$ & $3 + 2 \chmu{1,1} + \chmu{1,0}\chnu{0,1} + \chmu{0,1}\chnu{1,0} + 2 \chnu{1,1} + \chmu{2,2} + \chmu{1,1}\chnu{1,1} + \chnu{2,2}$ \\
    $t^{13}$ & $\mltC{0,0,0}{3}$ & $u^{-3} + u^{3}$ \\
    $t^{14}$ & $\mltB{0,0,0}{2}$ & $2 + 3 \chmu{1,1} + 3 \chnu{1,1} + \chmu{3,0} + \chmu{0,3} + \chnu{3,0} + \chnu{0,3} + \chmu{1,1} \chnu{1,1}$ \\
    \bottomrule
  \end{tabular}
  \caption{Superconformal multiplets and flavor representations in $\mathcal{I}_{N,K}$ for $(N,K) = (3,3)$.}
  \label{tab:multiplets-33}
\end{table}

\pagebreak

\bibliographystyle{JHEP}
\bibliography{biblio.bib}

\end{document}